\documentclass[11pt]{article}
\pdfoutput=1  % Suppress DVI and PS generation on arxiv
\usepackage{%
  abstract,
  amsmath,
  amssymb,
  amsthm,
  array,
  color,
  comment,
  extarrows,
  euscript,
  latexsym,
  mathrsfs,
  mathtools,
  multirow,
  nccmath,
  rotating,
  setspace,
  slashed,
  textcomp,
  titlesec,
}
\usepackage[sorting=none,backend=biber,sortcites,citestyle=numeric-comp,maxbibnames=4]{biblatex}
\DeclareFieldFormat[misc]{title}{%
  {\mkbibquote{#1}}
}

\let\oldprintbibliography\printbibliography
\renewcommand{\printbibliography}{\clearpage \oldprintbibliography}
\usepackage[pdfusetitle]{hyperref}

\makeatletter
\renewcommand{\sectionautorefname}{$\S$\@gobble}
\renewcommand{\subsectionautorefname}{$\S$\@gobble}
\renewcommand{\subsubsectionautorefname}{$\S$\@gobble}
\makeatother

\usepackage[multiple]{footmisc}%for multiple footnotes

\usepackage[auth-lg,affil-it]{authblk}
\def\authlist{} % A list of all the authors, like \AB@authlist
\newcommand{\authoremail}[2]{%
  \edef\authlist{%
    \ifx\authlist\empty%
      {#1}%
    \else%
      {\authlist\ and\ #1}%
    \fi%
  }
  \author{%
    #1\thanks{%
      Email: \href{mailto:#2}{#2}
    }
  }
}

\numberwithin{equation}{section}

\usepackage{%
  titling,   % Useful macros for configuring \maketitle
  titlesec, % Advanced macros for formatting the sections
  titletoc, % Advanced macros for formatting the TOC
}

\titleformat*{\section}{\bfseries\large}

\titleformat{\subsubsection}[hang]{\itshape}{}{0pt}{}

\usepackage[a4paper,
textwidth=165mm,
tmargin=25mm,
bmargin=40mm,
]{geometry}

\allowdisplaybreaks[2]
\DeclareFontFamily{U}{MnSymbolC}{}
\DeclareSymbolFont{MnSyC}{U}{MnSymbolC}{m}{n}
\DeclareFontShape{U}{MnSymbolC}{m}{n}{
  <-6>  MnSymbolC5
  <6-7>  MnSymbolC6
  <7-8>  MnSymbolC7
  <8-9>  MnSymbolC8
  <9-10> MnSymbolC9
  <10-12> MnSymbolC10
  <12->   MnSymbolC12
}{}
\DeclareMathSymbol{\intprod}{\mathbin}{MnSyC}{'270}  % interior product
\usepackage{%
  adjustbox, % rescale boxed environments
  graphicx,
  tikz,      % to draw figures
  tikz-cd,
  subcaption
}

\usetikzlibrary{
  arrows,
  arrows.meta,
  automata,
  calc,
  decorations.pathmorphing,
  patterns.meta,
  positioning,
  shapes.misc
}
\newcommand{\pdv}[2]{\frac{\partial #1}{\partial #2}}

\makeatletter
\newcommand{\saveequation}[2]{% #1 = label, #2 = math
  \boxed{
    #2
  }
  \protected@write\@mainaux{}{%
    \string\@savedequation{#1}{%
      \unexpanded{\unexpanded{\boxed{#2}}}% Two \unexpanded to keep the box
    }%
  }%
}
\newcommand{\@savedequation}[2]{%
  \global\@namedef{SAVEDEQUATION@#1}{#2}%
}
\newcommand{\repeatequation}[1]{%
  \ifcsname SAVEDEQUATION@#1\endcsname
    \@nameuse{SAVEDEQUATION@#1}%
  \else
    ?? \notag
  \fi
}
\makeatother
\newcommand{\C}{\mathbb{C}}

\newcommand{\Z}{\mathbb{Z}}
\newcommand{\R}{\mathbf{R}}

\newcommand{\Tr}{\mathrm{Tr}}

\newcommand{\matheus}[1]{\EuScript{#1}}
\title{%
  \texorpdfstring{\vspace{0.95cm}}{}
  Topological 5d \texorpdfstring{$\mathcal{N} = 2$}{N = 2} Gauge Theory with Surface Operators:
  \texorpdfstring{\bigskip \\}{}
  From a Surface Unknot Detector, to ECH = HM = HF,
  \texorpdfstring{\bigskip \\}{}
 and \texorpdfstring{$A_{\infty}$}{A-infinity}-n-categories of Knots and Branes
  \texorpdfstring{\vspace{0.95cm}}{}
}%

\authoremail{Arif Er}{er.arif@nus.edu.sg}
\authoremail{Meng-Chwan Tan}{mctan@nus.edu.sg}

\affil{%
  Department of Physics \\ \medskip%
  National University of Singapore \\ \medskip%
  2 Science Drive 3, Singapore 117551%
}%
\date{}

\makeatletter
\hypersetup{
  linktocpage=true,
  breaklinks=true,
  colorlinks=true,
  citecolor=blue,
  pdftitle=\@title,
  pdfauthor=\authlist,
}
\makeatother

\begin{document}
\addtolength{\baselineskip}{1.5mm}

%%%%%%%%%%%%%%%%%%%%%%%%%%%%%%%%%%%%%%%%%%%%%%%%%%%%%%%%%%%
%% Title and abstract
\maketitle
\pagenumbering{gobble} % suppress page numbering in title page

\begin{abstract}
  \normalsize \singlespacing \noindent%
  We extend our work in \cite{er-2023-topol-n}, and construct Gukov-Witten type surface operators in topological Haydys-Witten twisted 5d ${\mathcal N}=2$ gauge theory. Via its supersymmetric quantum mechanics interpretation, we define a novel Haydys-Witten surface-knot Floer homology of four-manifolds, which would enable us to derive a novel surface unknot detector for topologically knotted two-spheres in four-spheres. Via certain 4d $\mathcal{N}=2$ reductions, we derive (i) Taubes' seminal theorem~\cite{taubes-2010-embed-contac-i, taubes-2010-embed-contac-ii, taubes-2010-embed-contac-iii, taubes-2010-embed-contac-iv, taubes-2010-embed-contac-v} which relates the embedded contact homology of a contact three-manifold to its monopole Floer homology, and (ii) Kutluhan-Lee-Taubes' seminal theorem~\cite{kutluhan-2020-hm-i, kutluhan-2020-hm-ii, kutluhan-2020-hm-iii, kutluhan-2020-hm-iv, kutluhan-2020-hm-v} which relates the Heegaard Floer homology of a three-manifold to its monopole Floer homology. In turn, we would be able to furnish (i) a physical proof of the Weinstein conjecture established by Taubes~\cite{Taubes_2007} that any closed, oriented, contact three-manifold possesses at least one periodic Reeb orbit, and (ii) a physical derivation of the Meng-Taubes' theorem~\cite{meng-1996-milnor-torsion} which relates the Seiberg-Witten invariant of a three-manifold to its Milnor-Turaev torsion.  Via a direct 4d $\mathcal{N}=4$ reduction, we define a Kapustin-Witten knot Floer homology of three-manifolds, and its corresponding Casson-type knot invariant which counts complex-Lagrangian intersections in the space of parabolic Higgs bundles. Last but not least, via its 2d gauged Landau-Ginzburg model interpretation, we also derive, from the soliton string theory that the model defines and its 5d partition function, (i) a novel Fukaya-Seidel type $A_\infty$-1-category of ramified 3d Hitchin configurations which generate the above Kapustin-Witten knot Floer homology of three-manifolds, and (ii) its relation to a Fueter $A_\infty$-2-category of complex-Lagrangian branes in parabolic Hitchin space.

\end{abstract}

\clearpage
\pagenumbering{arabic} % start counting pages

\tableofcontents
%%%%%%%%%%%%%%%%%%%%%%%%%%%%%%%%%%%%%%%%%%%%%%%%%%%%%%%%%%%

 \section{Introduction, Summary, and Acknowledgements}
\vspace{0.4cm}
\setlength{\parskip}{5pt}

\subsubsection{Introduction}

In \cite{er-2023-topol-n}, we initiated a program to define, through the physics of a certain topologically-twisted 5d $\mathcal{N}=2$ gauge theory, mathematically-novel Floer homologies of four, three and two-manifolds. Moreover, we were also able to physically define a mathematically-novel $A_{\infty}$-category of Floer homology of three-manifolds, among other things.

The former was achieved by recasting the gauge theory as a superparticle in the space of relevant fields on the four, three, and two-manifolds. The latter was achieved by recasting the gauge theory as a certain dynamically-gauged superstring in the space of relevant fields on the three-manifold.

A natural and useful generalization in mathematics of Floer homologies of three-manifolds  is to include \emph{knots} in the three-manifold; in doing so, one would have a knot Floer homology of three-manifolds which has powerful mathematical applications. This suggests that a natural and useful generalization of our program initiated in \cite{er-2023-topol-n} would be to include \emph{surface-knots} in our four-manifold. We shall do that via Gukov-Witten surface operators~\cite{gukov2007gaugetheoryramificationgeometric} in this paper.

Indeed, in doing so, we will, among other things, be able to define a mathematically-novel surface-knot Floer homology of four-manifolds which would enable us to generalize to surface-knots in 4d, such seminal results as the unknot detector of knots in 3d~\cite{kronheimer2010khovanovhomologyunknotdetector}, as well as present physical proofs and generalizations of various other seminal results in low-dimensional topology. We will be able to also define mathematically-novel $A_\infty$-n-categorifications of knots and branes.

Let us now give a brief plan and summary of the paper.

\subsubsection{A Brief Plan and Summary of the Paper}

In \autoref{sec:5d HW theory with S.O.}, we will construct half-BPS Gukov-Witten (GW) type surface operators $D$ in 5d $\mathcal{N} = 2$ Haydys-Witten (HW) gauge theory on $M_4 \times \R$, where $D \subset M_4$ in a closed, oriented four-manifold $M_4$, and the gauge group is a real, simple, compact Lie group $G$.
The four parameters of $D$ are given in \eqref{eq:GW SO: parameters a,b,c,e} as
\begin{equation}
\label{summary:eq:GW SO: parameters a,b,c,e}
 \boxed{   (\alpha, \beta, \gamma, \eta) \, \in \, (\mathbb{T} \times \mathfrak{t} \times \mathfrak{t} \times \mathbb{T}^\vee) / \mathcal{W} }
\end{equation}
where (i) $\mathbb{T}$ is the Cartan subgroup of $G$,
(ii) $\mathfrak{t}$ is the real Cartan subalgebra of the Lie algebra $\mathfrak{g}$,
(iii) $\mathbb{T}^\vee$ is the dual of $\mathbb{T}$,
and (iv) $\mathcal{W}$ is the Weyl group of $\mathbb{T}$.

The presence of $D$ will lead to a ramified version of the gauge theory where certain fields of the theory would be modified with additional singular terms. In particular, we have
\begin{equation}
  \label{summary:eq: GW SO: A-sing}
  \boxed{   A = \alpha d\theta \, + \, \mathrm{regular} }
\end{equation}
and
\begin{equation}
  \label{summary:eq: GW SO: B-sing}
  \boxed{   B =  dw \wedge (\beta + i \gamma) \, \frac{d z}{ z} +  d\bar w \wedge (\beta - i \gamma) \, \frac{d\bar z}{\bar z} \, + \, \mathrm{regular}  }
\end{equation}
as given in \eqref{eq: GW SO: A-sing} and \eqref{eq: GW SO: B-sing}, respectively.
Here,
(i) $(A, B)$ are a gauge connection and a self-dual two-form on $M_4 \times \R$;
(ii) $w$ and $\bar{w}$ (resp. $z = r e^{i \theta}$ and $\bar{z} = r e^{- i \theta}$) are holomorphic and antiholomorphic coordinates on $D$ (resp. the local plane in $M_4$ normal to $D$);
and (iii) the term ``regular'' denotes the original nonsingular parts of the fields.
The equations that the path integral of the ramified gauge theory localizes onto are the ramified HW equations on $M_4 \times \R$, which are given in \eqref{eq:HW with SO: GW SO: ramified HW BPS - final} as
\begin{equation}
  \label{summary:eq:HW with SO: GW SO: ramified HW BPS - final}
  \boxed{
    \begin{aligned}
      \star \iota_v F
      - D \star B
      &= 2 \pi i \left[
        (\beta + i \gamma) dw
        - (\beta - i \gamma) d \bar{w}
      \right] \wedge \delta_{D \times \R} \wedge d t
      \\
      \mathsf{P}_+ F
      - \sigma(B, B)
      - \frac{1}{2} \iota_v D B
      &= 2 \pi \alpha \mathsf{P}_+ \delta_{D \times \R}
    \end{aligned}
  }
\end{equation}
where
(i) $t$ is the ``time'' coordinate on $\R$;
(ii) $\iota_v$ is an interior product with respect to the preferred vector $v = \frac{\partial}{\partial t}$ along $\R$;
(iii) $\mathsf{P}_+ F$ is the self-dual component of the field strength $F$ in $M_4 \times \R$;
(iv) $\sigma(B, B)$ is a self-dual two-form in $M_4 \times \R$;
and (v) $\delta_{D \times \R}$ is a delta-two-form supported along $D \times \R$.

In \autoref{sec:5d HW theory with S.O.: HW surface-knot}, we will recast the ramified 5d $\mathcal{N} = 2$ HW theory on $M_4 \times \R$ with surface operators $D$, as a 1d supersymmetric quantum mechanics (SQM) on $\R$.
Its $\mathcal{Q}$-cohomology spectrum is found to be generated by time-invariant configurations in the space $\mathfrak{A}'_4$ of irreducible ramified fields on $M_4$ that are the fixed endpoints of a flow whose trajectory in $\mathfrak{A}'_4$ is defined in \eqref{eq:HW knot floer: gradient flow on frak space} as
\begin{equation}
\label{summary:eq:HW knot floer: gradient flow on frak space}
\boxed{   \begin{aligned}
        \frac{d{A}^{\prime a}}{dt} &= -g^{ab}_{{\mathfrak A}^\prime_4}\frac{\partial V_4(A^\prime, B^\prime)}{\partial A^{\prime b}}\\
        \frac{d{B}^{\prime a}}{dt} &= -g^{ab}_{{\mathfrak A}^\prime_4}\frac{\partial V_4(A^\prime, B^\prime)}{\partial B^{\prime b}}
    \end{aligned} }
\end{equation}
where $(A^{\prime a}, B^{\prime a})$ are coordinates in $\mathfrak{A}'_4$, $g^{ab}_{\mathfrak{A}'_4}$ is the metric on $\mathfrak{A}'_4$, and $V_4(A', B')$ is the potential function in $\mathfrak{A}'_4$ given in \eqref{eq:HW floer:morse potential} by
\begin{equation}
\label{summary:eq:HW floer:morse potential}
  \boxed{   V_4(A^\prime, B^\prime) = \int_{M_4} \, \text{Tr}\, \Big( - \mathcal{P}_+ F' \wedge \star B^\prime + \frac{1}{3}B^\prime \wedge (\star_3 (\mathscr{B}^\prime \wedge_3 \mathscr{B}^\prime)) \Big)}
\end{equation}
such that the time-invariant configurations are necessarily also critical points thereof, i.e., they are $t$-independent solutions to the 4d ramified Vafa-Witten (VW) equations
\begin{equation}
  \label{summary:eq:HW Surface Floer: HF^HW: ramified VW Configs}
  \boxed{
    \begin{aligned}
      D \star B
      &= - 2 \pi i (\beta + i \gamma) dw \wedge \delta_D
      + 2 \pi i (\beta - i \gamma) d \bar{w} \wedge \delta_D
      \\
      \mathcal{P}_+ F
      - \sigma(B, B)
      &= 2 \pi \alpha \mathcal{P}_+ \delta_D
    \end{aligned}
  }
\end{equation}
given in \eqref{eq:HW Surface Floer: HF^HW: ramified VW Configs}. Consequently, its $\mathcal{Q}$-cohomology spectrum as described and specified by \eqref{summary:eq:HW knot floer: gradient flow on frak space}--\eqref{summary:eq:HW Surface Floer: HF^HW: ramified VW Configs}, would realize a \emph{novel} HW surface-knot Floer homology $\text{HF}^{\text{HW}}(M_4, D, G)$ of $M_4$.

In \autoref{sec:Unknot Detector}, we will physically derive from $\text{HF}^{\text{HW}}(M_4, D, G)$, where $G = SU(2)$, $D = S^2$, and $M_4 = S^4$, an unknot detector for topologically knotted spheres in $S^4$. This is a \emph{novel} 4d analog of the unknot detector for knots in $S^3$ by Kronheimer-Mrowka in~\cite{kronheimer2010khovanovhomologyunknotdetector}, and it is stated in \eqref{eq: Unknot detector: FINAL eqn} as
\begin{equation}
\label{summary eq: Unknot detector: FINAL eqn}
\boxed{    \text{Rank} \, [ \text{HF}^{\text{HW}}(S^4, S^2, SU(2))] = 0 \quad \Longleftrightarrow \quad S^2 \ \text{unknotted}  }
\end{equation}

In \autoref{sec:ECH=HM}, we will first perform a 4d $\mathcal{N}=2$ reduction of ramified 5d HW $SU(2)$ theory, and via ``ordinary'' surface operators whose sole parameter $\alpha \to 1$, we will furnish a physical realization of  the embedded contact homology $\text{ECH}_\ast(M_3, \xi, \Gamma^{\text{Reeb}}_{\pm})$ of $M_3$, where $M_3$ is a closed, oriented, contact three-manifold, $\xi$ is its contact structure, and $\Gamma^{\text{Reeb}}_{\pm}$ are periodic Reeb orbits in $M_3$.

Specifically, on $M_4 = M_3 \times \R$, we consider an ``ordinary'' surface operator $C = \Gamma \times \R$, where we have, at $\R = - \infty$ and $\R= \infty$, the periodic orbits
\begin{equation}
\label{summary eq:ECH:Gamma-}
 \boxed{   \Gamma = \Gamma_- = \sum_i m_ia_i = [a], \quad \text{where} \quad [a] \in H_1(M_3)}
\end{equation}
and
\begin{equation}
\label{summary eq:ECH:Gamma+}
 \boxed{   \Gamma = \Gamma_+ = \sum_j n_jb_j = [b], \quad \text{where} \quad [b] \in H_1(M_3)}
\end{equation}
in \eqref{eq:ECH:Gamma-}--\eqref{eq:ECH:Gamma+}. Physically, $C$ is necessarily pseudoholomorphically embedded in $M_4$, whence one can derive that the moduli space $\mathcal{M}_C$ of all such $C$'s has real dimension $I_C$ given by
\begin{equation}
\label{summary eq:ECH:I_C - final}
 \boxed{  I_C = c_1(\xi)[C]_{r} + C \cap_{r} C + {\text{CZ}}_{r} ([a]) - {\text{CZ}}_{r} ([b])}
\end{equation}
and
\begin{equation}
\label{summary eq:ECH:CZ(a) and CZ(b)}
 \boxed{  {\text{CZ}}_{r} ([a]) : =  \sum_i \sum^{m_i}_{k=1} \text{CZ}_r(a^k_i) \qquad {\text{CZ}}_{r} ([b]) : =  \sum_j \sum^{n_j}_{k=1} \text{CZ}_r(b^k_j)}
\end{equation}
in \eqref{eq:ECH:I_C - final}--\eqref{eq:ECH:CZ(a) and CZ(b)}, where $\text{CZ}_r(\gamma^k)$ denotes the Conley-Zehnder index of the $k^{\text{th}}$ iterate of the periodic orbit $\gamma$. Because the resulting ``ordinarily'' ramified 4d Donaldson-Witten (DW) theory is, at the level of the partition function, effectively a 2d topological A-model on $C$ with target $M_3 \times \R$ that localizes onto $\mathcal{M}_C$, via an equivalent SQM interpretation of the latter, its $\mathcal{Q}$-cohomology spectrum is found to be generated by time-invariant  configurations in the space $\Gamma M_3$ of all maps $\Gamma \to M_3$ that are the fixed endpoints of a flow whose trajectory in $\Gamma M_3$ is defined in \eqref{eq:ECH:gradient flow:SQM} as
\begin{equation}
\label{summary eq:ECH:gradient flow:SQM}
 \boxed{   \frac{\partial \Phi^a}{dt} = -g^{ab}_{\Gamma M_3} \frac{\partial \mathcal{A}(\Phi)}{\partial \Phi^b} }
\end{equation}
where $\Phi^a$ is a coordinate in $\Gamma M_3$, $g_{\Gamma M_3}$ is the metric on $\Gamma M_3$, and $\mathcal{A}(\Phi)$ is a potential function in $\Gamma M_3$ given in \eqref{eq:ECH:Morse functional final} by
\begin{equation}
\label{summary eq:ECH:Morse functional final}
 \boxed{\mathcal{A}(\Phi) = \sum_k l_k \int_{\gamma_k} \phi^\ast(\lambda)  }
\end{equation}
such that the time-invariant configurations are necessarily also  critical points thereof, i.e., they are $t$-independent periodic orbits that obey $\Gamma_{\pm} = \Gamma^{\mathrm{Reeb}}_{\pm}$ in $M_3$. Consequently, its $\mathcal{Q}$-cohomology spectrum as described and specified by \eqref{summary eq:ECH:Gamma-}--\eqref{summary eq:ECH:Morse functional final}, would realize $\text{ECH}_\ast(M_3, \xi, \Gamma^{\text{Reeb}}_{\pm})$ as mathematically defined by Hutchings-Sullivan~\cite{Hutchings_2006}!

Next, we will, via establishing a relation between the partition function of ``ordinarily'' ramified 4d DW theory and the Seiberg-Witten (SW) invariant on $M_3 \times S^1$, present a straightforward physical derivation of the relation
\begin{equation}
\label{summary eq:ECH-HM:FINAL}
\boxed{ \text{ECH}_\ast(M_3, \xi, \Gamma^{\text{Reeb}}_{\pm}) \, \cong \, \text{HM}_\ast(M_3, \mathfrak{s}_\xi + \text{PD}(\Gamma^\text{Reeb}_{\pm}) ) }
\end{equation}
in \eqref{eq:ECH-HM:FINAL}, where HM is the monopole Floer homology of $M_3$, and $\mathfrak{s}_\xi$ is the canonical $\text{Spin}^c$-structure of $M_3$ associated to $\xi$. Note that this is just Taubes’ seminal ``ECH = HM'' theorem~\cite{taubes-2010-embed-contac-i, taubes-2010-embed-contac-ii, taubes-2010-embed-contac-iii, taubes-2010-embed-contac-iv, taubes-2010-embed-contac-v}!

Lastly, since ECH is generated by periodic Reeb orbits in $M_3$, because one can physically show that HM is non-empty, via \eqref{summary eq:ECH-HM:FINAL}, we would be able to provide a physical proof of the Weinstein conjecture~\cite{weinstein-1979-on-hypo} established by Taubes~\cite{Taubes_2007} that any closed, oriented, contact three-manifold possesses at least one periodic Reeb orbit!

In \autoref{sec:HF=HM}, we will first perform an abelian 4d $\mathcal{N}=2$ reduction of ramified 5d HW $SU(2)$ theory. Then, via (i) ``ordinary'' surface operators whose sole parameter $\alpha \to 1$, (ii) the topological invariance of the resulting ``ordinarily'' ramified SW theory on $M_3 \times \R$ and a Heegaard split of closed, oriented $M_3$ which would allow us to relate it to an open 2d topological A-model with target the moduli space of charged abelian vortices with a Higgs field on the Heegaard surface $\Sigma_g$ of genus $g$, and (iii) an equivalent SQM interpretation of the A-model, we will furnish a straightforward physical derivation of the relation
\begin{equation}
\label{summary eq:HF=HM: HF=HM final}
  \boxed{  \text{HF}_\ast(M_3, \hat{\mathfrak{s}}) \cong \text{HM}_\ast(M_3, \hat{\mathfrak{s}})}
\end{equation}
in \eqref{eq:HF=HM: HF=HM final}, where HF is the Heegaard Floer homology of $M_3$. Note that this is just Kutluhan-Lee-Taubes’ seminal ``HF = HM'' theorem~\cite{kutluhan-2020-hm-i, kutluhan-2020-hm-ii, kutluhan-2020-hm-iii, kutluhan-2020-hm-iv, kutluhan-2020-hm-v}!

The relation \eqref{summary eq:HF=HM: HF=HM final} would also enable us to provide, in \autoref{subsec:HF=HM:Meng-Taubes proof b_1 > 1}, a physical derivation of the Meng-Taubes theorem~\cite{meng-1996-milnor-torsion} which relates the SW invariant of $M_3$ to its Milnor-Turaev torsion, where the former and latter can be defined as the Euler characteristic of the vector space spanned by the RHS and LHS of \eqref{summary eq:HF=HM: HF=HM final}, respectively.

In \autoref{sec:KW knot Floer}, we will first perform a 4d $\mathcal{N} = 4$ reduction of ramified 5d HW theory on $M_3 \times S^1 \times \R$ along the spatial $S^1$ circle, where
(i) $M_3$ is a closed, oriented three-manifold;
and
(ii) $D = K \times S^1$, where $K \subset M_3$ is a knot.
The resulting theory is ramified 4d Kapustin-Witten (KW) theory at parameter $\mathrm{t} = - 1$ on $M_3 \times \R$ with a knot operator $K$.

The presence of $K$ would modify certain fields of the ordinary theory with additional singular terms.
In particular, we have
\begin{equation}
  \label{summary:eq: KW SO: A-sing}
  \boxed{   A = \alpha d\theta \, + \, \mathrm{regular} }
\end{equation}
and
\begin{equation}
  \label{summary:eq:KW knot floer: 4d N=4 reduction:phi prime}
  \boxed{
    \phi
    =
    \beta dr/r
    - \gamma d\theta \, + \, \mathrm{regular}
  }
\end{equation}
in \eqref{eq: GW SO: A-sing} and \eqref{eq:KW knot floer: 4d N=4 reduction:phi prime}, respectively.
Here, (i) $(A, \phi)$ are a gauge connection and one-form on $M_3 \times \R$;
(ii) $(r, \theta)$ are polar coordinates on the local plane in $M_3$ normal to $K$;
and (iii) the term ``regular'' denotes the original nonsingular parts of the fields.
The equations that the path integral of the ramified gauge theory localizes onto are the ramified KW equations on $M_3 \times \R$, which are given in \eqref{eq:KW knot floer: 4d N=4 reduction: Ram KW eqn:with v} as
\begin{equation}
  \label{summary:eq:KW knot floer: 4d N=4 reduction: Ram KW eqn:with v}
  \boxed{
    \begin{aligned}
      \iota_v (\star \iota_v D \phi)
      - \mathcal{P}_3 (F - \phi \wedge \phi)
      &= - 2 \pi \alpha \, \delta_{K \times \R}
      \\
      D \iota_v \star \iota_v \phi
      + D \star (\mathcal{P}_3 \phi)
      &= 2 \pi \beta \, ds \wedge \delta_{K \times \R} \wedge dt
      \\
      \iota_v (F - \phi \wedge \phi)
      - \iota_v \star D \phi
      &= 2 \pi \gamma \, (\iota_v \star \delta_{K \times \R})
    \end{aligned}
  }
\end{equation}
where
(i) $\mathcal{P}_3$ projects $r$-forms on $M_3 \times \R$ to $r$-forms on $M_3$;
(ii) $s$ is the coordinate along the knot;
and (iii) $\delta_{K \times \R}$ is a delta-two-form supported on $K \times \R$.

Next, we will recast ramified 4d KW theory as a 1d SQM on $\R$.
Its $\mathcal{Q}$-cohomology spectrum is found to be generated by time-invariant configurations in the space $\mathfrak{A}^{\prime}_3$ of irreducible ramified fields on $M_3$ that are the fixed endpoints of a flow whose trajectory in $\mathfrak{A}^{\prime}_3$ is defined in \eqref{eq:KW knot floer: KW knot Floer:gradient flow eqn} as
\begin{equation}
  \label{summary:eq:KW knot floer: KW knot Floer:gradient flow eqn}
  \boxed{
    \begin{aligned}
      \frac{d \phi^{\prime a}}{dt}
      &= - g^{ab}_{\mathfrak{A}^\prime_3} \frac{\partial V_3(A^\prime, \phi^\prime, \varphi^\prime)}{\partial \phi^{\prime b}}
      \\
      0
      &= - g^{ab}_{\mathfrak{A}^\prime_3} \frac{\partial V_3(A^\prime, \phi^\prime, \varphi^\prime)}{\partial \varphi^{\prime b}}
      \\
      \frac{d A^{\prime a}}{dt}
      &= - g^{ab}_{\mathfrak{A}^\prime_3} \frac{\partial V_3(A^\prime, \phi^\prime, \varphi^\prime)}{\partial A^{\prime b}}
    \end{aligned}
  }
\end{equation}
where $(\phi^{\prime a}, \varphi^{\prime a}, A^{\prime a})$ are coordinates in $\mathfrak{A}^{\prime}_3$, $g^{ab}_{\mathfrak{A}^\prime_3}$ is the metric on $\mathfrak{A}^{\prime}_3$, and $V_3(A^\prime, \phi^\prime, \varphi^\prime)$ is the potential function in $\mathfrak{A}^{\prime}_3$ given in \eqref{eq:KW knot floer: KW knot Floer:morse functional} by
\begin{equation}
  \label{summary:eq:KW knot floer: KW knot Floer:morse functional}
  \boxed{
    V_3(A^\prime, \phi^\prime, \varphi^\prime)
    = \int_{M_3} \Tr \left(
      - F^\prime \wedge \phi^\prime
      + \frac{1}{3} \phi^\prime \wedge \phi^\prime \wedge \phi^\prime
      - \varphi^\prime \wedge D^\prime \star \phi^\prime
    \right)
  }
\end{equation}
such that the time-invariant configurations are necessarily also critical points thereof, i.e., they are $t$-independent solutions to the ramified 3d Hitchin equations
\begin{equation}
  \label{summary:eq:KW knot floer: KW knot Floer:ramified 3d Hitchin eqn}
  \boxed{
    \begin{aligned}
      F - \phi \wedge \phi
      &= 2 \pi \alpha \delta_K
      \\
      D \star \phi
      &= 2 \pi \beta ds \wedge \delta_K
      \\
      D \phi
      &= - 2 \pi \gamma \delta_K
    \end{aligned}
  }
\end{equation}
given in \eqref{eq:KW knot floer: KW knot Floer:ramified 3d Hitchin eqn}.
Consequently, its $\mathcal{Q}$-cohomology spectrum as described and specified by \eqref{summary:eq:KW knot floer: KW knot Floer:gradient flow eqn}--\eqref{summary:eq:KW knot floer: KW knot Floer:ramified 3d Hitchin eqn}, would realize a KW knot Floer homology $\text{HF}^{\text{KW}}(M_3, K, G)$ of $M_3$.

Then, we will perform a split of ramified 4d KW theory on $M_3 \times \R$ along a Heegaard surface $\Sigma_{M_3} \subset M_3$.
By the topological invariance of the 4d theory under a Bershadsky-Johansen-Sadov-Vafa (BJSV) reduction \cite{Bershadsky_1995} along $\Sigma_{M_3}$, we have an equivalence between (i) ramified 4d KW theory on $M_3 \times \R$ and (ii) a 2d A-model on $I \times \R$, with hyperk\"{a}hler target the moduli space $\mathcal{M}^{G, \Sigma^{\vec{p}}_{M_3}}_{\text{Higgs}}$ of parabolic Higgs bundles on $\Sigma^{\vec{p}}_{M_3}$, where $\vec{p}$ correspond to the points on $\Sigma_{M_3}$ that $K$ punctures.
This will allow us to obtain a KW knot Atiyah-Floer correspondence of $M_3$ given in \eqref{eq: KW knot Floer: Casson n para Higgs: HF = HSF} as
\begin{equation}
    \label{summary:eq: KW knot Floer: Casson n para Higgs: HF = HSF}
    \boxed{
      \text{HF}^{\text{KW}}_*(M_3, K, G)
      \cong \text{HSF}^{\text{Int}}_*\left( {\mathcal{M}^{G,\Sigma^{\vec{p}}_{M_3}}_{\text{Higgs}}}, {L}_0, {L}_1 \right)
    }
\end{equation}
where the RHS is a symplectic intersection Floer homology of complex-Lagrangian $(\mathrm{A}, \ast, \ast)$ branes $L_{*} \subset \mathcal{M}^{G, \Sigma^{\vec{p}}_{M_3}}_{\text{Higgs}}$.

Lastly, by replacing $\R$ with $S^1$ to consider ramified 4d KW theory on $M_3 \times S^1$ with a knot $K \subset M_3$, we will physically define a Casson-type knot invariant of $M_3$
\begin{equation}
  \label{summary:eq: KW knot Floer: Casson n para Higgs: casson knot invariant}
  \boxed{
    \lambda^G_{\text{KW}}(M_3, K)
    \coloneq \chi \left( \text{HF}^{\text{KW}}(M_3, K, G) \right)
  }
\end{equation}
in \eqref{eq: KW knot Floer: Casson n para Higgs: casson knot invariant}.
Via the KW knot Atiyah-Floer correspondence in \eqref{summary:eq: KW knot Floer: Casson n para Higgs: HF = HSF}, this invariant can be equivalently expressed as
\begin{equation}
  \label{summary:eq:KW knot floer: Casson n para Higgs: count of Lag branes}
  \boxed{
    \lambda^G_{\text{KW}}(M_3, K)
    = \chi \left(
      \text{HSF}^{\text{Int}} \left( \mathcal{M}^{G, \Sigma^{\vec{p}}_{M_3}}_{\text{Higgs}}, {L}_0, {L}_1 \right)
    \right)
  }
\end{equation}
in \eqref{eq:KW knot floer: Casson n para Higgs: count of Lag branes}, which is a signed count of complex-Lagrangian intersections in $\mathcal{M}^{G, \Sigma^{\vec{p}}_{M_3}}_{\text{Higgs}}$!

In \autoref{sec:FS-type A-infty of knots}, we will first recast the ramified 5d HW theory on $M_3 \times \R_\tau \times \R_t$ with $D = K \times \R_\tau$ where $K \subset M_3$ is a knot, as a 2d gauged A-twisted Landau-Ginzburg (LG) model on $\R_\tau \times \R_t$ in the space $\mathscr{A}'_3$ of irreducible ramified fields on $M_3$. We then find that its $\mathcal{Q}$-cohomology spectrum would be generated by $\tau$-invariant LG $\mathscr{A}^{\prime \varsigma}_3$-soliton strings in the equivalent 2d gauged A-twisted LG model.

By further recasting the equivalent 2d gauged A-twisted LG model as a 1d LG SQM on $\R_\tau$, we will obtain
\begin{equation}
  \label{summary:eq:FS:Hom = HF}
  \boxed{
    \text{Hom} \left( \mathfrak{C}^{\prime I}_{\text{H}}(\varsigma), \mathfrak{C}^{\prime J}_{\text{H}}(\varsigma) \right)_{\pm}
    \Longleftrightarrow
    \text{HF}^G_{*} \left( p^{\prime IJ}_{\pm}(\varsigma) \right)
  }
\end{equation}
in \eqref{eq:FS:Hom = HF}, where $\text{HF}^G_{*} ( p^{\prime IJ}_{\pm}(\varsigma) )$ is a Floer homology class generated by the intersections $p^{\prime IJ}_{\pm}(\varsigma)$ of left and right thimbles that represent LG $\mathscr{A}^{\prime \theta}_3$-soliton strings, which themselves can be described as morphisms $\text{Hom} ( \mathfrak{C}^{\prime I}_{\text{H}}(\varsigma), \mathfrak{C}^{\prime J}_{\text{H}}(\varsigma) )_{\pm}$ between its endpoints $\mathfrak{C}^{\prime *}_{\text{H}}(\varsigma)$ that correspond to $(t, \tau)$-independent solutions to the ramified, $\varsigma$-deformed 3d Hitchin equations
\begin{equation}
  \label{summary:eq:FS:ramified Hitchin config}
  \boxed{
    \begin{aligned}
      D \phi \sin \varsigma
      + (F - \phi \wedge \phi) \cos \varsigma
      &= - 2 \pi ( \gamma \sin \varsigma - \alpha \cos \varsigma ) \, \delta_K
      \\
      D \phi \cos \varsigma
      - (F - \phi \wedge \phi) \sin \varsigma
      &= - 2 \pi ( \gamma \cos \varsigma + \alpha \sin \varsigma ) \, \delta_K
      \\
      D \star \phi
      &= 2 \pi \beta \, ds \wedge \delta_K
    \end{aligned}
  }
\end{equation}
in \eqref{eq:FS:ramified Hitchin config}.

Via the equivalent 2d gauged A-twisted LG model, we can also interpret the normalized ramified 5d HW partition function as a sum over tree-level scattering amplitudes of LG $\mathscr{A}^{\prime \varsigma}_3$-soliton strings captured by the composition maps
\begin{equation}
  \label{summary:eq:FS:mu map}
  \boxed{
    \mu^{\mathfrak{m}}_{\mathscr{A}'_3}
    : \bigotimes_{i = 1}^{\mathfrak{m}} \text{Hom} \left( \mathfrak{C}^{\prime I_i}_{\text{H}}(\varsigma), \mathfrak{C}^{\prime I_{i + 1}}_{\text{H}} (\varsigma) \right)_{\text{in}}
    \longrightarrow \text{Hom} \left( \mathfrak{C}^{\prime I_1}_{\text{H}}(\varsigma), \mathfrak{C}^{\prime I_{\mathfrak{m} + 1}}_{\text{H}}(\varsigma) \right)_{\text{out}}
  }
\end{equation}
in \eqref{eq:FS:mu map}, where $\text{Hom} ( \mathfrak{C}^{\prime *}_{\text{H}}(\varsigma), \mathfrak{C}^{\prime *}_{\text{H}} (\varsigma) )_{\text{in}}$ and $\text{Hom} ( \mathfrak{C}^{\prime *}_{\text{H}}(\varsigma), \mathfrak{C}^{\prime *}_{\text{H}} (\varsigma) )_{\text{out}}$ represent incoming and outgoing LG $\mathscr{A}^{\prime \varsigma}_3$-soliton strings, respectively, as depicted in \autoref{fig:FS:scattering amplitude}.

Altogether, \eqref{summary:eq:FS:Hom = HF}--\eqref{summary:eq:FS:mu map} underlie a Fukaya-Seidel (FS) type $A_\infty$-1-category.
As the 1-objects $\mathfrak{C}^{\prime *}_{\text{H}}(\varsigma)$ are shown in \autoref{subsec:KW knot floer: KW knot Floer} to generate $\text{HF}^{\text{KW}, \varsigma}(M_3, K, G)$ , we have an FS-type $A_\infty$-1-category of $\text{HF}^{\text{KW}, \varsigma}(M_3, K, G)$!

Finally, we will perform a split of ramified 5d HW theory on $M_3 \times \R_\tau \times \R_t$ along a Heegaard surface $\Sigma_{M_3} \subset M_3$.
By topological invariance of the 5d theory under a BJSV reduction \cite{Bershadsky_1995} along $\Sigma_{M_3}$, we have an equivalence between
(i) ramified 5d HW theory on $M_3 \times \R_\tau \times \R_t$
and (ii) a 3d A-model on $I \times \R_\tau \times \R_t$ with hyperk\"{a}hler target the parabolic Hitchin space $\mathcal{M}^{G,\varsigma,\Sigma^{\vec{p}}_{M_3}}_{\text{H}}$.
This will allow us to obtain an Atiyah-Floer type correspondence of $A_\infty$-categories given by
\begin{equation}
  \label{summary:eq:FS:FS = Fuet}
  \boxed{
    \begin{tikzcd}[
      row sep=huge,%
      column sep=8em,%
      arrows=Leftrightarrow,%
      ampersand replacement=\&,%
    ]
      \text{FS} \left(
        \text{HF}^{\text{KW}, \varsigma}(M_3, K, G)
      \right)
      \arrow[r, "M_3 = M'_3 \bigcup_{\Sigma_{M_3}} M''_3"]
      \&
      \text{Fuet}_{(\sigma)} \left(
        L, \mathcal{M}^{G,\varsigma,\Sigma^{\vec{p}}_{M_3}}_{\text{H}}
      \right)
    \end{tikzcd}
  }
\end{equation}
in \eqref{eq:FS:FS = Fuet}, where the LHS is the above gauge-theoretic FS-type $A_\infty$-1-category of $\text{HF}^{\text{KW}, \varsigma}(M_3, K, G)$, and the RHS is a symplectic Fueter $A_\infty$-2-category of complex-Lagrangian branes $L$ in $\mathcal{M}^{G,\varsigma,\Sigma^{\vec{p}}_{M_3}}_{\text{H}}$!

\subsubsection{Acknowledgements}

This work is supported in part by the MOE AcRF Tier 1 grant A-8003583-00-00.

\subsubsection{Tool Use Declaration}

Gemini was used for sourcing references.
No AI tools were used for any computation, typesetting and grammar, translation, creation of figures, or writing the code in this manuscript.

\section{5d Haydys-Witten Theory with Gukov-Witten Type Surface Operators}
\label{sec:5d HW theory with S.O.}

In this section, we will construct GW-type surface operators $D$ in the ordinary 5d HW theory on $M_4 \times \R$ studied in~\cite{er-2023-topol-n}, where $D \subset M_4$ in a closed, oriented four-manifold $M_4$, and obtain a ramified version of the HW equations which characterize a ramified 5d HW theory on $M_4 \times \R$.

% \subsection{5d $\mathcal{N} = 1$ Donaldson-Witten Theory with Surface Operators}
% \label{sec:5d twisted theories: DW}

% The relevant supersymmetric surface operator here, is that used in the 4d $\mathcal{N} = 2$ case [Gukov, knot homologies] where there are eight supercharges. Specifically, the surface operator has two parameters, $\alpha$ and $\eta$. These parameters characterize the surface operator as follows.

% \subsection{5d $\mathcal{N} = 2$ Haydys-Witten Theory with Surface Operators}
% \label{sec:5d twisted theories: HW}

\subsection{Constructing GW-type Surface Operators in 5d HW Theory}
\label{subsec:5d HW theory with S.O.: GW S.O.}

% The relevant supersymmetric surface operator here, is that used in the 4d $\mathcal{N} = 4$ case [Gukov-Witten, Langlands ramification] where there are sixteen supercharges. Specifically, the surface operator has four parameters, $\alpha$, $\beta$, $\gamma$, and $\eta$. These parameters characterize the surface operator as follows.

Let us now construct GW-type surface operators~\cite{gukov2007gaugetheoryramificationgeometric} in 5d HW theory on $M_5 = M_4 \times \R$ with a real, simple, compact gauge group $G$, where the preferred direction $\R$ is ``time'' with coordinate $t$. Following the prescription in~\cite{gukov2007gaugetheoryramificationgeometric}, let us consider $M_4 = \R^4$, with a surface operator $D \subset M_4$, where $D= \R^2$. Since 5d HW theory (like the 4d KW theory of~\cite{gukov2007gaugetheoryramificationgeometric}) is topologically-twisted, our definition will continue to hold even when we consider $M_4$ to be a general closed, oriented four-manifold.

\subsubsection{GW-type Surface Operators are Half-BPS}

Note that the GW-type surface operators $D$ in 5d $\mathcal{N} = 2$ HW theory on $M_4 \times \R$ are half-BPS.
This can be understood by an adaption of the arguments in \cite{gaiotto-2012-surfac-operat} as follows.

First, as the effective spacetime rotation group of spinors in (Euclidean) $M_4 \times \R$ is the subgroup $\mathrm{Spin}(4) \subset \mathrm{Spin}(5)$, the 5d $\mathcal{N} = 2$ spinors on $M_4 \times \R$ will decompose into two sets of 4d $\mathcal{N} = 2$ spinors, each of opposite chirality with respect to the 4d chirality operator.

Second, as spinor-supercharges and spinors transform under the same symmetry groups in a supersymmetric theory, this would mean that the 5d $\mathcal{N} = 2$ spinor-supercharges also decompose into two sets consisting of four spinor-supercharges: $\mathcal{Q}^\pm$ and $\widetilde{\mathcal{Q}}^\pm$, where
(i) $\mathcal{Q}$ and $\widetilde{\mathcal{Q}}$ are 4d $\mathcal{N} = 2$ spinor-supercharges of opposite chirality with respect to the 4d chirality operator,
and
(ii) the ``$\pm$'' superscript denotes their R-symmetry weight.

Third, note that the 5d $\mathcal{N}= 2$ R-symmetry group which is involved in the HW twist that defines 5d HW theory, is $U(1)_{\mathrm{R}} \times SU(2)_{\mathrm{R}}$ (which is associated with the specific branching $\mathrm{Spin}(5)_{\mathrm{R}} \rightarrow \mathrm{Spin}(2)_{\mathrm{R}} \times \mathrm{Spin}(3)_{\mathrm{R}} \cong U(1)_{\mathrm{R}} \times SU(2)_{\mathrm{R}}$).

Fourth, bearing in mind that the relevant $\mathrm{R}$-symmetry group is $U(1)_{\mathrm{R}} \times SU(2)_{\mathrm{R}}$ whence we can apply the analysis in \cite{gaiotto-2012-surfac-operat} to the $\mathcal{Q}^\pm$ pair, and similarly to the $\widetilde{\mathcal{Q}}^\pm$ pair, we find that the supercharges which are preserved along $D$ -- that is, the supercharges that remain on $D$ after imposing the condition that their supersymmetries leave the vacuum of the theory invariant -- span \emph{two} copies of 2d $\mathcal{N} = (2, 2)$ supersymmetry.

Finally, as two copies of 2d $\mathcal{N} = (2, 2)$ supersymmetry have 8 supercharges, whilst 5d $\mathcal{N} = 2$ supersymmetry has 16 supercharges, it would mean that $D$ preserves only half of the total ambient supercharges.
In other words, $D$ is a half-BPS surface operator.

% Notice that the space transverse to $D$ is $\R^3$. This means that from the perspective of $D$, the spacetime symmetry group (in Euclidean signature) is actually $\mathrm{Spin}(3)$ instead of the full $\mathrm{Spin}(5)$.
%
% As the dimension of the fundamental spinor representation of $\mathrm{Spin}(3)$ is half that of $\mathrm{Spin}(5)$, there would only be half as many spinor supercharges along $D$ as in the ambient 5d theory.
%
% In other words, $D$ would be a half-BPS surface operator.

\subsubsection{The Fields Which Will Be Singular Along $D$}

The BPS equations of 5d HW theory can, on $M_4 \times \R$, be expressed as~\cite{er-2023-topol-n}
\begin{equation}\label{eq:HW with SO: GW SO: HW BPS}
    \begin{aligned}
        F_{t\mu} +  D^{\nu}B_{\nu\mu} &= 0 \, ,\\
        F^{+}_{\mu\nu} - \frac{1}{4}[B_{\mu\rho}, B^{\rho}_{\nu}] - \frac{1}{2}D_{t}B_{\mu\nu} &= 0 \, ,
    \end{aligned}
\end{equation}
 where the coordinates along $M_4$ are $x^\mu$. They are also known as the HW equations~\cite{haydys2010fukaya, witten-2011-fiveb-knots}.

Thus, $D$ ought to introduce a singularity in the $A_\mu$, $A_t$, and $B_{\mu\nu}$ fields    of   HW theory. Specifically, there should now be additional terms, in the otherwise regular $A_\mu$, $A_t$, and $B_{\mu\nu}$ fields, which are defined in the neighborhood of $D$ that become singular along $D$.

\subsubsection{The Singularity of the $A_\mu$, $A_t$, and $B_{\mu\nu}$ Fields Along $D$}

To determine the form of these additional singular terms, one must bear in mind that they should (i) just like $D$, respect the spacetime symmetries of translational and rotational invariance in the directions normal to $D$; (ii) just like a Dirac-monopole singularity, result in a nontrivial monodromy of the gauge field around a closed loop linking $D$;  (iii) just like a Dirac-monopole singularity, be valued in the Cartan subalgebra of the gauge Lie algebra; (iv) be consistent with the self-duality of the $B_{\mu\nu}$ field in $M_4$;\footnote{The $B_{\mu\nu}$ field is, at the outset, self-dual in $M_4 \times \R$. However, since $\R$ is the preferred direction, it is equivalent to being self-dual in $M_4$. \label{ft: B self-dual on M4}} and (v) be invariant under the gauge symmetry along $D$.

In view of (i) and (ii), and the fact that the monodromy will not depend on which plane in the three-space normal to $D$ the closed loop would lie in, the singular term for the one-form $A$ ought to be given in terms of the one-forms $dz /z$ and $d\bar z / \bar z$, where $z = re^{i \theta}$ is a (holomorphic) coordinate on the plane $\R^2 \subset M_4$ normal to $D$. Since one can write $dz /z = dr/r + i d\theta$ and $d \bar z /\bar z = dr/r - i d\theta$, and since $dr/r = d(\mathrm{ln} \, r)$, because the field strength of the singular term must be nonvanishing along $D$, it would mean that $A$ ought to be modified as
\begin{equation}
\label{eq: GW SO: A-sing}
 \boxed{   A = \alpha d\theta \, + \, \mathrm{regular} }
 \end{equation}
where, in view of (iii), the parameter $\alpha$ is a real number that should be valued in the (physically conventional) real Cartan subalgebra $\mathfrak{t}$, and $d(d\theta) = 2\pi \delta_{D \times \R}$ is indeed nonvanishing along $D$ because $\delta_{D \times \R}$ is a delta-two-form that, although Poincar\'e dual to $D \times \R$, is nonetheless supported along $D \times \R$~\cite{Bott-Tu}. At any rate, the singular term in \eqref{eq: GW SO: A-sing} is invariant under translations and rotations in the directions normal to $D$, as required.

Similarly, in view of (i) and (iv), the singular term for the self-dual (in $M_4$) two-form $B$ ought to be given in terms of the two-forms $dw \wedge {dz/z}$ and $d\bar w \wedge {d \bar z/\bar z}$, where $w$ is a (holomorphic) coordinate on $D$, such that the 4d Hodge duals $\star_4(dw \wedge {dz/z}) = dw \wedge {dz/z}$ and $\star_4(d\bar w \wedge {d \bar z/\bar z}) = d\bar w \wedge {d \bar z/\bar z}$, as required. Thus, $B$ ought to be modified as
\begin{equation}
\label{eq: GW SO: B-sing prelim}
    B =  dw \wedge f \, \frac{dz}{z} +  d\bar w \wedge \bar f \, \frac{d\bar z}{\bar z}  \, + \, \mathrm{regular} \, ,
 \end{equation}
where $f$ is a complex combination of the real parameters.

Recalling from above that $dz/z$ and $d \bar z/\bar z$ can each be expressed in terms of $dr$ and $d\theta$, it would mean that $f$ ought to be made up of two parameters. An obvious choice would then be $f = \beta + i \gamma$ and $\bar f = \beta - i \gamma$, whence
\begin{equation}
\label{eq: GW SO: B-sing}
 \boxed{   B =  dw \wedge (\beta + i \gamma) \, \frac{d z}{ z} +  d\bar w \wedge (\beta - i \gamma) \, \frac{d\bar z}{\bar z} \, + \, \mathrm{regular}  }
 \end{equation}
where in view of (iii), the parameters $\beta$ and $\gamma$ are real numbers that should be valued in the (physically conventional) real Cartan subalgebra $\mathfrak{t}$.

Before we proceed further, note that $\alpha$ is distinct from $\beta$ and $\gamma$, in that it ultimately characterizes a monodromy $\mathrm{exp} (-\oint_{\mathcal{C}_\theta} A)$ of the gauge field as
\begin{equation}
\label{eq:GW SO: monodromy}
 \boxed{   \mathrm{exp} (-2 \pi \alpha)}
\end{equation}
 Notice that if we were to shift the $\mathfrak{t}$-valued $\alpha$ by an element of $\mathfrak{t}$ with purely integer entries, \eqref{eq:GW SO: monodromy} would be unchanged. Since this element can be identified with the cocharacter lattice $\Lambda_{\mathrm{cochar}}$, it would mean that $\alpha$ is effectively valued in $\mathfrak{t}/ \Lambda_{\mathrm{cochar}} = \mathbb{T}$, the Cartan subgroup of $G$.

 \subsubsection{The Parameters $(\alpha, \beta, \gamma, \eta)$ of the GW-type Surface Operator in HW Theory}

In summary, the classical parameters $(\alpha, \beta, \gamma)$, because they characterize a Dirac-monopole-like singularity whence they are like the magnetic charge of a 't Hooft operator, ought to be distinguished up to the action of the Weyl group $\mathcal{W}$ of $\mathbb{T}$ only, i.e.,
\begin{equation}
\label{eq:GW SO: parameters a,b,c}
    (\alpha, \beta, \gamma) \, \in \, (\mathbb{T} \times \mathfrak{t} \times \mathfrak{t}) / \mathcal{W} \, .
\end{equation}
In view of (v), \eqref{eq:GW SO: parameters a,b,c} would then mean that the gauge symmetry along $D$ ought to be $\mathbb{T}$.

Clearly, a GW-type surface operator is a 2d generalization of a 't Hooft operator. That said, it is also supposed to be a 2d generalization of a Wilson operator, where instead of the loop integral $\oint A$ of the gauge field, we have a surface integral $\eta \int_D F / 2\pi$ of the field strength~\cite{gukov2007gaugetheoryramificationgeometric}. Since $F$ would, over $D$, be the curvature two-form of a $\mathbb{T}$-bundle, one can repeat, verbatim, the arguments in~\cite[$\S$2.3]{gukov2007gaugetheoryramificationgeometric} to conclude that the quantum parameter $\eta$ (which introduces a phase in the path integral) must be valued in $\mathbb{T}^\vee$, the dual of the Cartan subgroup of $G$.

In sum, noting that $\mathcal{W}$ also acts on $\mathbb{T}^\vee$, the classical and quantum parameters of the GW-type surface operator in HW theory would be such that
\begin{equation}
\label{eq:GW SO: parameters a,b,c,e}
 \boxed{   (\alpha, \beta, \gamma, \eta) \, \in \, (\mathbb{T} \times \mathfrak{t} \times \mathfrak{t} \times \mathbb{T}^\vee) / \mathcal{W} }
\end{equation}

\subsection{The Ramified HW Equations on \texorpdfstring{$M_4 \times \R$}{M4 x R}} \label{subsec:HW with SO: Ramified HW eqn}

In the presence of the GW-type surface operator $D$, the regular HW equations in \eqref{eq:HW with SO: GW SO: HW BPS} would be modified. We shall term them the ramified HW equations. Let us now determine what they are.

To this end, note that because of the singularity in the $A$ and $B$ fields along $D$, in order for the path integral to remain finite so as to make physical sense, just like for the case of a 't Hooft operator, one would need to consider the fields in the complement $M_5 \setminus D$ of the neighborhood of $D$ whence they are nonsingular. This can be effected by replacing the $A$ and $B$ fields in the path integral with their ramified versions $A^\prime$ and $B^\prime$~\cite{Tan_2009}, where from \eqref{eq: GW SO: A-sing} and \eqref{eq: GW SO: B-sing}, they would be
\begin{equation}
\label{eq:HW with SO: GW SO: A'}
    A^\prime = A - \alpha d \theta  \, ,
\end{equation}
and
\begin{equation}
\label{eq:HW with SO: GW SO: B'}
  B^\prime = B - dw \wedge (\beta + i \gamma) \, \frac{d z}{ z} -  d\bar w \wedge (\beta - i \gamma) \, \frac{d\bar z}{\bar z} \, .
\end{equation}

In particular, the action would now be expressed in terms of the $A^\prime$ and $B^\prime$ fields, whence the corresponding BPS equations of the theory would be given by \eqref{eq:HW with SO: GW SO: HW BPS} but in terms of $A^\prime$ and $B^\prime$ instead. In other words, the BPS equations of the ramified 5d HW theory on $M_4 \times \R$ would be given by
\begin{equation}
\label{eq:HW with SO: GW SO: ramified HW BPS - prime}
    \begin{aligned}
        % F_{t\mu} +  D^{\nu}B_{\nu\mu} &= 0 \, ,\\
        % F^{+}_{\mu\nu} - \frac{1}{4}[B_{\mu\rho}, B^{\rho}_{\nu}] - \frac{1}{2}D_{t}B_{\mu\nu} &= 0 \, .
        % \\
        \star \iota_v F^\prime - D^\prime \star B^\prime &= 0
        \, ,
        \\
        \mathsf{P}_+ F' - \sigma(B^\prime, B^\prime) - \frac{1}{2} \, \iota_v D^\prime B^\prime &= 0
        \, ,
    \end{aligned}
\end{equation}
where
(i) $F^\prime = F - 2\pi \alpha \delta_{D \times \R}$ is a ramified version of the 5d field strength;\footnote{%
  This relation can be derived as follows. First, since $G$ is generally non-abelian, the singular field strength $F$ of the singular gauge field $A$ will be $F = d A + A \wedge A$. Second, from \eqref{eq:HW with SO: GW SO: A'}, we have $A = A^\prime + \alpha d \theta$, whence $F = (d A^\prime + A^\prime \wedge A^\prime) +  d(\alpha d \theta) + A^\prime \wedge \alpha d \theta + \alpha d \theta \wedge A^\prime + \alpha^2 d \theta \wedge d \theta$, where
   $d A^\prime + A^\prime \wedge A^\prime = F^\prime$ is the field strength of the nonsingular ramified gauge field $A^\prime$.
Third, note that (i) $d (\alpha d \theta) = 2 \pi \alpha \delta_{D \times \R}$ has a delta singularity,
  (ii) $A^\prime \wedge \alpha d \theta + \alpha d \theta \wedge A^\prime =  [A^\prime_{\mu}, \alpha] dx^{\mu} \wedge d\theta$ has a $1/r$ singularity,
  and (iii) $d \theta \wedge d \theta = 0$. Altogether, it would mean that $F = F^\prime + 2 \pi \alpha \delta_{D \times \R} + \dots$, where the ellipses are terms which are significantly less singular than $\delta_{D \times \R}$. In other words, we can write $F^\prime = F - 2 \pi \alpha \delta_{D \times \R}$.  \label{ft:F' up to less singular terms}
}
(ii) $\iota_v$ is an interior product with respect to the preferred vector along $\R$, i.e., $v = \pdv{}{t}$ since the coordinate on $\R$ is $t$;
(iii) $\sigma: \Omega^{2, +}(M_4 \times \R, \text{ad}(G)) \times \Omega^{2, +}(M_4 \times \R, \text{ad}(G)) \rightarrow \Omega^{2, +}(M_4 \times \R, \text{ad}(G))$ is a linear map;\footnote{%
  \label{ft:explicit expression for sigma}%
  On a Riemannian four-manifold $M_4$ with coordinates $x^{\mu}$ where $\mu \in \{1, \dots, 4\}$, the explicit expression for $\sigma(B^\prime, B^\prime)$ is $\sigma(B^\prime, B^\prime) = \frac{1}{8}[B^\prime_{\mu\rho}, B^{\prime \rho}_{\nu}] d{x^{\mu}} \wedge d{x^{\nu}}$.
}
and
% (iv) $\mathsf{P}_+ \coloneq \frac{1}{2} (\iota_v \star + 1) \iota_v \star$ with $\mathsf{P}_+ F'$ being the self-dual component of the projection of $F^\prime$ onto the four-space orthogonal to $v$, i.e., $M_4$.\footnote{%
(iv) $\mathsf{P}_+ \coloneq \frac{1}{2} (\iota_v \star + 1) \iota_v \star$, with $\mathsf{P}_+ F'$ being the self-dual component of $F^\prime$ in $M_4 \times \R$.\footnote{%
  \label{ft:iota star as a projection operator}%
  On $M_4 \times \R$, where $M_4$ is as described in \autoref{ft:explicit expression for sigma}, we have the equivalence $(\iota_v \star)^3 \rho \equiv \iota_v \star \rho$, where $\rho \in \Omega^2(M_4 \times \R)$.
  This equivalence implies that $\iota_v \star P_+ F' = P_+ F'$, i.e., $P_+ F'$ is self-dual in $M_4 \times \R$ (and thus  on $M_4$), hence the claim.
  % we have the equivalence $\iota_v \star F' \equiv \star_4 \mathsf{P}_4 F'$, where $\star_4$ is the Hodge star operator with respect to the metric $g_{M_4}$ on $M_4$, and $\mathsf{P}_4$ projects $r$-forms on $M_4 \times \R$ to $r$-forms on $M_4$.
  % On $M_4 \times \R$, where $M_4$ is as described in \autoref{ft:explicit expression for sigma}, we have the equivalence $\iota_v \star F' \equiv \star_4 \mathsf{P}_4 F'$, where $\star_4$ is the Hodge star operator with respect to the metric $g_{M_4}$ on $M_4$, and $\mathsf{P}_4$ projects $r$-forms on $M_4 \times \R$ to $r$-forms on $M_4$.
}
Note that to write the first line in \eqref{eq:HW with SO: GW SO: ramified HW BPS - prime}, we have made use of the fact that the self-duality of $B^\prime$ in $M_4 \times \R$ can be expressed as $B^\prime = \iota_v \star B^\prime$.\footnote{%
  \label{ft:explicit expression for star D star B}%
  % From the equivalence in \autoref{ft:iota star as a projection operator}, $B^\prime = \iota_v \star B^\prime$ implies that all components of $B^\prime_{t\mu}$ are identically zero.
  On $M_4 \times \R$, where $M_4$ is as described in \autoref{ft:explicit expression for sigma}, $B^\prime = \iota_v \star B^\prime$ implies that all components of $B^\prime_{t\mu}$ are identically zero.
  Hence, in the Riemannian indices of $M_4$, we have $\star D^\prime \star B^\prime = - \star_4 D \star_4 B^\prime = - D^{\prime\nu} B^\prime_{\nu\mu} d x^{\mu}$.
  This allows us to write the ramified version of the first line in \eqref{eq:HW with SO: GW SO: HW BPS} as $\iota_v F' - \star D' \star B' = 0$, which, via the fact that $\star \star \equiv 1$ on $M_4 \times \R$, can be equivalently written as the first line in \eqref{eq:HW with SO: GW SO: ramified HW BPS - prime}.
}

Bearing in mind (a) the expressions for $A^\prime$ and $B^\prime$ in \eqref{eq:HW with SO: GW SO: A'} and \eqref{eq:HW with SO: GW SO: B'}, (b) that $\star (dw \wedge dz/z) = dw \wedge  dz/z \wedge dt$ and $\star (d\bar w \wedge d\bar z/\bar z) = d\bar w \wedge  d\bar z/\bar z \wedge dt$; (c) that $d^2 =0$; (d) that $dz /z = dr/r + i d\theta$ and $d \bar z /\bar z = dr/r - i d\theta$, where $d(dr/r) = d(d(\mathrm{ln} \, r)) = 0$ whence $d(dz/z) = i d(d \theta) = 2\pi i \delta_{D \times \R}$ and $d(d\bar z/\bar z) = - i d(d \theta) = - 2\pi i \delta_{D \times \R}$; and (e) that the parameters $\alpha$, $\beta$, $\gamma$ would commute with one another,  we can also write \eqref{eq:HW with SO: GW SO: ramified HW BPS - prime}  as

\begin{equation}
  \label{eq:HW with SO: GW SO: ramified HW BPS - final}
  \boxed{
    \begin{aligned}
      \star \iota_v F
      - D \star B
      &= 2 \pi i \left[
        (\beta + i \gamma) dw
        - (\beta - i \gamma) d \bar{w}
      \right] \wedge \delta_{D \times \R} \wedge d t
      \\
      \mathsf{P}_+ F
      - \sigma(B, B)
      - \frac{1}{2} \iota_v D B
      &= 2 \pi \alpha \mathsf{P}_+ \delta_{D \times \R}
    \end{aligned}
  }
\end{equation}
These are the ramified HW equations on $M_4 \times \R$ due to a GW-type surface operator $D \subset M_4$.

\section{A Haydys-Witten Surface-Knot Floer Homology of Four-Manifolds}
\label{sec:5d HW theory with S.O.: HW surface-knot}

In this section, we will physically define a novel HW surface-knot Floer homology of a closed, oriented four-manifold $M_4$ via the $\mathcal{Q}$-cohomology of ramified 5d HW theory on $M_4 \times \R$, through an equivalent SQM model along $\R$ in the space of ramified fields on $M_4$.

\subsection{Ramified VW Theory on \texorpdfstring{$M_4$}{M4} at Fixed \texorpdfstring{$t$}{t}} \label{subsec:HW surface-knot: Ramified VW eqn}

Consider 5d HW theory on $M_5 = M_4 \times \R$ with a real, simple, compact gauge group $G$ and GW-type surface operator $D \subset M_4$, where the preferred direction $\R$ is ``time'' with coordinate $t$. As the theory is topological-twisted, its Hamiltonian is effectively zero, whence its $\mathcal{Q}$-cohomology spectrum of states would be $t$-invariant and thus, $t$-independent.  In particular, its spectrum of states would be captured by the $t$-independent ramified 4d theory along $M_4$ at any fixed $t$.

We would now like to determine what this ramified 4d theory is, because it will be relevant for later, as one can expect.  To this end, it would suffice to determine the BPS equations of the ramified 4d theory which characterize it. Clearly, these 4d equations will be given by the ramified HW equations in \eqref{eq:HW with SO: GW SO: ramified HW BPS - prime} but with the condition that (i) $t$ is fixed, i.e., $\partial_t \Phi$ = 0 for all fields $\Phi$, which can be effected by imposing $\mathcal{L}_v \Phi = 0$, where $\mathcal{L}_v \coloneq \iota_v d + d \iota_v$ is the Lie derivative; and (ii) the $t$-component of the gauge field will become a scalar on $M_4$. Specifically, they would be given by
\begin{equation}
\label{eq:HW Surface Floer: Ram VW: ramified VW BPS - prime}
    \begin{aligned}
        % F_{t\mu} +  D^{\nu}B_{\nu\mu} &= 0 \, ,\\
        % F^{+}_{\mu\nu} - \frac{1}{4}[B_{\mu\rho}, B^{\rho}_{\nu}] - \frac{1}{2}D_{t}B_{\mu\nu} &= 0 \, .
        % \\
        \star D^\prime C + D^\prime \star B^\prime &= 0
        \, ,
        \\
        \mathcal{P}_+ F' - \sigma(B^\prime, B^\prime) - \frac{1}{2} \, C \wedge B^\prime &= 0
        \, ,
        \\
    \end{aligned}
\end{equation}
on $M_4$, where
(i) $F^{\prime} = F - 2\pi \alpha \delta_D$ is a ramified version of the 4d field strength;
(ii) $C \coloneq A_t \in \Omega^0(M_4, \text{ad}(G))$ is a (smooth) scalar;
(iii) ``$\star$'' is now the Hodge star operator with respect to the metric $g_{M_4}$ on $M_4$;
(iv) $\mathcal{P}_+ \coloneq \frac{1}{2} (1 + \star)$, with $\mathcal{P}_+ F'$ being the self-dual component of $F'$ in $M_4$;
and (v) $A^\prime$ and $B^\prime$ are as defined in \eqref{eq:HW with SO: GW SO: A'} and \eqref{eq:HW with SO: GW SO: B'}.
Note that to write the second line of \eqref{eq:HW Surface Floer: Ram VW: ramified VW BPS - prime}, which is the second line of \eqref{eq:HW with SO: GW SO: ramified HW BPS - prime} at fixed $t$,  we have made use of the equivalence $\mathsf{P}_+ F' \equiv \mathcal{P}_+ F'$.\footnote{%
  On $M_4 \times \R$, we have $\iota_v \star_5 \rho \equiv \star \mathsf{P}_4 \rho$, where (i) ``$\star_5$'' is the Hodge star operator with respect to the metric on $M_4 \times \R$, (ii) $\rho \in \Omega^2(M_4 \times \R)$, and (iii) $\mathsf{P}_4$ projects $r$-forms on $M_4 \times \R$ to $r$-forms on $M_4$.
  Applying this to the definition of $\mathsf{P}_+$, and making use of the identity $\star \mathsf{P}_4 \star \mathsf{P}_4 \rho \equiv \mathsf{P}_4 \rho$, we will arrive at the equivalence $\mathsf{P}_+ \rho \equiv \mathcal{P}_+ P_4 \rho$.
  When restricted to $M_4$, i.e., fixed $t$, we have $\mathcal{P}_+ P_4 \rho = \mathcal{P}_+ \rho$, and thus $\mathsf{P}_+ \rho \equiv \mathcal{P}_+ \rho$.
  % Hence, the self-dual component of $F'$ in $M_4$ is $\mathcal{P}_+ F'$.
}

Notice that \eqref{eq:HW Surface Floer: Ram VW: ramified VW BPS - prime} is just a ramified version of the VW equations on $M_4$~\cite{Vafa_1994}, which then means that the 4d theory along $M_4$ at any fixed $t$ would be ramified 4d VW theory!

\subsubsection{The Ramified VW Equations on $M_4$}

Bearing in mind (a) the expressions for $A^\prime$ and $B^\prime$ in \eqref{eq:HW with SO: GW SO: A'} and \eqref{eq:HW with SO: GW SO: B'}; (b) that $\star B^\prime = B^\prime$ due to its self-duality;  (c) that $d^2 =0$; (d) that $dz /z = dr/r + i d\theta$ and $d \bar z /\bar z = dr/r - i d\theta$, where $d(dr/r) = d(d(\mathrm{ln} \, r)) = 0$ whence $d(dz/z) = i d(d \theta) = 2\pi i \delta_{D}$ and $d(d\bar z/\bar z) = - i d(d \theta) = - 2\pi i \delta_{D}$; and (e) that the parameters $\alpha$, $\beta$, $\gamma$ would commute with one another, we can also write \eqref{eq:HW Surface Floer: Ram VW: ramified VW BPS - prime}  as
\begin{equation}
  \label{eq:HW Surface Floer: Ram VW: ramified VW BPS}
  \boxed{
    \begin{aligned}
      \star D C
      + D \star B
      &= - 2 \pi i (\beta + i \gamma) dw \wedge \delta_D
      + 2 \pi i (\beta - i \gamma) d \bar{w} \wedge \delta_D
      \\
      \mathcal{P}_+ F
      - \sigma(B, B)
      - \frac{1}{2} C \wedge B
      &= 2 \pi \alpha \mathcal{P}_+ \delta_D
    \end{aligned}
  }
\end{equation}
These are the ramified VW equations on $M_4$ due to a GW-type surface operator $D \subset M_4$.

%  \begin{equation}
% \label{eq: HW Surface Floer: ram VW eqn}
% \begin{aligned}
%     F^{\prime+}_{\mu\nu} - \frac{1}{4}[B^\prime_{\mu\rho}, B^{\prime \rho}_{\nu}] = 0 \, , \\
%      D^{\prime \nu}B^\prime_{\nu\mu} = 0 \, .
% \end{aligned}
% \end{equation}

\subsection{An HW Surface-Knot Floer Homology of \texorpdfstring{$M_4$}{M4}}
\label{subsec:HW surface-knot: HW Surface FLoer Homology}

The BPS equations of the ramified 5d HW theory on $M_4 \times \R$ would be given by \eqref{eq:HW with SO: GW SO: HW BPS} but in terms of $A^\prime$ and $B^\prime$ as defined in \eqref{eq:HW with SO: GW SO: A'} and \eqref{eq:HW with SO: GW SO: B'}. Specifically, it can be expressed (in temporal gauge) as
\begin{equation}
\label{eq: HW knot floer: gradient flow on M5}
    \begin{aligned}
        \frac{d{A}^\prime_{\mu}}{dt} &= - D^{\prime \nu}B^\prime_{\nu\mu}\,,\\
        \frac{d{B}^\prime_{\mu\nu}}{dt} &=  2 (\mathcal{P}_+ F')_{\mu\nu} - \frac{1}{2}[B^\prime_{\mu\rho}, B^{\prime \rho}_{\nu}]\,.
    \end{aligned}
\end{equation}

\subsubsection{An Equivalent SQM Model in $\mathfrak{A}^\prime_4$}

From the perspective of an equivalent SQM model along $\R$~\cite{er-2023-topol-n}, \eqref{eq: HW knot floer: gradient flow on M5} can also be cast as the gradient flow equations
\begin{equation}
\label{eq:HW knot floer: gradient flow on frak space}
\boxed{   \begin{aligned}
        \frac{d{A}^{\prime a}}{dt} &= -g^{ab}_{{\mathfrak A}^\prime_4}\frac{\partial V_4(A^\prime, B^\prime)}{\partial A^{\prime b}}\\
        \frac{d{B}^{\prime a}}{dt} &= -g^{ab}_{{\mathfrak A}^\prime_4}\frac{\partial V_4(A^\prime, B^\prime)}{\partial B^{\prime b}}
    \end{aligned} }
\end{equation}
that describe its trajectory in $\mathfrak{A}^\prime_4$, the space of gauge-inequivalent irreducible $(A^\prime_{\mu},B^\prime_{\mu\nu})$ fields on $M_4$, where by comparing \eqref{eq:HW knot floer: gradient flow on frak space} with \eqref{eq: HW knot floer: gradient flow on M5}, we find that the potential is
\begin{equation}
\label{eq:HW floer:morse potential}
  \boxed{   V_4(A^\prime, B^\prime) = \int_{M_4} \, \text{Tr}\, \Big( - \mathcal{P}_+ F' \wedge \star B^\prime + \frac{1}{3}B^\prime \wedge (\star_3 (\mathscr{B}^\prime \wedge_3 \mathscr{B}^\prime)) \Big)}
\end{equation}
Here, $\mathscr{B}^\prime = \mathscr{B}^\prime_i d\gamma^i$ is a ramified one-form on an auxiliary $\R^3$ which corresponds to an interpretation of the ramified two-form $B^\prime$ on $M_4$ as a ramified differential form that only has 3 independent components (because of its self-duality),\footnote{Such a correspondence between a regular $\mathscr B$ and $B$ has also been exploited by Haydys in~\cite[eqn.~(37)]{haydys2010fukaya}, and us in~\cite{er-2023-topol-n}.}  where $\star_3$ and $\wedge_3$ are the Hodge star operator and exterior product on this auxiliary $\R^3$, respectively, such that the ramified one-form $\star_3 (\mathscr{B}^\prime \wedge_3 \mathscr{B}^\prime)$ on $\R^3$ can be interpreted as another ramified two-form $B'$ on $M_4$ whose components are $B'_{\mu \nu} \sim [B^\prime_{\mu\rho}, B^{\prime\rho}_{\nu}]$.

At any rate, the squaring argument~\cite{blau1993topological} tells us that the SQM would localize onto configurations which set the LHS and RHS of \eqref{eq:HW knot floer: gradient flow on frak space} to zero \emph{simultaneously}. In other words, the configurations that the SQM localizes onto are fixed critical points of the potential $V_4$ in ${\mathfrak A}^\prime_4$.

\subsubsection{Time-invariant Ramified VW Configurations on $M_4$}

These fixed critical points correspond to ramified VW configurations defined by the vanishing of the RHS of \eqref{eq: HW knot floer: gradient flow on M5} which are thus given by \eqref{eq:HW Surface Floer: Ram VW: ramified VW BPS} with $C =0$, i.e.,
\begin{equation}
  \label{eq:HW Surface Floer: HF^HW: ramified VW Configs}
  \boxed{
    \begin{aligned}
      D \star B
      &= - 2 \pi i (\beta + i \gamma) dw \wedge \delta_D
      + 2 \pi i (\beta - i \gamma) d \bar{w} \wedge \delta_D
      \\
      \mathcal{P}_+ F
      - \sigma(B, B)
      &= 2 \pi \alpha \mathcal{P}_+ \delta_D
    \end{aligned}
  }
\end{equation}
that are also time-invariant.\footnote{Via a straightforward ramified generalization of the arguments in~\cite[footnote~6]{er-2023-topol-n} for the ordinary 5d HW theory,
these ramified configurations would be isolated and nondegenerate as required for an appropriate choice of $G$, $M_4$ and $D$, which we will henceforth assume. \label{ft: VW config isolated}}

\subsubsection{An HW Surface-Knot Floer Homology of $M_4$}

Via a straightforward ramified generalization of the arguments in~\cite[$\S$3.2]{er-2023-topol-n} for the ordinary 5d HW theory, we can make the following claim.

The equivalent SQM model will physically define $\text{HF}^{\text{HW}}(M_4, D, G)$, a \emph{novel}  HW surface-knot Floer homology of $M_4$. Specifically, the \emph{time-invariant ramified VW configurations on $M_4$ in ${\mathfrak A}^\prime_4$}, i.e., the $t$-independent solutions to the 4d equations in \eqref{eq:HW Surface Floer: HF^HW: ramified VW Configs},  will generate the chains of the Floer complex with \emph{Morse functional} $V_4(A^\prime, B^\prime)$ in \eqref{eq:HW floer:morse potential}, where ramified HW flow lines, described by time-varying solutions to the \emph{gradient flow equations} \eqref{eq:HW knot floer: gradient flow on frak space}, are the Floer differentials such that the number of outgoing flow lines at each time-invariant ramified VW configuration on $M_4$ in ${\mathfrak A}^\prime_4$ is the degree of the corresponding chain in the Floer complex.

\section{A Derivation of an Unknot Detector for Topologically Knotted Spheres in \texorpdfstring{$S^4$}{S4}}
\label{sec:Unknot Detector}

In this section, we will physically derive from the HW surface-knot Floer homology of $M_4$ defined in the previous section, an unknot detector for topologically knotted spheres in $S^4$ which is a 4d analog of the unknot detector for knots in $S^3$ by Kronheimer-Mrowka in~\cite{kronheimer2010khovanovhomologyunknotdetector}.

\subsection{\texorpdfstring{$SU(2)$}{SU(2)} HW \texorpdfstring{$S^2$}{S2}-Knot Floer Homology of \texorpdfstring{$S^4$}{S4} and an \texorpdfstring{$SU(2)$}{SU(2)} Instanton Knot Floer Homology of \texorpdfstring{$S^3$}{S3}}
\label{subsec:Unknot detector:SU(2) HW surface floer on S4}

\subsubsection{$SU(2)$ HW $S^2$-Knot Floer Homology of $S^4$}

Let us now specialize the 5d HW theory with a GW-type surface operator $D \subset M_4$ in \autoref{subsec:5d HW theory with S.O.: GW S.O.} to $G = SU(2)$, $D = S^2$, and $M_4 = S^4$. According to \autoref{subsec:HW surface-knot: HW Surface FLoer Homology}, this would realize for us an $SU(2)$ HW $S^2$-knot Floer homology of $S^4$, $\text{HF}^{\text{HW}}(S^4, S^2, SU(2))$, generated by time-invariant ramified $SU(2)$ VW configurations on $S^4$.

% \subsubsection{Ramified $SU(2)$ Instantons on $S^4$}

Note that for $S^4$ which has zero Weyl curvature but nonetheless positive scalar curvature, a vanishing theorem tells us that the $B_{\mu\nu}$ field in the VW equations must be zero whence they would simplify to an instanton equation~\cite{Vafa_1994}. As such, this means that $\text{HF}^{\text{HW}}(S^4, S^2, SU(2))$ would actually be generated by time-invariant ramified $SU(2)$ instantons on $S^4$ defined by
\begin{equation}
\label{eq:Unknot Detector: ramified instanton}
    F^{\prime +}
    = F^{\prime +} - 2 \pi \alpha  \, \delta^+_{S^2}
    = 0
    \, .
\end{equation}
In particular, \eqref{eq: HW knot floer: gradient flow on M5} would, in this case, be given by
\begin{equation}
\label{eq:Unknot Detector: gradient flow on S4 x R}
    \begin{aligned}
        \frac{d{A}^\prime_{\mu}}{dt} &= 0\,,\\
        F^{\prime +}_{\mu\nu} &=  0\, ,
    \end{aligned}
\end{equation}
whence the corresponding trajectory in $\mathfrak{A}^\prime_4$ of the underlying SQM described by the gradient flow equations \eqref{eq:HW knot floer: gradient flow on frak space} would be given by
\begin{equation}
\label{eq:Unknot Detector: gradient flow on frak space (S4 x R)}
   \begin{aligned}
        \frac{d{A}^{\prime a}}{dt} &= 0 \, ,\\
        g^{ab}_{{\mathfrak A}^\prime_4}\frac{\partial V_4(A^\prime, \mathcal{B}^\prime )}{\partial \mathcal{B}^{\prime b}} &= 0 \, ,
    \end{aligned}
\end{equation}
where
\begin{equation}
\label{eq:HW instanton floer:morse potential}
  {   V_4(A^\prime, \mathcal{B}^\prime) = \int_{M_4} \, \text{Tr}\, \Big( F^{\prime +}\wedge \star \mathcal{B}^\prime  \Big)},
\end{equation}
and $\mathcal{B}^\prime$ is an an auxiliary ramified two-form field on $M_4$.

From \eqref{eq:Unknot Detector: gradient flow on frak space (S4 x R)}, one can see that the SQM is actually \emph{stationary} with no flow lines, where it is fixed at the critical points of the potential $ V_4(A^\prime, \mathcal{B}^\prime)$ which is a functional in $\mathfrak{A}^\prime_4$. As such, there is actually no differential for $\text{HF}^{\text{HW}}(S^4, S^2, SU(2))$, although it would still be generated by the critical points in $\mathfrak{A}^\prime_4$ which correspond to ramified $SU(2)$ instantons on $S^4$ satisfying \eqref{eq:Unknot Detector: ramified instanton}.

In fact, the critical points in $\mathfrak{A}^\prime_4$ are not isolated,\footnote{For the critical points to be isolated, the actual dimension of the moduli space of ramified $SU(2)$-instantons on $S^4$ with surface operator $S^2 \subset S^4$, must be zero. Now, the virtual dimension of the moduli space of ramified $SU(2)$-instantons on $M_4$ with surface operator $D \subset M_4$ is given by $8k^\prime - \frac{3}{2} (\chi + \sigma)$~\cite{tan-2011-super-surfac}, where for $M_4 = S^4$ and $D= S^2$, it will be $8k^\prime - 3$; this is never zero, since the ramified instanton number $k^\prime$ is an integer. As we only consider irreducible connections, and moreover, $H^2(S^4, \Z) = 0$, the virtual dimension will be the actual dimension, which is thus never zero, too. Hence, the critical points are not isolated.}  and the finite-dimensional critical manifold $\mathfrak{M}^\prime_4$ would actually consist of a disjoint union of submanifolds $\mathfrak{M}^{\prime}_{4,  \mu^i_{\text{HW}} }$ that are labeled by an integer  $\mu^i_{\text{HW}}$. In particular, $ V_4(A^\prime, \mathcal{B}^\prime)$ would actually be a Morse-Bott functional in $\mathfrak{A}^\prime_4$, with infinite-dimensional relative Morse index $\mu^i_{\text{HW}}$ associated to each $\mathfrak{M}^{\prime}_{4, \mu^i_{\text{HW}}}$ (computed via a spectral flow of the spatial slice of the linearized 5d ramified $SU(2)$ HW BPS operator from a reference point in $\mathfrak{A}^\prime_4$ of trivial $(A^\prime, \mathcal{B}^\prime)$ fields  to a chosen point in $\mathfrak{M}^{\prime}_{4, \mu^i_{\text{HW}}}$).

These two observations, and the fact that the critical points in $\mathfrak{M}^\prime_4$  correspond to supersymmetric ground states of the underlying 5d theory which are in a $\mathcal{Q}$-cohomology, then mean that $\text{HF}^{\text{HW}}(S^4, S^2, SU(2))$ ought to be given by the Morse-Bott homology of $\mathfrak{A}^\prime_4$, albeit one which has an internal differential in each $\mathfrak{M}^{\prime}_{4, \mu^i_{\text{HW}}}$ but no external differential in $\mathfrak{A}^\prime_4$.\footnote{To understand this claim, first, note that Morse theory where the critical manifold is finite-dimensional is also known as Morse-Bott theory; this has been developed in~\cite{AustinBraam1995}, and reviewed in~\cite[$\S$10.5.5]{Hori:2003ic}. Second, just like Morse theory, one can also generalize Morse-Bott theory to an infinite-dimensional space such as $\mathfrak{A}^\prime_4$, whence we would have a Morse-Bott (co)homology of $\mathfrak{A}^\prime_4$; this was suggested in~\cite{AustinBraam1995}, and implemented mathematically and physically in \cite{austin1995equivariant} and \cite[$\S$13.3.1]{Hori:2003ic}  in the context of  an infinite-dimensional space of gauge connections on a three-manifold and loop space, respectively. Finally, note that since there are no flow lines, it would mean that in~\cite[$\S$10.5.5, eq.~(10.359)]{Hori:2003ic}, $s$ therein can only be 0; in other words, there can only be an internal differential in each $\mathfrak{M}^{\prime}_{4, \mu^i_{\text{HW}}}$ but no external differential in $\mathfrak{A}^\prime_4$.} In other words, $\text{HF}^{\text{HW}}(S^4, S^2, SU(2))$ would actually be given by the Morse homology of $\mathfrak{M}^\prime_{4}$, whence it can simply be identified with the standard homology $H(\mathfrak{M}^\prime_{4}; \mathbb Z)$, i.e.,
\begin{equation}
\label{eq:unknot detector:HF(HW) = H(frak M)}
   \text{HF}^{\text{HW}}(S^4, S^2, SU(2))  \cong \bigoplus_i H \big(\mathfrak{M}^{\prime}_{4, \mu^i_{\text{HW}}}; \mathbb{Z}\big).
\end{equation}

\subsubsection{An Equivalent  $S^3_K \times I \times \R$ Five-Manifold}

A relevant fact at this point is that $S^4$ has as its equator, $S^3$. Thus, $S^4$ can be understood as an $S^3$ suspended over an interval $I$, where the $S^3$ has maximum size in the middle of $I$, but zero size at the ends of $I$. Likewise, $S^2 \subset S^4$ can be understood as a knot $K \subset S^3$ suspended over $I$, where $K$ has maximum size in the middle of $I$, but zero size at the ends of $I$.

Because 5d HW theory is topological, one can perform a Weyl-rescaling of the metric on the $S^3$-suspension to regard $S^4$ as $S^3 \times I$. In other words, one can equivalently consider the underlying five-manifold to be $S^3_K \times I \times \R$, where $S^3_K$ is the three-sphere with an embedded knot $K$.

In particular, if $K$ is topologically unknotted in $S^3_K$, $S^2$ will also be topologically unknotted in $S^4_{S^2}$. Indeed, if $K$ is topologically unknotted in $S^3_K$, it would mean that the fundamental group $\pi_1(S^3_K \setminus K ) \cong \mathbb{Z}$, and since we can equivalently express $\pi_1({S^4_{S^2} \setminus S^2})$ as $\pi_1\big(({S^3_K \times I) \setminus (K \times I)}\big) \cong \pi_1(S^3_K \setminus K )$, it would mean that $\pi_1({S^4_{S^2} \setminus S^2}) \cong \mathbb{Z}$ whence $S^2$ must also be topologically unknotted in $S^4_{S^2}$~\cite{freedman1990topology}.

This observation will be important shortly in \autoref{subsec:Unknot detector: Deriving the detector}.

% \subsection{$SU(2)$ Instanton Knot Floer Homology of $S^3$ and the Unknot}
% \label{subsec:Unknot detector: Instanton Floer on S3}

% \subsubsection{The Equivalent 5d $SU(2)$ HW Theory on $S^3_K \times I \times \R$}

\subsubsection{An $SU(2)$ VW Theory on $S^3_K \times I$}

The equivalent 5d $SU(2)$ HW theory on $S^3_K \times I \times \R$ should likewise define the $SU(2)$ HW $S^2$-knot Floer homology of $S^4$. Specifically, all time-invariant ramified $SU(2)$ instantons on $S^3_K \times I$, with appropriate boundary conditions at the ends of $I$, ought to generate the $SU(2)$ HW $S^2$-knot Floer homology of $S^4$.

Let us now determine the appropriate boundary conditions at the ends of $I$. Since the $S^3_K$ actually collapses to zero size at the ends of $I$ to form the poles of $S^4$ in the underlying geometry, it will mean that the gauge field $A^\prime_\mu (x)$ would actually be valued over a point at the ends of $I$, where the point cannot be displaced in the $I$-direction. In other words, if $\tau$ is a coordinate along $I$, at the ends of $I$, we have the boundary condition $dA^\prime_\mu / d\tau = 0$.

At any rate, since in the above SQM realization of the $SU(2)$ HW $S^2$-knot Floer homology of $S^4$, there is no trajectory along $\R$, it would mean that one can equivalently study the 4d theory on $S^3_K \times I$ at some arbitrary point on $\R$. This 4d theory ought to also capture the $SU(2)$ HW $S^2$-knot Floer homology of $S^4$.

To determine what this 4d theory is, it suffices to know what its BPS equations are. Its BPS equations would just be an $\R$-fixed specialization of the BPS equations of the  5d $SU(2)$ HW theory on $S^3_K \times I \times \R$. In other words, they are a specialization of \eqref{eq:Unknot Detector: gradient flow on S4 x R} where all derivatives in $t$ are set to zero; this would give us the VW equations. Thus, the 4d theory is $SU(2)$ VW theory.

Indeed, the spectrum of $SU(2)$ VW theory furnished by its $\mathcal{Q}$-cohomology, is dual to the RHS of \eqref{eq:unknot detector:HF(HW) = H(frak M)} whence it will have a one-to-one correspondence with the $SU(2)$ HW $S^2$-knot Floer homology of $S^4$.

\subsubsection{An $SU(2)$ Instanton Knot Floer Homology of $S^3$}

Just as in \autoref{subsec:HW surface-knot: HW Surface FLoer Homology} for the 5d theory, one can also appeal to an equivalent SQM interpretation of the $SU(2)$ VW theory on $S^3_K \times I$ to conclude that it actually realizes an $SU(2)$ instanton knot Floer homology of $S^3$. This claim can be justified as follows.

First, note that the ramified $SU(2)$ instanton equation, \eqref{eq:Unknot Detector: ramified instanton}, can, after regarding the $S^2$ therein as $K \times I$, be written (in temporal gauge) as
\begin{equation}
\label{eq:unknot detector: gradient flow S3 x I}
    \frac{\partial A^\prime_i}{d\tau} = - \frac{1}{2} \epsilon_{ijk}F^{\prime jk}.
\end{equation}
Here, $\{i,j,k\}$ are coordinates of $S^3_K$; the ramified gauge field is
\begin{equation}
\label{eq:unknot detector: A'}
    A^\prime = A - \alpha  d\theta,
    \end{equation}
where $\alpha$ is a real number valued in the generator
\begin{equation}
\label{eq:unknot detector: Cartan matrix}
    \begin{bmatrix}
  1 & 0 \\[1.0ex]
  0 & -1
\end{bmatrix}
\end{equation}
of the Cartan subalgebra $\mathfrak t$, and $\theta$ is the angular variable of the coordinate $z = re^{i\theta}$ of the plane in $S^3_K$ that is normal to the knot $K$, so the monodromy of $A^\prime$ around the meridian $m_K$ of $K$ would be
\begin{equation}
\label{eq:unknot detector: holonomy knot}
\rho(m_K) =
    \begin{bmatrix}
  e^{2\pi\alpha} & 0 \\[1.0ex]
  0 & e^{-2\pi\alpha}
\end{bmatrix} \, ;
\end{equation}
and  the corresponding field strength is
\begin{equation}
\label{eq:unknot detector: F'}
    F^\prime = F - 2\pi \alpha \delta_K,
\end{equation}
where $\delta_K \in H^2(S^3_K)$ is the Poincar\'{e} dual of $K$, with support in a tubular neighborhood of $K$.

Second, as VW theory is also a topological theory, one can stretch $I$ such that it will look like $\R$, albeit with the boundary condition $dA^\prime_i / d\tau = 0$ at $\tau = \pm \infty$. With this in mind, we can regard the four-manifold as $S^3_K \times \R$.

Third, from the perspective of the equivalent SQM along $\R$, \eqref{eq:unknot detector: gradient flow S3 x I} can also be written as the gradient flow equation
\begin{equation}
\label{eq:unknot detector: gradient flow on frak space}
{   \begin{aligned}
        \frac{d{A}^{\prime c}}{d\tau} &= -g^{cd}_{{\mathfrak A}^\prime_3}\frac{\partial V_3(A^\prime)}{\partial A^{\prime d}}\\
        \end{aligned} }
\end{equation}
that describes its trajectory in the space $\mathfrak{A}^\prime_3$ of all irreducible $A^\prime_i$ fields on $S^3_K$, where by comparing \eqref{eq:unknot detector: gradient flow on frak space} with \eqref{eq:unknot detector: gradient flow S3 x I}, we find that the potential is
\begin{equation}
\label{eq:unknot detector:morse potential}
  {   V_3(A^\prime) = \frac{1}{4 \pi^2} \int_{S^3_K} \, \text{Tr}\, \Big( A^\prime \wedge dA^\prime + \frac{2}{3} A^\prime\wedge A^\prime \wedge A^\prime \Big)},
\end{equation}
where $\text{Tr}(T^aT^b) = \delta^{ab}$ over the $SU(2)$ generators.

Fourth, by the squaring argument~\cite{blau1993topological}, the SQM would localize onto configurations which set the LHS and RHS of \eqref{eq:unknot detector: gradient flow on frak space} to zero \emph{simultaneously}. In other words, the configurations that the SQM localizes onto are time-invariant critical points of the potential $V_3 (A^\prime)$ which is a functional in ${\mathfrak A}^\prime_3$ -- these correspond to ramified $SU(2)$-flat connections defined by the vanishing of the RHS of \eqref{eq:unknot detector: gradient flow S3 x I} that are also time-invariant. Moreover, because of the boundary condition that  $dA^\prime_i / d\tau = 0$ at $\tau = \pm \infty$, it would mean that these time-invariant critical points are at $\tau = \pm \infty$.

In sum, the relations \eqref{eq:unknot detector: A'}--\eqref{eq:unknot detector:morse potential}, and our description thereof, realize an $SU(2)$ instanton knot Floer homology of $S^3$~\cite{KM2011KnotHomology},  $\text{HF}^{\text{Inst}}(S^3, K, SU(2))$, as claimed.

This result will be useful next.

\subsection{Deriving an Unknot Detector for Topologically Knotted Spheres in \texorpdfstring{$S^4$}{S4}}
\label{subsec:Unknot detector: Deriving the detector}

\subsubsection{The parameter $\alpha$ in the $SU(2)$ Instanton Knot Floer Homology of $S^3$}

Under large gauge transformations $g$ that act on the 3d gauge field in \autoref{subsec:Unknot detector:SU(2) HW surface floer on S4} as $A^\prime \to A^{\prime g} = g^{-1} A^\prime g + g^{-1} dg$, where $g$ cannot be continuously deformed to the identity, the corresponding Chern-Simons functional in $\mathfrak{A}^\prime_3$, $V_3(A^\prime)$, would transform as
\begin{equation}
\label{eq:unknot detector:large gauge tx of V3}
     V_3(A^\prime) \to  V_3(A^{\prime g}) = V_3(A^\prime) + W(g)  + W_K (g, \alpha) \, ,
\end{equation}
where the integer
\begin{equation}
    W(g) = -\frac{1}{12 \pi^2} \int_{S^3_K} \, \text{Tr} \big( (g^{-1}dg)^3 \big)
 \end{equation}
is the winding number, while
\begin{equation}
   W_K(g, \alpha) =  \frac{1}{4 \pi^2} \int_{S^3_K} \, \text{Tr} \big( d(A^\prime \wedge dg g^{-1}) \big)
   \end{equation}
is an additional contribution due to the knot $K$.

One can compute that
\begin{equation}
    \begin{split}
      W_K(g, \alpha) & =  \frac{1}{4 \pi^2} \int_{S^3_K} \, \text{Tr} \big( d(A \wedge dgg^{-1}) - \alpha \delta_K \wedge dgg^{-1} + \alpha d\theta \wedge (dgg^{-1}) \wedge (dgg^{-1}) \big) \\
    &=  - \frac{\alpha}{4 \pi^2} \int_{K} \, \text{Tr} \big(dgg^{-1}) + \frac{\alpha}{4 \pi^2} \int_{S^3_K} \text{Tr} \big(d\theta \wedge (dgg^{-1}) \wedge (dgg^{-1}) \big) \\
    & =   \frac{\alpha}{4 \pi^2} \int_{S^3_K} \text{Tr} \big(d\theta \wedge d(dgg^{-1} ) \big) \\
    & =  \frac{\alpha}{4 \pi^2} \int_{S^3_K \setminus K} \text{Tr} \big( d[\theta \wedge d(dgg^{-1} )] \big) + \frac{\alpha}{4 \pi^2} \int_{ N(K)} \text{Tr} \big( d[\theta \wedge d(dgg^{-1} )]  \big) \\
        & = \frac{\alpha}{2 \pi^2} \int_{T^2} \text{Tr} \big( \theta \wedge d(dgg^{-1} ) \big) \\
     & = - \frac{\alpha}{2 \pi^2} \int_{T^2} \text{Tr} \big( d\theta \wedge (dgg^{-1} ) \big) \\
        & =  \frac{\alpha}{2 \pi^2} \int_{T^2} \text{Tr} \bigg( \frac{\partial g}{\partial \psi} \, g^{-1}  d\psi \wedge d\theta \bigg) \, ,
\end{split}
\end{equation}
where $\theta$ and $\psi$ are the angular coordinates parameterizing the meridian and longitude 1-cycles of the $T^2$ boundary, respectively.

For large gauge transformations along the tubular neighborhood of $K$,\footnote{Recall that the gauge group reduces to its purely diagonal Cartan subgroup along the tubular neighborhood of ($D = S^2$ and hence) $K$.}
\begin{equation}
g=
    \begin{bmatrix}
        e^{(m \theta + n \psi)} & 0 \\[1.0ex]
        0 &  e^{-(m \theta + n \psi)}
    \end{bmatrix} \, ,
\end{equation}
where the integers $m$ and $n$ are winding numbers along the meridian and longitude 1-cycles of the $T^2$ boundary, respectively.

As such,
\begin{equation}
    \frac{\partial g}{\partial \psi} \, g^{-1} =
     \begin{bmatrix}
       n & 0 \\[1.0ex]
        0 &  -n
    \end{bmatrix} \, ,
\end{equation}
and since $\alpha$ is valued in the purely diagonal Cartan matrix \eqref{eq:unknot detector: Cartan matrix},
\begin{align*}
    W_K(g, \alpha)  & =   \frac{\alpha}{2 \pi^2} \int_{T^2} \text{Tr} \bigg( \frac{\partial g}{\partial \psi} \, g^{-1}  d\psi \wedge d\theta \bigg) \\
   & = \frac{\alpha n}{\pi^2} \int_{T^2} d\psi \wedge d\theta \\
   &= \frac{\alpha n}{\pi^2} \ (2\pi)^2  \\
   & = 4 \alpha n \, .
\end{align*}

Thus, we can also express \eqref{eq:unknot detector:large gauge tx of V3} as
\begin{equation}
\label{eq:unknot detector:large gauge tx of V3 FINAL}
     V_3(A^\prime) \to  V_3(A^{\prime g}) = V_3(A^\prime) + w  + 4 \alpha n \, ,
\end{equation}
where the integer $w = W(g)$.

% Notice that by Stokes' theorem, $V_3(A^\prime)$ can be expressed as
% \begin{equation}
%     V_3(A^\prime) = \frac{1}{8 \pi^2} \int_{S^3_K \times I} \, \text{Tr} \, (F^\prime \wedge F^\prime),
% \end{equation}
% which, in our context of a 4d VW theory that is topological, is equivalent to the 4d ramified instanton number on $S^4_{S^2}$, whence it must be an integer. In particular, its gauge-equivalent $V_3(A^{\prime g})$ must also be an integer.

Just as in the unramified case,  $V_3(A^{\prime g}) -V_3(A^\prime)$ ought be an integer. Thus, since $w$ and $n$ are integers, and since $0 < \alpha < 1$ is its effective range of values, from \eqref{eq:unknot detector:large gauge tx of V3 FINAL}, it must be that
\begin{equation}
\label{eq:unknot detector: alpha}
    \alpha = \frac{1}{4} \, .
\end{equation}

\subsubsection{Generators of the $SU(2)$ Instanton Knot Floer Homology of $S^3$ and the Unknot}

Recall from \autoref{subsec:Unknot detector:SU(2) HW surface floer on S4} that $\text{HF}^{\text{Inst}}(S^3, K, SU(2))$ would be generated by ramified $SU(2)$-flat connections on $S^3_K$ with corresponding curvature two-form  \eqref{eq:unknot detector: F'} and the monodromy around the meridian of $K$ given by \eqref{eq:unknot detector: holonomy knot}. In other words, these generators would correspond to the homomorphisms
\begin{equation}
\label{eq:unknot detector: pi to SU(2)}
  \rho: \,  \pi_1(S^3_K \setminus K) \to SU(2) \,
\end{equation}
from the fundamental group to $SU(2)$, which satisfy the monodromy constraint
\begin{equation}
\label{eq:unknot detector: holonomy constraint}
    \rho: \pi_1(S^3_K \setminus K)_{\text{meridian}}  \to SU(2)_{\text{traceless}} \, ,
\end{equation}
since \eqref{eq:unknot detector: holonomy knot} with $\alpha = 1/4$  would correspond to a traceless $SU(2)$ matrix.

Two useful facts to note at this point are that (i) $SU(2) \cong S^3$, whence $SU(2)_{\text{traceless}} \subset SU(2)$ would span its equator, i.e., $SU(2)_{\text{traceless}} \cong S^2$; and (ii) a gauge transformation of the monodromy, $U \rho(m_K) U^{-1}$, will just take $\rho(m_K)$ to another point in $S^2$, because $\text{Tr} (U \rho(m_K) U^{-1}) = \text{Tr} (\rho(m_K)) = 0$ (due to the cyclic property of the trace). In other words, there is, physically, just a single equivalence class of the monodromy constraint
\begin{equation}
\label{eq:unknot detector: holonomy constraint equiv class}
  \rho_{\text{eq}}: \pi_1(S^3_K \setminus K)_{\text{meridian}} \to SU(2)^{\text{eq}}_{\text{traceless}} \cong \text{pt} \, .
\end{equation}

At any rate, since $S^3_K$ is simply-connected, if $K$ is an \emph{unknot}, $K_U$, the only non-contractible loop in $S^3_{K_U} \setminus {K_U}$ would be around the meridian of $K_U$. In other words, the fundamental group of $S^3_{K_U} \setminus K_U$ would be described by the homomorphism
\begin{equation}
\label{eq:unknot detector: fundamental group}
   \pi_1(S^3_{K_U} \setminus K_U)_{\text{meridian}} \to \mathbb Z \, ,
\end{equation}
where the integer $\mathbb{Z}$ denotes the number of times the loop can wind around the meridian, either counter-clockwise or clockwise, if the integer is positive or negative.

Note that there is, mathematically, a single equivalence class of this homomorphism whose corresponding (canonical) generator of the fundamental group is a loop that winds around the meridian exactly once in the counter-clockwise direction, i.e.,
\begin{equation}
\label{eq:unknot detector: fundamental group equiv class}
   \pi_1(S^3_{K_U} \setminus K_U)_{\text{meridian}} \to \mathbb Z^{\text{eq}} = 1 \, .
\end{equation}

Notice that there is a one-to-one correspondence between \eqref{eq:unknot detector: fundamental group equiv class} and \eqref{eq:unknot detector: holonomy constraint equiv class}.
% (which is consistent with that between \eqref{eq:unknot detector: holonomy constraint} and \eqref{eq:unknot detector: fundamental group})
In other words, if $K$ is an unknot, the topology of $S^3_K \setminus K$ would mean that the only homomorphisms as defined by \eqref{eq:unknot detector: pi to SU(2)}--\eqref{eq:unknot detector: holonomy constraint} which are physically relevant would be described by \eqref{eq:unknot detector: holonomy constraint equiv class}.

\subsubsection{$SU(2)$ HW $S^2$-Knot Floer Homology of $S^4$ as  an Unknot Detector for Topologically Knotted Spheres in $S^4$}

As \eqref{eq:unknot detector: holonomy constraint equiv class} corresponds to a \emph{single} ramified $SU(2)$-flat connection on $S^3_K$, it would mean that there is only a \emph{single} generator for $\text{HF}^{\text{Inst}}(S^3, K_U, SU(2))$  whence there would be no differential.  As such, $\text{HF}^{\text{Inst}}(S^3, K_U, SU(2))$ would have rank 1, which reflects the corresponding result~in~\cite{kronheimer2010khovanovhomologyunknotdetector}.

Physically, this means that in the SQM which realizes $\text{HF}^{\text{Inst}}(S^3, K_U, SU(2))$, there is only one critical point in $\mathfrak{A}^\prime_3$ whence there are \emph{no} flow lines.

Recall that the flow lines are described by the gradient flow equation \eqref{eq:unknot detector: gradient flow on frak space}, whose solutions would also solve \eqref{eq:unknot detector: gradient flow S3 x I} and therefore, \eqref{eq:Unknot Detector: ramified instanton} -- the flow lines thus generate $\mathfrak{M}^{\prime}_{4, \mu^i_{\text{HW}}}$ on the RHS of \eqref{eq:unknot detector:HF(HW) = H(frak M)}  and hence, the corresponding   $\text{HF}^{\text{HW}}(S^4, S^2, SU(2))$. Thus, if there are no flow lines, there would be no nonzero solutions to \eqref{eq:Unknot Detector: ramified instanton} whence $\mathfrak{M}^{\prime}_{4, \mu^i_{\text{HW}}}$ would vanish -- in other words, we find, via \eqref{eq:unknot detector:HF(HW) = H(frak M)}, that there would be \emph{no} generators for $\text{HF}^{\text{HW}}(S^4, S^2_U, SU(2))$, where the topologically knotted sphere, $S^2_U$, can be understood as a suspension of the knot $K_U$ over an interval.

Last but not least, recall also from \autoref{subsec:Unknot detector:SU(2) HW surface floer on S4} that since $K_U$ is an unknot, so is $S^2_U$. In other words, $\text{HF}^{\text{HW}}(S^4, S^2, SU(2))$ would have no generators if $S^2$ is topologically unknotted!

The contrary is also true, in that for a nontrivial knot $K$ and therefore surface-knot $S^2$,  the abelian group $\mathbb{Z}$ in \eqref{eq:unknot detector: fundamental group} would be replaced by a non-abelian group whence there will be generators of $\text{HF}^{\text{HW}}(S^4, S^2, SU(2))$.

In short, we have an unknot detector for topologically knotted spheres in $S^4$ given by
\begin{equation}
\label{eq: Unknot detector: FINAL eqn}
\boxed{    \text{Rank} \, [ \text{HF}^{\text{HW}}(S^4, S^2, SU(2))] = 0 \quad \Longleftrightarrow \quad S^2 \ \text{unknotted}  }
\end{equation}

\section{A Derivation of \texorpdfstring{$\text{ECH} = \text{HM}$}{ECH = HM} and a Proof of the Weinstein Conjecture}
\label{sec:ECH=HM}

In this section, we will present, via ``ordinary'' surface operators in a 4d $\mathcal{N}=2$ reduction of 5d HW $SU(2)$ theory, a straightforward physical derivation of Taubes’ seminal ``ECH = HM'' theorem~\cite{taubes-2010-embed-contac-i, taubes-2010-embed-contac-ii, taubes-2010-embed-contac-iii, taubes-2010-embed-contac-iv, taubes-2010-embed-contac-v} which relates the embedded contact homology of a closed, oriented, contact three-manifold $M_3$, ECH, to its monopole Floer homology, HM. As an offshoot, we would be able to furnish a physical proof of the Weinstein conjecture~\cite{weinstein-1979-on-hypo} established by Taubes~\cite{Taubes_2007} that any closed, oriented, contact three-manifold possesses at least one periodic Reeb orbit.

\subsection{A 4d \texorpdfstring{$\mathcal{N} = 2$}{N = 2} Reduction of Ramified 5d HW \texorpdfstring{$SU(2)$}{SU(2)} Theory on \texorpdfstring{$M_4 \times S^1$}{M4 x S1}}
\label{subsec:ECH=HM:4d DW}

Let us now explain how to get 4d DW theory with surface operators~\cite{tan-2011-integ-over, tan-2011-super-surfac} from 5d HW theory with GW-type surface operators.

To this end, we will first perform a twisted KK reduction  to yield an underlying 4d $\mathcal{N} = 2$ gauge theory with certain massive fields, whose mass we will then set to infinity whence we can integrate them out to further yield a pure 4d $\mathcal{N} = 2$ gauge theory that will underlie 4d DW theory.

Specifically, let us consider 5d HW $SU(2)$ theory on $M_4 \times S^1$ with a GW-type surface operator $D \subset M_4$, where $S^1$ is the preferred direction. Let there also be a supersymmetry-breaking Scherk–Schwarz twist\footnote{The Scherk–Schwarz twist~\cite{Scherk:1979zr} is the mechanism of using global symmetries to modify the periodicity of fields around compact directions that will introduce mass terms which also break supersymmetry, that nevertheless leaves the Lagrangian single-valued.}  by a  $U(1)_{\mathrm{f}}$ subgroup of the R-symmetry group $SO(5)_{\mathrm{R}}$ of the underlying 5d $\mathcal{N}=2$ theory as we go around $S^1$, where $U(1)_{\mathrm{f}} \subset SU(2)_{\mathrm{f}} \subset SU(2)_{\mathrm{r}} \times SU(2)_{\mathrm{f}} \subset SO(5)_{\mathrm{R}}$.

Next, perform a KK reduction along the supersymmetry-breaking $U(1)_{\mathrm{f}}$-twisted $S^1$ to get from the 5d $\mathcal{N}=2$ theory, a non-maximally supersymmetric 4d theory. This 4d theory would be 4d $\mathcal{N}=2$ $SU(2)$ theory with an adjoint hypermultiplet of mass $m$.\footnote{This can be understood as follows. First, note that a KK reduction along a standard $S^1$ will give us a 4d $\mathcal{N}=4$ theory; this can also be interpreted as a 4d $\mathcal{N}=2$ theory with an adjoint hypermultiplet of mass $m=0$. Second, note that the 4d hypermultiplet is charged under the 5d $SU(2)_{\mathrm{f}}$ R-symmetry, while the 4d vector multiplet is charged (solely) under the 5d $SU(2)_\mathrm{r}$ R-symmetry; in other words, a $U(1)_{\mathrm{f}}$-twist as we go around the $S^1$ will only affect the 4d hypermultiplet. Third, for any 5d field $\Phi$ which descends to a field in the 4d hypermultiplet, a $U(1)_{\mathrm{f}}$-twist as we go around the $S^1$ of radius $R$ would mean that $\Phi(x^\mu, t + 2 \pi R) = g \cdot \Phi(x^\mu, t)$, where $g \in U(1)_{\mathrm{f}}$; since $g = e^{2\pi i \zeta Q_{\mathrm{f}}}$, where $\zeta$ is the global parameter while  $Q_{\mathrm{f}}$ is the $U(1)_{\mathrm{f}}$ charge, we ought to have the mode expansion solution $\Phi (x^\mu, t) = \sum_{n \in \mathbb Z} \Phi_n(x^\mu) \, \mathrm{exp} (i \frac{n + \zeta Q_{\mathrm{f}}}{R}t)$. Finally, on $M_4 \times S^1$, the kinetic term of $\Phi$ would split as $\partial_\mu \Phi \partial^\mu \bar\Phi + \partial_t \Phi \partial^t \bar\Phi$, and upon KK reduction along the $t$-direction, it is clear that the second term would contribute a mass term for the corresponding field in the 4d hypermultiplet where $m^2 = (\frac{n + \zeta Q_{\mathrm{f}}}{R})^2$; in other words, we have a 4d $\mathcal{N}=2$ theory with an adjoint hypermultiplet of mass $m \neq 0$, whence it can no longer be interpreted as an $\mathcal{N}=4$ theory.    }

Thereafter, let $m \to \infty$, so we can integrate out the infinitely massive hypermultiplet of fields to get a pure 4d $\mathcal{N} = 2$ $SU(2)$ theory. This would underlie 4d DW theory.

In short, through this 4d $\mathcal{N}=2$ reduction, we will get 4d DW theory with a surface operator $D \subset M_4$ that only has parameter $\alpha$.\footnote{The BPS equation of DW theory only involves the $A_\mu$ gauge field whose singularity is characterized solely by the parameter $\alpha$.}

\subsection{ECH via 4d DW Theory with ``Ordinary'' Surface Operators}
\label{subsec:ECH=HM:ECH from DW}

We shall now present a physical realization of embedded contact homology (ECH)~\cite{Hutchings_2006} via 4d DW theory with ``ordinary'' surface operators $C$ in symplectic $M_3 \times \R$, where closed, oriented $M_3$ is contact with $b_1(M_3) > 1$; $\R$ is ``time''; and $C = \Gamma \times \R$ such that $\Gamma \in H_1(M_3)$.

\subsubsection{Partition Function of  4d DW Theory with ``Ordinary'' Surface Operators on Symplectic $M_3 \times S^1$}

The virtual dimension of the moduli space of ramified $SU(2)$-instantons in 4d DW theory with a surface operator $D \subset M_4$ is given by the index~\cite{tan-2011-super-surfac}
\begin{equation}
\label{eq:index I_k'}
  I_{k'} = 8k' - \frac{3}{2} (\chi + \sigma).
\end{equation}
For it to be zero so that we can define the partition function, $Z_{\text{DW}}$, we must therefore have  (\emph{c.f.}~\cite[footnote 3]{tan-2011-super-surfac})
\begin{equation}
\label{eq:k'}
    k' = k + 2 \alpha l - \alpha^2 D \cap D = \frac{3}{16} (\chi + \sigma),
\end{equation}
where $k = - \frac{1}{8 \pi^2} \int_{M_4} \text{Tr} \, F \wedge F$ is the instanton number corresponding to the singular $SU(2)$ field strength $F$, and $l = - \int_D c_1(L) = \int_D \frac{F_L}{2\pi}$, where $F_L$ is the curvature of the complex line bundle $L$ that the $SU(2)$ gauge bundle $E = L \oplus L^{-1}$ reduces to along $D$.

Let us consider compact, symplectic $M_4 = M_3 \times S^1$, where $S^1$ is ``time''. Then, $\chi  = 0 = \sigma$. From \eqref{eq:k when alpha is 1}, this means that $k' = 0$, or
\begin{equation}
    k = - 2 \alpha l + \alpha^2 D \cap D.
\end{equation}

If we let $\alpha \to 1$ so that $D$ becomes an ``ordinary" surface operator $\Sigma$, we will have
\begin{equation}
\label{eq:k when alpha is 1}
    k = - 2l + \Sigma \cap \Sigma.
\end{equation}
Also, our ramified instanton equation will become
\begin{equation}
\label{eq:unramified instanton equation}
    F^+ = 2\pi \delta^+_\Sigma.
\end{equation}
Recall from \cite[$\S$4]{tan-2011-super-surfac} that $\delta^+_\Sigma$, a delta-two-form in $H^{2, +}(M_4, \Z)$, is the Poincar\'e dual
of a connected, non-multiply-covered, embedded, \emph{pseudoholomorphic} (complex) curve $\Sigma \subset M_4$ which obeys $\Sigma \cap \Sigma > 0$, with support in a
tubular neighborhood of $\Sigma$. Also from \cite[$\S$4]{tan-2011-super-surfac}, since we are considering $b_2^+ (M_4) = b_1(M_3) > 1$, we can write
$F^+ = 2 \pi c_1(\mathcal E)$, where $\mathcal E$ is some nontrivial complex line bundle with a self-dual ${\mathfrak u}(1)$-valued connection $A_\mathcal E$ and integral
curvature $c_1(\mathcal E)$. In other words, we can also express~\eqref{eq:unramified instanton equation} as
\begin{equation}
\label{eq:holomorphic curve equation}
    c_1(\mathcal E) = \delta_\Sigma.
 \end{equation}

Again, since for $M_4 = M_3 \times S^1$, we have $\chi =0 = \sigma$, the expression for the virtual dimension of the moduli space of \eqref{eq:holomorphic curve equation} will be $8k'$. For an ``ordinary'' surface operator $D= \Sigma$, as explained in \cite[$\S$2]{tan-2011-super-surfac}, one can perform a gauge transformation to shift $\alpha = 1$ in \eqref{eq:k'} to zero whence $k'$ will be physically equivalent to $k$. In other words, one can also regard the expression for the virtual dimension of the moduli space of \eqref{eq:holomorphic curve equation} to be $8k$. As this needs to be zero (so that the partition function can continue to be defined), it will mean that $k$ needs to be zero. Thus, the effective index which computes the necessarily zero virtual dimension of the moduli space would be $k$.

Notice that the moduli space of \eqref{eq:holomorphic curve equation} can also be interpreted as the moduli space of $\Sigma$ which are Poincar\'e dual to $c_1(\mathcal E)$. Hence, the effective index which computes the virtual dimension of the moduli space of pseudoholomorphic curves $\Sigma \subset M_4$ which are Poincar\'e dual to $c_1(\mathcal E)$, will, from \eqref{eq:k when alpha is 1}, be given by
\begin{equation}
    I_{\Sigma} = k = c_1(L^2)[\Sigma] +  \Sigma \cap \Sigma.
\end{equation}
From the adjunction formula that $\Sigma$ must obey~\cite[eqn.~(4.1)]{tan-2011-super-surfac}, and the fact that we ought to have $I_\Sigma = 0$, for our consideration of $\Sigma$,\footnote{Since in this section, we will only consider $\Sigma$'s where one dimension would be along ``time'' while the other would be a homology 1-cycle in $M_3$, for $M_4 = M_3 \times S^1$, $\Sigma$ is topologically of genus one. \label{choice of Sigma}} it would mean that $c_1(L^2) = c_1(K)$, where $K$ is the canonical line bundle on $M_4$. Hence, we can, after performing a convenient orientation reversal of $\Sigma$, also write
\begin{equation}
\label{eq:index I_Sigma}
    I_\Sigma = -c_1(K)[\Sigma] + \Sigma \cap \Sigma.
 \end{equation}
This expression for the index \emph{coincides} exactly with that derived purely mathematically in \cite[eqn. (1.4)--(1.5)]{hutchings-2010-embed-contac}.

In short, $Z^{\alpha \to 1}_{\text{DW}}$, the partition function of 4d DW theory with ``ordinary'' surface operators $\Sigma$ on compact, symplectic $M_3 \times S^1$, gives a physical realization of the mathematical theory of pseudoholomorphic curves $\Sigma$ embedded in compact, symplectic $M_3 \times S^1$ whose moduli space has virtual dimension $I_\Sigma$, as described in~\cite[$\S$1.4.1]{hutchings-2010-embed-contac}.

Generically, the partition function, given by a path integral with no operator insertions, can be computed by bringing down interaction terms in the action to absorb the fermion zero modes in the measure.
Effectively, this would lead to an integration of an Euler class of a vector bundle over the space of curves embedded in compact, symplectic $M_3 \times S^1$ whose zero-section, described by \eqref{eq:holomorphic curve equation}, would therefore span the subspace of pseudoholomorphic curves $\Sigma$ which are Poincar\'e dual to $c_1(\mathcal E)$.\footnote{One can understand this result by adapting the computation in~\cite[$\S$4.2]{Blau_1993} for $F^+ = 0$, to that for \eqref{eq:holomorphic curve equation}.} This observation will be relevant shortly.

\subsubsection{$Z^{\alpha \to 1}_{\text{DW}} = \text{Gr}$}

Note that since we have implicitly restricted ourselves to irreducible connections in \eqref{eq:unramified instanton equation}, the moduli space would be smooth whence its virtual dimension would coincide with its real dimension.
% \footnote{Recall from \autoref{sec:ECH=HM:4d DW} that irreducible connections correspond to setting the $\phi$ zero-modes (and therefore those of its fermionic superpartner) to zero. This then means that the cokernel in the underlying index formula which computes the virtual dimension, is empty. Consequently, the virtual dimension will coincide with the actual dimension.}
In other words, the moduli space will actually be made up of points, and the above-mentioned integration would reduce to a discrete summation of contributions over each point.

Indeed, as shown in \cite[$\S$4]{tan-2011-super-surfac}, $Z^{\alpha \to 1}_{\text{DW}}$ would be given by a signed count of the points in the zero-dimensional moduli space of \eqref{eq:holomorphic curve equation} of pseudoholomorphic curves $\Sigma$ which are Poincar\'e dual to $c_1(\mathcal E)$, such that
\begin{equation}
\label{eq:ECH=HM:Zdw=Gr}
    Z^{\alpha \to 1}_{\text{DW}} = \text{Gr}(c_1(\mathcal E)),
\end{equation}
where $\text{Gr}(c_1(\mathcal E))$ is the Gromov-Taubes invariant defined in \cite{taubes-1996-count-pseud} for a connected, non-multiply-covered, pseudoholomorphic curve in $M_4$ whose fundamental class is Poincar\'e dual
to $c_1(\mathcal E)$. In turn, this enabled one to furnish a physical derivation of Taubes' seminal ``SW = Gr'' theorem~\cite{Taubes2000} in~\cite{tan-2011-super-surfac}.

\subsubsection{Partition Function of 4d DW Theory with ``Ordinary'' Surface Operators on Symplectic $M_3 \times \R$}

Let us now consider noncompact, symplectic $M_4 = M_3 \times \R$, where $\R$ is ``time''. This is mathematically known as a symplectization of contact $M_3$ with symplectic form $\omega = d(e^t \lambda)$, where $t$ is the coordinate of $\R$, and $\lambda$ is a contact 1-form on $M_3$. Notice that one can obtain this noncompact $M_4$ by replacing the $S^1$ ``time'' in our previously compact $M_4$ with $\R$, whence the partition function, $Z^{\alpha \to 1}_{\text{DW}} = Z^{\text{ECH}}_{\text{DW}}$, can still be defined.\footnote{Fermion zero-modes of a TQFT have zero kinetic energy and are therefore static, i.e., they are time-invariant and thus time coordinate-independent. Hence, they are insensitive to the geometry of the time-direction. So, for a TQFT on $M \times S^1$, where $S^1$ is ``time'', if we were to replace $S^1$ with $\R$, the fermion zero-modes would not be affected; in particular, their difference would not change (even though their individual numbers might as some of them become non-normalizable). Therefore, the difference between fermion zero-modes on $M_3 \times \R$ would be the same as that on $M_3 \times S^1$, where in our case, it was zero (which corresponded to a zero virtual dimension of the underlying moduli space). Since the difference between fermion zero-modes is also zero on $M_3 \times \R$, the partition function can still be defined. \label{ft:index on MxR}} The superscript ``ECH'' will be clear soon enough.

At any rate, in general, if $M_4$ is noncompact, we do not have an index such as \eqref{eq:index I_Sigma}.\footnote{This is because the Atiyah-Singer index formula which gave us \eqref{eq:index I_k'} that, in turn, led us to \eqref{eq:index I_Sigma}, is only valid for compact $M_4$.} That said, it was shown in~\cite{Dragnev2004FredholmTA} that one can still define an index if asymptotic configurations on $\Sigma$ in $M_3$ at $\R = \pm \infty$ are specified, where the index would be given by an expression that is similar to what one would obtain from an index formula for compact manifolds with boundaries.

We can also understand this mathematical fact from the physical viewpoint. Firstly, since 4d DW theory is a TQFT, one can, without changing the theory, bring the two far ends of $M_3 \times \R$ finitely close to each other. Secondly, specifying asymptotic configurations on $\Sigma$  in $M_3$ at $\R = \pm \infty$ is equivalent to specifying boundary configurations on $\Sigma$. These two points then mean that if we specify asymptotic configurations on $\Sigma$ for 4d DW theory on $M_3 \times \R$, we can equivalently regard it as a boundary 4d DW theory  on compact $M_3 \times [-1,1]$ with $\Sigma$, where $M^-_3 = M_3 \times \{-1\}$ and $M^+_3 = M_3 \times \{1\}$ are the left and right boundaries, respectively. One can then proceed to use an index formula for a compact manifold with boundaries.

Clearly, the expression for the index should reduce to that given by \eqref{eq:index I_Sigma} if the boundary configurations on $\Sigma$ in $M_3^-$ and $M_3^+$ are identical, since this means that we can identify the two ends of $I$ whence we effectively have $M_4 = M_3 \times S^1$ again. This implies that the expression for the index should be \eqref{eq:index I_Sigma} plus two additional boundary terms that must cancel each other out when we have identical asymptotic configurations on $\Sigma$ in $M_3$ at $\R = \pm \infty$. We shall determine these additional integer-valued terms shortly, after we specify the geometry of $\Sigma$ completely.

\subsubsection{The Contact Geometry of $M_3$, Reeb Orbits, and its $\text{Spin}^c$-structure}

Before we proceed any further, it would be useful to review some essential mathematical facts from~\cite[$\S$1.1-$\S$1.2]{hutchings-2010-embed-contac} about the contact geometry of $M_3$, its Reeb orbits, and its $\text{Spin}^c$-structure.

First, $\lambda$, the contact 1-form on $M_3$, is such that $\lambda \wedge d\lambda > 0$ is the volume-form of $M_3$.

Second, $\lambda$ determines a Reeb vector field $R$, where $\lambda(R) = 1$ and $d\lambda (R, \, \cdot) = 0$. In particular, $\lambda$ lies along $R$.

%, while $d\lambda$ is ``normal'' to $R$.

Third, $\lambda$ also determines an oriented 2-plane field $\xi = \text{Ker}(\lambda)$, called a contact structure. This 2-plane $\xi$ of vector fields normal to $\lambda$ and thus $R$, will be oriented by $d\lambda$.

Fourth, a periodic Reeb orbit $\gamma_{R}$ is an orbit of $R$. It is a map $\gamma_R: \R/T\Z \to M_3$ with period $T > 0$, such that $\gamma_R'(t) = R(\gamma(t))$. Generically, $\lambda$ is nondegenerate, and so is $\gamma_R$.

Last but not least, $\text{Spin}^c$-structures of $M_3$ have a correspondence with equivalence classes of oriented 2-plane fields on $M_3$. In particular, its \emph{canonical} $\text{Spin}^c$-structure, $\mathfrak{s}_\xi$, will be furnished by $\xi$, its contact structure.

\subsubsection{The Geometry of $\Sigma$ and Periodic Orbits at its Ends}

For our purpose, we will consider $\Sigma = C = \Gamma \times \R$, where $\Gamma \subset M_3$ is a homology 1-cycle.\footnote{That $\Sigma$ will take this form in the rest of the section was already mentioned in \autoref{choice of Sigma}.} Specifically, at $\R = - \infty$, we have
\begin{equation}
\label{eq:ECH:Gamma-}
 \boxed{   \Gamma = \Gamma_- = \sum_i m_ia_i = [a], \quad \text{where} \quad [a] \in H_1(M_3)}
\end{equation}
and at $\R= \infty$, we have
\begin{equation}
\label{eq:ECH:Gamma+}
 \boxed{   \Gamma = \Gamma_+ = \sum_j n_jb_j = [b], \quad \text{where} \quad [b] \in H_1(M_3)}
\end{equation}
Here, the $a_i$'s and $b_j$'s are themselves distinct periodic (i.e., closed) orbits, and the $m_i$'s and $n_j$'s are positive integers that denote their corresponding multiplicity.

\subsubsection{The Index Determined by Periodic Orbits}

Now that we have specified the asymptotic geometry of $C$ in $M_3$ at $\R = \pm \infty$, we are ready to determine, in this case of $M_4 = M_3 \times \R$, the index $I_C$.

As mentioned earlier, the index $I_C$ ought to be given by \eqref{eq:index I_Sigma} (adapted to $M_3 \times \R$) plus two additional boundary terms $B([a])$ and $B([b])$ that must cancel each other out if $[a] = [b]$. That is, we ought to have
\begin{equation}
\label{eq:I_C}
    I_C = -c_1(K)[C]_{r} + C \cap_{r} C + B_{r} ([a]) - B_{r} ([b]),
\end{equation}
where the ``$r$'' subscript means that the particular expression is a relative one adapted to the open manifold $M_3 \times \R$.

One can further specify $I_C$ as follows. Firstly, recall that $\xi$ furnishes the canonical $\text{Spin}^c$-structure ${\mathfrak{s}}_\xi$ of $M_3$, where ${\mathfrak{s}}_\xi$ is just the canonical $\text{Spin}^c$-structure $\mathfrak{s}_0$ on $M_3 \times \R$ that is also $\R$-invariant. Secondly, note that  $c_1(\mathfrak{s}_0) = -c_1(K)$. Altogether, this means that one can express $-c_1(K)$  in \eqref{eq:I_C} as $c_1({\mathfrak{s}}_\xi) = c_1(\xi)$ to write
\begin{equation}
\label{eq:I_C - 2nd}
    I_C = c_1(\xi)[C]_{r} + C \cap_{r} C + B_{r} ([a]) - B_{r} ([b]),
\end{equation}
where like $K$, $\xi$ can be regarded as a complex line bundle here.

% What about $B_r(\Gamma_\pm)$? Note that $\Gamma_\pm \in H_1(M_3)$ is Poincar\'e dual to $d\lambda_\pm \in H^2(M_3)$.\footnote{To understand this, note that (i) $\lambda_\pm$ lies along $R_\pm$ whence it also lies along $\Gamma_\pm$ such that $\int_{\Gamma_\pm} \lambda_\pm > 0$, and (ii)  $\int_{M_3}\lambda_\pm \wedge d\lambda_\pm = \int_{\Lambda_\pm} \lambda_\pm  > 0$, where the 1-cycle $\Lambda_\pm$ is the Poincar\'e dual of $d \lambda_\pm$. Comparing (i) and (ii), one can conclude that $\Gamma_\pm$ is Poincar\'e dual to $d\lambda_\pm$.} Therefore, by Poincar\'e duality, $B_r(\Gamma_\pm)$ will depend on $d\lambda_\pm$. Notice that $d \lambda_\pm = \text{PD}[\Gamma_\pm]$  is just $\delta_C$ in $M_3$ at $\R = \pm \infty$, where  $\delta_C \propto d(d\theta_\pm)$ such that $\theta_\pm$ is the angular coordinate of the 2-plane locally normal to $\Gamma_\pm$ [R. Bott and L.W. Tu, “Diﬀerential Forms in Algebraic Topology”, Graduate Texts in Mathematics, Vol. 82, Springer.]; in other words, $B_r(\Gamma_\pm)$ ought to be characterized by how the fields of $\xi_\pm$ change as they go around the 2-planes.

What about $B_r(\Gamma_\pm)$? Notice that $\Gamma_\pm$ is Poincar\'e dual to the 2-form $\delta^\pm_C$, the restriction of $\delta_C$ to $M_3$ at $\R = \pm \infty$. Therefore, by Poincar\'e duality, $B_r(\Gamma_\pm)$ will depend on $\delta^\pm_C$. Since \eqref{eq:holomorphic curve equation} tells us that $\delta^\pm_C \propto dA^\pm_{\mathcal E}$, and since $\delta^\pm_C = d(d\theta_\pm)$, where $\theta_\pm$ is the angular coordinate of the 2-plane in $M_3$ that is locally normal to $\Gamma_\pm$~\cite{Bott-Tu}, $B_r(\Gamma_\pm)$ ought to depend on the change of $A^\pm_{\mathcal E} \propto d\theta_\pm$ whose direction is rotationally along the 2-plane. In particular, this means that $B_r(\Gamma_\pm)$ ought to compute the rotational change of the 2-plane fields $\xi_{\pm}$. As $B_r(\Gamma_\pm)$ is also supposed to characterize the global configuration of $\Gamma_\pm$, this change is that over a complete period of the periodic orbits. Such an integer-valued quantity is given precisely by the Conley-Zehnder index~\cite{ConleyZehnder1984}.

Thus, we can further express \eqref{eq:I_C - 2nd} as
\begin{equation}
\label{eq:ECH:I_C - final}
 \boxed{  I_C = c_1(\xi)[C]_{r} + C \cap_{r} C + {\text{CZ}}_{r} ([a]) - {\text{CZ}}_{r} ([b])}
\end{equation}
where
\begin{equation}
\label{eq:ECH:CZ(a) and CZ(b)}
 \boxed{  {\text{CZ}}_{r} ([a]) : =  \sum_i \sum^{m_i}_{k=1} \text{CZ}_r(a^k_i) \qquad {\text{CZ}}_{r} ([b]) : =  \sum_j \sum^{n_j}_{k=1} \text{CZ}_r(b^k_j)}
\end{equation}
and $\text{CZ}_r(\gamma^k)$ denotes the Conley-Zehnder index of the $k^{\text{th}}$ iterate of $\gamma$. This expression for $I_C$  \emph{coincides} exactly with that derived purely mathematically in \cite[eqn.~(1.9)--(1.10)]{hutchings-2010-embed-contac}.

In short, $Z^{\text{ECH}}_{\text{DW}}$, the partition function of 4d DW theory with ``ordinary'' surface operators  $C$ on noncompact, symplectic $M_3 \times \R$, gives a physical realization of the mathematical theory of pseudoholomorphic curves $C$ embedded in noncompact, symplectic $M_3 \times \R$ whose moduli space $\mathcal{M}_C$ has real dimension $I_C$,\footnote{The alert reader would have noticed that the dimension here is the real and not just virtual dimension. This is because as mentioned earlier, we have implicitly restricted ourselves to irreducible connections in~\eqref{eq:unramified instanton equation} whence the
moduli space $\mathcal{M}_C$ corresponding to ($M_3 \times S^1$ and thus) $M_3 \times \R$ (with boundary configurations at $\R = \pm \infty$ specified), would be smooth. In turn, this means that the virtual dimension would coincide with the real dimension. This also agrees with the mathematical results in~\cite{Dragnev2004FredholmTA}.} as described in~\cite[$\S$1.4.2]{hutchings-2010-embed-contac}.

%which orientates the 2-plane $\xi$

% Firstly, $\xi$ can be identified as an oriented rank 2 subbundle of the tangent bundle $TM_3$; this means that we can identify $K$ (the second exterior power of the cotangent bundle) with $\xi$.

\subsubsection{An Effective 2d Topological  A-Model}

From our observation following \eqref{eq:index I_Sigma}, $Z^{\text{ECH}}_{\text{DW}}$ would generically be given by an integration of an Euler class of a vector bundle over the space of curves embedded in noncompact, symplectic $M_3 \times \R$ whose zero-section spans the subspace $\mathcal{M}_C$ of pseudoholomorphic curves $C$ which are Poincar\'e dual to $c_1(\mathcal{E})$ that, in turn, can be identified with a class in $H^2(M_3)$.\footnote{By the K\"unneth formula, $H^n(M_3 \times \R) \cong \bigoplus_{p+q = n} H^p(M_3) \otimes H^q(\R)$; since $H^0(\R) = \Z$ and $H^{m \geq 1}(\R) = 0$, we have $H^n(M_3 \times \R) \cong  H^n(M_3) \otimes \Z$, i.e.,  $H^n(M_3 \times \R)$ can be identified with (an integer multiple of) $H^n(M_3)$. Since $c_1(\mathcal{E}) \in H^2(M_3 \times \R)$, it can be identified with  (an integer multiple of) a class in $H^2(M_3)$.} Clearly, such a class ought to be $\text{PD}[\Gamma]$, the Poincar\'e dual of $\Gamma \in H_1(M_3)$.

At any rate, this description of $Z^{\text{ECH}}_{\text{DW}}$ coincides exactly with that in~\cite{Wu_1995} -- in other words, our DW partition function $Z^{\text{ECH}}_{\text{DW}}$ with ``ordinary'' surface operators, is effectively a partition function $Z^{\text{ECH}}_{\text{A-model}}$ of a 2d topological A-model~\cite{Witten:1988xj} with worldsheet $C$ and target space $M_3 \times \R$ that localizes onto $\mathcal{M}_C$!

One can also understand the relation to this 2d topological A-model as follows. First, recall from $\S$\ref{subsec:ECH=HM:4d DW} that the kinetic action of the gauge field in 4d DW theory with ``ordinary'' surface operators can be written as
\begin{equation}
\label{eq:ECH: S_F'}
    S_{F^\prime} = \frac{1}{e^2} \int_{M_3 \times \R} {\text{Tr}}~F^\prime\wedge \star F^\prime \sim \int_{M_3 \times \R} \text{Tr}~\Big( \vert F \vert^2 - 4\pi F \cdot \delta_C \Big) + 4 \pi^2 \int_{M_3 \times \R}\delta_C \wedge \star \delta_C.
\end{equation}

Second, because one should continue to have a finite action on the RHS of \eqref{eq:ECH: S_F'}, we can drop the terms with singular $F$ therein, whence the action becomes
\begin{equation}
    S_{F^\prime} \sim  \int_C \star \delta_C \sim \int_C \sqrt{|g|}~dx^{i_3} \wedge dx^{i_4} ~\epsilon_{i_3i_4i_1i_2}~ \delta^{i_1i_2}_C,
\end{equation}
where $g$ is the metric on $M_3 \times \R$.

Third, let the local coordinates on $C$ be $(x^1, x^2)$, and its metric be $h$. Then, locally in $M_3 \times \R$,
\begin{equation}
  S_{F^\prime} \sim   \int_C \sqrt{|g|}~dx^{i_3} \wedge dx^{i_4} ~\epsilon_{i_3i_4i_1i_2}~ \delta^{i_1i_2}_C \sim \int_C \sqrt{|h|}~dx^{1} \wedge dx^{2}~\sqrt{|G|}~\epsilon_{12i_1i_2}~ \delta^{i_1i_2}_C,
    % \sim \int_C \sqrt{|g|}~dx^{1} \wedge dx^{2} ~\epsilon_{1234}~ \delta^{34}_C
\end{equation}
where $G$ is the metric on the space normal to $C$.

Fourth, note that because (i) $\epsilon_{12i_2i_1} = - \epsilon_{12i_1i_2}$ and $\delta^{i_1i_2}_C = - \delta^{i_2i_1}_C$ whence $\epsilon_{12i_1i_2}~ \delta^{i_1i_2}_C = \epsilon_{12i_2i_1}~ \delta^{i_2i_1}_C$, and (ii) $\delta_C$ is a two-form localized along $C$, we can express
\begin{equation}
    \sqrt{|G|}~\epsilon_{12i_1i_2}~ \delta^{i_1i_2}_C = \epsilon_{12} h^{\alpha \beta} G_{i_1i_2} \partial_\alpha \phi^{i_1} \partial_\beta \phi^{i_2} + \epsilon_{12} h^{\alpha \beta} G_{i_2i_1} \partial_\alpha \phi^{i_2} \partial_\beta \phi^{i_1} \sim h^{\alpha \beta} g_{ij} \partial_\alpha \phi^{i} \partial_\beta \phi^{j},
\end{equation}
where the last relation holds up to an irrelevant constant. Hence, we can also write
\begin{equation}
     S_{F^\prime} \sim \int_C dx^{1} dx^{2} ~\sqrt{|h|} ~h^{\alpha \beta} ~g_{ij} \partial_\alpha \phi^{i} \partial_\beta \phi^{j},
\end{equation}
which is the kinetic action of a 2d sigma model with worldsheet $C$ and target space $M_3 \times \R$.

Lastly, recall that $C$ is a supersymmetric (half-BPS) surface operator; hence, the 2d sigma model ought to also be supersymmetric with additional fermionic terms guaranteed and determined by supersymmetry. Therefore, since $C$ is a pseudoholomorphic curve in the underlying 4d DW theory which is topological, it would mean that the 2d sigma model is actually a 2d topological A-model with worldsheet $C$ and target space $M_3 \times \R$ whose partition function $Z^{\text{ECH}}_{\text{A-model}}$ ought to localize on $\mathcal{M}_C$!

% \footnote{By the Kunneth formula, $H_k(M_3 \times \R) \cong \bigoplus_{i+j = k} H_i(M_3) \otimes H_j(\R)$; since  $H_0(\R) = \Z$ and $H_{n \geq 1}(\R) = 0$, we have $H_k(M_3 \times \R) \cong H_k(M_3) \otimes \Z$ --- in other words,  $H_k(M_3 \times \R)$ can be identified as (an integer multiple of) $H_k(M_3)$. Similarly, $H^n(M_3 \times \R) \cong \bigoplus_{p+q = n} H^p(M_3) \otimes H^q(\R)$; since $H^0(\R) = \Z$ and $H^{m \geq 1}(\R) = 0$, we have $H^n(M_3 \times \R) \cong  H^n(M_3) \otimes \Z$ --- in other words,  $H^n(M_3 \times \R)$ can be identified as (an integer multiple of) $H^n(M_3)$.    }

% \footnote{To understand this, note that (i) $\lambda_\pm$ lies along $R_\pm$ whence it also lies along $\Gamma_\pm$ such that $\int_{\Gamma_\pm} \lambda_\pm > 0$, and (ii)  $\int_{M_3}\lambda_\pm \wedge d\lambda_\pm = \int_{\Lambda_\pm} \lambda_\pm  > 0$, where the 1-cycle $\Lambda_\pm$ is the Poincar\'e dual of $d \lambda_\pm$. Comparing (i) and (ii), one can conclude that $\Gamma_\pm$ is Poincar\'e dual to $d\lambda_\pm$.}

% Physically, the partition function, given by a path integral with no operator insertions, would generically be an integration of an Euler class of a certain bundle over the virtual dimension-zero moduli space of pseudoholomorphic curves $\Sigma$ embedded in symplectic $M_3 \times S^1$. This observation will be important shortly.

\subsubsection{SQM Intepretation of the Effective A-Model, Reeb Orbits, and a Physical Realization of ECH}

Notice that one can also interpret the 2d A-model with worldsheet $C = \Gamma \times \R$ and target space $M_3 \times \R$, as a 1d SQM along $\R$ with target space $\Gamma M_3$, the space of  all maps $\Gamma \to M_3$. This means that we can physically realize a certain symplectic Floer homology in $\Gamma M_3$ as follows.

First, the 2d BPS equation of the A-model which governs its trajectory, characterizes curves $C = \Gamma \times \R$ which are pseudoholomorphically embedded in $M_3 \times \R$. Thus, it can be written as
\begin{equation}
\label{eq:ECH:gradient flow:A-model}
   \frac{\partial \phi^i}{dt}  = - J^i_{\ j} \frac{\partial \phi^j}{\partial \tau},
\end{equation}
where $J^i_{\ j}$ is an almost complex structure on $M_3 \times \R$ which relates its metric $g_{ij}$ to its K\"ahler form $k_{ij}$ as $g_{ij} = J^n_{\ i}k_{n j}$, and $\tau$ is a coordinate along the homology 1-cycle $\Gamma$.

Second, as the 2d BPS equation \eqref{eq:ECH:gradient flow:A-model} also governs the trajectory of the SQM captured by a 1d gradient flow equation, this 1d gradient flow equation in $\Gamma M_3$ would be given by
\begin{equation}
\label{eq:ECH:gradient flow:SQM}
 \boxed{   \frac{\partial \Phi^a}{dt} = -g^{ab}_{\Gamma M_3} \frac{\partial \mathcal{A}(\Phi)}{\partial \Phi^b} }
\end{equation}
where $\Phi^a$ is a coordinate in $\Gamma M_3$; $g_{\Gamma M_3}$ is the metric on $\Gamma M_3$; and $\mathcal{A}(\Phi)$ is a potential function in $\Gamma M_3$.

Third, by comparing \eqref{eq:ECH:gradient flow:SQM} with \eqref{eq:ECH:gradient flow:A-model}, we find that
\begin{equation}
\label{eq:ECH:Morse functional prelim}
     \mathcal{A}(\Phi) = \int_{D^2} \phi^\ast(\omega),
\end{equation}
where $D^2$ is a disk filling the 1-cycle $\Gamma$.

Fourth, recall that $\omega = d(e^t \lambda)$, and note that the SQM is actually topologically-invariant, i.e., it ultimately does not depend on the coordinate $t$ of $\R$. Thus, we can conveniently pick $t=0$ and write $\omega = d \lambda$. In turn, this means that we can (via Stokes' theorem) equivalently write \eqref{eq:ECH:Morse functional prelim} as
\begin{equation}
\label{eq:ECH:Morse functional final}
 \boxed{\mathcal{A}(\Phi) = \sum_k l_k \int_{\gamma_k} \phi^\ast(\lambda)  }
\end{equation}
where we have used the expression $\Gamma = \sum_k l_k \gamma_k$ with positive integers $l_k$ and distinct periodic orbits $\gamma_k$ (which generalizes $\Gamma_{\pm}$ in \eqref{eq:ECH:Gamma-}--\eqref{eq:ECH:Gamma+} to any $t$).

Lastly, note that the SQM partition function would localize onto configurations that set both the LHS and RHS of \eqref{eq:ECH:gradient flow:SQM} to zero. Specifically, they correspond to time-invariant critical points of $\mathcal{A}(\Phi)$ that appear at the start and end of the SQM's gradient flow trajectory. It is clear from \eqref{eq:ECH:Morse functional final} that these critical points of $\mathcal{A}(\Phi)$ correspond to a $\lambda$ therein which obeys $d \lambda = 0$; in turn, this  would mean that $d\lambda(V_{\gamma_k}, \, \cdot) = 0$, where $V_{\gamma_k}$ is the vector field along the periodic orbit $\gamma_k$. Thus, since $d\lambda(V_{\gamma_k}, \, \cdot) = 0$ if and only if $V_{\gamma_k}$ is a Reeb vector field, it would mean that at the start and end of the SQM's trajectory where $\Gamma = \Gamma_-$ and $\Gamma = \Gamma _+$, respectively, the $a_i$'s and $b_j$'s in \eqref{eq:ECH:Gamma-}--\eqref{eq:ECH:Gamma+} must be periodic \emph{Reeb} orbits.

In sum, via (i) the gradient flow equation \eqref{eq:ECH:gradient flow:SQM}; (ii) the potential function $\mathcal{A}(\Phi)$ in \eqref{eq:ECH:Morse functional final}; (iii) the homology 1-cycles $\Gamma^{\text{Reeb}}_{-}$ and $\Gamma^{\text{Reeb}}_+$ in \eqref{eq:ECH:Gamma-} and \eqref{eq:ECH:Gamma+} that are associated with the start and end of the flow trajectory, respectively; and (iv) the index $I^{\text{Reeb}}_C$ in \eqref{eq:ECH:I_C - final}--\eqref{eq:ECH:CZ(a) and CZ(b)} that determine the number of time-varying flow lines emanating from each time-invariant critical point of $\mathcal{A}(\Phi)$, we have a physical realization of ECH where these time-invariant critical points that are periodic Reeb orbits would correspond to the $I^{\text{Reeb}}_C$-graded embedded contact homology classes $\text{ECH}_\ast (M_3, \xi, \Gamma^{\text{Reeb}}_{\pm})$ ``counted'' by the SQM partition function
\begin{equation}
\label{eq:ECH=HM:Zsqm=ECH(C)}
   Z^{\text{ECH}}_{\text{SQM}} = \sum_{\Gamma^{\text{Reeb}}_{\pm}}  \dim \text{ECH}_\ast(M_3, \xi, \Gamma^{\text{Reeb}}_{\pm}),
\end{equation}
while the time-varying flow lines would correspond to the differential of the chain complex!

% \subsection{DW = SW with Surface Operators: A Review}
% \label{subsec:ECH=HM:DW=SW}

% \begin{itemize}

%     \item Get details on ramified DW = SW formula from \cite{tan-2011-super-surfac}.

%     \item Conclude that $Z^\alpha_{\text{DW}} = Z^\alpha_{\text{SW}}$.

%     \item Get details on topological ramified SW theory  from \cite{tan-2011-integ-over} ( or if not, \cite{labastida-1995-topol-lagran})

% \end{itemize}

\subsection{Deriving Taubes' Seminal ``\texorpdfstring{$\text{ECH} = \text{HM}$}{ECH = HM}'' Theorem via ``Ordinary'' Surface Operators}
\label{subsec:ECH=HM:Taubes}

\subsubsection{HM via ``Ordinary'' Surface Operator $C$}

Recall from \eqref{eq:ECH=HM:Zdw=Gr} that on $M_3 \times S^1$,
\begin{equation}
\label{eq:ECH=HM:Z^alpha to 1_DW = Gr}
   Z^{\alpha \to 1}_{\text{DW}} = \text{Gr}(c_1(\mathcal E)).
\end{equation}

From (i) \cite[eq.~(4.19)]{tan-2011-super-surfac}, and the fact that $\mathfrak{s}$ therein is the canonical $\text{Spin}^{c}$-structure; (ii) the fact that the ``ordinary'' surface operator condition $\alpha \to 1$ is gauge-equivalent to $\alpha \to -1$ \cite[$\S$2.2]{tan-2011-super-surfac}; (iii) the relation \eqref{eq:holomorphic curve equation}; and (iv) the relation \eqref{eq:ECH=HM:Z^alpha to 1_DW = Gr}, we can also write
\begin{equation}
\label{eq:ECH:Z^alpha to 1_DW = SW}
  Z^{\alpha \to 1}_{\text{DW}} = \text{SW}(\mathfrak{s}_0 + \delta_C),
\end{equation}
where $\text{SW}(\mathfrak{s}_0 + \delta_C)$ is the SW invariant on $M_3 \times S^1$ for $\text{Spin}^{c}$-structure $\mathfrak{s}_0 + \delta_C$.

On $M_3 \times S^1$, the partition function of  4d SW theory with an ``ordinary'' surface operator $C$ that computes the RHS of \eqref{eq:ECH:Z^alpha to 1_DW = SW}, $Z^{\alpha \to 1}_{\text{SW}}$, would be an index $\mathrm{Tr}(-1)^F$, where $F$ is the grading of the supersymmetric ground states of the theory. In other words, the RHS of \eqref{eq:ECH:Z^alpha to 1_DW = SW} would be given by the Euler characteristic of the supersymmetric ground states. These supersymmetric ground states, which ``live'' on $M_3$, correspond, via an SQM interpretation of the theory on $M_3 \times \R$, to the ramified monopole Floer homology classes $\text{HM}_\ast(M_3, (\mathfrak{s}_0 + \delta_C)\vert_{M_3} )$ \cite{gukov2009surface} which are (i) generated by the time-invariant critical points of a Chern-Simons-Dirac functional ramified with an ``ordinary'' knot $\Gamma$ in $M_3$, (ii)  graded by the number of time-varying flow lines emanating from these critical points at $t= \pm \infty$, and (iii) ``counted'' by the SQM partition function $ Z^{\text{HM}}_{\text{SQM}}$. Altogether, this means that we can further write
\begin{equation}
\label{eq:ECH:Z^alpha to 1_DW = Chi}
  Z^{\alpha \to 1}_{\text{DW}} = \chi\bigg(\text{HM}(M_3, (\mathfrak{s}_0 + \delta_C)\vert_{M_3} )\bigg).
\end{equation}

Last but not least, recall that $\mathfrak{s}_0\vert_{M_3} = \mathfrak{s}_\xi$ and $\delta_C\vert_{M_3} = \text{PD}(\Gamma)$. Thus, on $M_3 \times \R$, where $ Z^{\alpha \to 1}_{\text{DW}}$ and  $ Z^{\alpha \to 1}_{\text{SW}}$ become $Z^{\text{ECH}}_{\text{DW}}$ and  $Z^{\text{HM}}_{\text{SQM}}$, respectively, \eqref{eq:ECH:Z^alpha to 1_DW = Chi} would be replaced by
\begin{equation}
\label{eq:ECH:Z^ECH_DW = HM}
    Z^{\text{ECH}}_{\text{DW}} = \sum_{\Gamma^\text{Reeb}_{\pm}}  \dim \text{HM}_\ast(M_3, \mathfrak{s}_\xi + \text{PD}(\Gamma^\text{Reeb}_{\pm}) ).
\end{equation}

\subsubsection{Deriving Taubes' Seminal ``ECH = HM'' Theorem}

Finally, since we demonstrated in \autoref{subsec:ECH=HM:ECH from DW} that $Z^{\text{ECH}}_{\text{DW}}$ is effectively given by $Z^{\text{ECH}}_{\text{SQM}}$, from their respective expressions in \eqref{eq:ECH:Z^ECH_DW = HM} and \eqref{eq:ECH=HM:Zsqm=ECH(C)}, it would mean that
\begin{equation}
\label{eq:ECH-HM:FINAL}
\boxed{ \text{ECH}_\ast(M_3, \xi, \Gamma^{\text{Reeb}}_{\pm}) \, \cong \, \text{HM}_\ast(M_3, \mathfrak{s}_\xi + \text{PD}(\Gamma^\text{Reeb}_{\pm}) ) }
\end{equation}
Hence, we have a physical derivation of Taubes' seminal ``ECH = HM'' theorem~\cite{taubes-2010-embed-contac-i, taubes-2010-embed-contac-ii, taubes-2010-embed-contac-iii, taubes-2010-embed-contac-iv, taubes-2010-embed-contac-v}!

\subsection{Proving the Weinstein Conjecture via ``Ordinary'' Surface Operators}
\label{subsec:ECH=HM:Weinstein}

\subsubsection{The Weinstein Conjecture}

The Weinstein conjecture established by Taubes~\cite{Taubes_2007}, states that any closed, oriented, contact three-manifold must possess at least one periodic Reeb orbit.

\subsubsection{Proving the Weinstein Conjecture via ``Ordinary'' Surface Operator $C$}

Via our physical derivation of \eqref{eq:ECH-HM:FINAL}, we have, on closed, oriented, contact $M_3$, the relation ECH = HM.  Furthermore, since $b_1(M_3) > 1$, there would not be any wall-crossing phenomena. In particular, the relation would hold without variation.

As ECH is generated by periodic Reeb orbits in $M_3$, it would mean that if HM is non-empty, the Weinstein conjecture would be true for $M_3$.

In order to ascertain if HM is empty or not, let us return to the 4d SW theory with an ``ordinary'' surface operator $C$ on $M_3 \times S^1$, where as explained towards the end of \autoref{subsec:ECH=HM:Taubes}, the partition function would be given by
\begin{equation}
\label{eq:ECH-Weinstein:Z^alpha to 1_SW = Chi}
  Z^{\alpha \to 1}_{\text{SW}} = \chi\bigg(\text{HM}(M_3, (\mathfrak{s}_0 + \delta_C)\vert_{M_3} )\bigg).
\end{equation}
Clearly, if $Z^{\alpha \to 1}_{\text{SW}}$ exists, which is something we have only assumed and not determined hitherto, it would mean that HM is non-empty.
For $Z^{\alpha \to 1}_{\text{SW}}$ to exist, because it is a partition function, it cannot have any operators in the path integral to absorb any ``excess'' fermion zero modes that may be present in the path integral measure; there therefore cannot be any ``excess'' fermion zero modes, whence the virtual dimension of the relevant ramified SW moduli space that the path integral localizes onto must be zero. This is indeed the case, as we shall now explain.

First, the virtual dimension of the relevant ramified SW moduli space is $d_{\kappa^\prime} = \frac{1}{4} (\kappa^\prime \cdot \kappa^\prime  - 2 \chi - 3 \sigma )$ \cite[eq.~(2.33)]{tan-2011-super-surfac}, where $\kappa^\prime$ is proportional to the first Chern class of the $\text{Spin}^c$-structure $\mathfrak{s}_0 - \alpha \delta_C$. Second, since $\chi =0 = \sigma$ on $M_3 \times S^1$, we actually have $d_\kappa = \kappa^\prime \cdot \kappa^\prime /4$. Moreover, since $\alpha \to 1$ in our ``ordinary'' case, $\alpha$ is actually gauge-equivalent to $\alpha + \Z$ \cite[$\S$2.2]{tan-2011-super-surfac}; hence, we can also write $d_\kappa \propto c_1(\mathfrak{s}_0) \cdot c_1(\mathfrak{s}_0)$. Third, $c_1(\mathfrak{s}_0) \cdot c_1(\mathfrak{s}_0) = 2 \chi + 3 \sigma = 0$. Thus, $d_\kappa = 0$, as claimed.

Therefore, $Z^{\alpha \to 1}_{\text{SW}}$ will exist, and HM would be non-empty. In turn, by our physically established ECH = HM relation, it would mean that closed, oriented, contact $M_3$ will possess at least one periodic Reeb orbit.

% Recall that $Z^{\alpha \to 1}_{\text{SW}}$ also computes $\text{SW}(\mathfrak{s}_0 + \delta_C)$. Therefore, if $\text{SW}(\mathfrak{s}_0 + \delta_C)$ is certainly nonvanishing, it would mean that HM is non-empty.

In other words, we have a physical proof of the Weinstein conjecture established by Taubes~\cite{Taubes_2007}!

\section{A Derivation of \texorpdfstring{$\text{HF} = \text{HM}$}{HF = HM} and the Meng-Taubes Theorem}
\label{sec:HF=HM}

In this section, we will present, via ``ordinary'' surface operators in an abelian 4d $\mathcal{N}=2$ reduction of 5d HW $SU(2)$ theory, a straightforward physical derivation of Kutluhan-Lee-Taubes’ seminal ``HF = HM'' theorem~\cite{kutluhan-2020-hm-i, kutluhan-2020-hm-ii, kutluhan-2020-hm-iii, kutluhan-2020-hm-iv, kutluhan-2020-hm-v} which relates the Heegaard Floer homology of a closed, oriented three-manifold $M_3$, HF, to its monopole Floer homology, HM. As an offshoot, we would be able to furnish a physical derivation of the Meng-Taubes theorem~\cite{meng-1996-milnor-torsion} which relates the SW invariant of $M_3$ to its Milnor-Turaev torsion.

% \subsection{Seiberg-Witten Theory with Surface Operators: A Review}
% \label{sec:KLT:sw review}

\subsection{An Abelian 4d \texorpdfstring{$\mathcal{N} = 2$}{N = 2} Reduction of Ramified 5d HW \texorpdfstring{$SU(2)$}{SU(2)} Theory on \texorpdfstring{$M_4 \times S^1$}{M4 x S1}}
\label{subsec:HF=HM:4d SW}

Let us now explain how to get 4d SW theory with surface operators~\cite{tan-2011-integ-over, tan-2011-super-surfac} from 5d HW theory with GW-type surface operators.

 First, let us consider 5d HW $SU(2)$ theory on $M_4 \times S^1$ with a GW-type surface operator $D \subset M_4$, where $S^1$ is the preferred direction.

Second, repeat the procedure in \autoref{subsec:ECH=HM:4d DW} to get 4d DW theory with a surface operator $D \subset M_4$ that only has parameter $\alpha$.

Third, set the VEV of the scalar fields in the vector multiplet of the ramified 4d DW theory at hand such that we would be at the singular points $u = \pm 1$ on the $u$-plane Coulomb moduli space. This would mean that at long distances, the $SU(2)$ gauge group would be broken to its abelian $U(1)$ maximal torus, and massless monopoles and dyons would appear.

Lastly, recall that the partition function of the parent ramified 5d HW $SU(2)$ theory is nonvanishing whence there are no operator insertions in the path integral. In turn, the resulting ramified 4d DW theory at $u = \pm 1$ without operator insertions, is, according to \cite[eq.~(4.9)]{tan-2011-super-surfac}, equivalent to ramified 4d SW theory (due to topological invariance which equates the short and long distance limits of the theory).

In short, through this abelian 4d $\mathcal{N}=2$ reduction, we will get 4d SW theory with a surface operator $D \subset M_4$ that only has parameter $\alpha$.

% To this end, we will first perform a KK reduction  to yield a certain 4d $\mathcal{N} = 4$ gauge theory, then proceed to reinterpret it as a 4d $\mathcal{N} = 2$ gauge theory with matter that will be 4d SW theory.

% Specifically, let us consider 5d HW $U(1)$ theory on $M_3 \times S^1 \times \R$ with a surface operator $D$, where again, $S^1$ is the preferred direction, and $D \subset M_3 \times \R$.

\subsection{Deriving Kutluhan-Lee-Taubes’ Seminal ``\texorpdfstring{$\text{HF} = \text{HM}$}{HF = HM}'' Theorem via ``Ordinary'' Surface Operators \label{subsec:HF=HM:KLT}}

\subsubsection{HM via ``Ordinary'' Surface Operator $\Sigma_g$}

Consider 4d SW theory on $M_3 \times S^1$ with an ``ordinary'' genus $g \geq 2$ surface operator $\Sigma_g \subset M_3$ where $\alpha \to 1$.  From \eqref{eq:ECH-Weinstein:Z^alpha to 1_SW = Chi}, its partition function would be given by
\begin{equation}
\label{eq:HF=HM:Z^alpha to 1_SW = Chi(HM)}
  Z^{\alpha \to 1}_{\text{SW}} = \chi\bigg(\text{HM}(M_3, \hat{\mathfrak{s}} )\bigg),
\end{equation}
where $\hat{\mathfrak{s}} = \mathfrak{s}_0\vert_{M_3} + \delta_{\Sigma_g}$ is the non-canonical $\text{Spin}^{c}$-structure on $M_3$, and the monopole Floer homology classes $\text{HM}_\ast(M_3, \hat{\mathfrak{s}})$ would be furnished by the supersymmetric ground states of the theory on $M_3 \times \R$.

If $b_1(M_3) > 1$, there would not be any wall-crossing phenomena, and \eqref{eq:HF=HM:Z^alpha to 1_SW = Chi(HM)} would hold without variation. We shall henceforth consider such an $M_3$.

\subsubsection{Heegaard Split of $M_3$ and a 2d Topological Open A-model}

Notice that one can do a Heegaard split of $M_3$ and write $M_3 \times \R = (M^\prime_3 \cup_{\Sigma_g} M^{\prime \prime}_3) \times \R$, where $\Sigma_g$ is a genus $g \geq  2$ Heegaard surface\footnote{The reason why $g \geq 2$, is because $b_1(M_3) \geq 2$ while $g \geq b_1(M_3)$ for a Heegaard surface.} that our ``ordinary'' surface operator wraps, while $M^\prime_3$ and $M^{\prime \prime}_3$ can be understood as $\Sigma_g$'s suspended over the intervals $I^\prime$ and $I^{\prime \prime}$, respectively.

Due to the topological invariance of 4d SW theory, one can do a Weyl-rescaling of the metric of the suspensions and write $M^\prime_3 = \Sigma_g \times I^\prime$ and $M^{\prime \prime}_3 = \Sigma_g \times I^{\prime \prime}$. In turn, this means that in the context of 4d SW theory, we can also write $M_3 \times \R = (\Sigma_g \times I^\prime \times \R) \cup (\Sigma_g \times I^{\prime \prime} \times \R)$ (see~\cite[Fig.~2]{gukov2009surface}).

Over the left and right blocks $\Sigma_g \times I^\prime \times \R$ and $\Sigma_g \times I^{\prime \prime} \times \R$, respectively, whose union make up $M_3 \times \R$, we have a 4d SW theory each. One can then proceed to exploit the topological invariance of the 4d theory to shrink $\Sigma_g$ via a BJSV reduction~\cite{Bershadsky_1995}. This yields a 2d topological open A-model each, whose target space is the symplectic moduli space of charge $q_x$ abelian vortices with spinor Higgs field on $\Sigma_g$~\cite[$\S$3.2]{Ashwinkumar_2021}, $\mathcal{M}^{q_x}_{\text{vort}}$ ,  with worldsheet $I^\prime \times \R$ and $I^{\prime\prime} \times \R$, respectively, where at the ends of $I^\prime$ and $I^{\prime \prime}$, there are Lagrangian branes (see \cite[Fig.~3]{Ashwinkumar_2021}).

In the above, the integer $q_x$ is derived from $x \in  H = H^2(M_3, \Z)/ \text{Tor}(M_3, \Z)$, the first Chern class of a torsion-free $\hat{\mathfrak{s}}$.\footnote{To understand this statement, first, note that $q_x$ is given by~\cite[eq.~(3.20)]{Ashwinkumar_2021} in the 2d A-model which is actually~\cite[eq.~(3.5)]{Ashwinkumar_2021} in 4d SW theory where $\mathscr{S} = C$ therein. Second, from   \cite[eq.~(3.6)]{Ashwinkumar_2021} in 4d SW theory, and our discussion of $d_{{\kappa}^\prime}$ in 4d SW theory at the end of \autoref{subsec:ECH=HM:Weinstein}, we find (along $M_3$) that  $x = c_1(\hat{\mathfrak{s}})$. Third, note that $ Z^{\alpha \to 1}_{\text{SW}}$ in \eqref{eq:HF=HM:Z^alpha to 1_SW = Chi(HM)}, which is equal to $SW(\mathfrak{s})$ of $M_3 \times S^1$ with $\text{Spin}^{c}$-structure $\mathfrak{s}$, will be zero if $\mathfrak{s}$ is not torsion-free~\cite{witten1994monopolesfourmanifolds}; this means that $\hat{\mathfrak{s}}= \mathfrak{s}\vert_{M_3}$ must also be torsion-free.}
For some $x$, the number of vortices, which is also given by the charge, would be $q_x = (2g-2) - d_x$, where $d_x = \int_{\Sigma_g} x$ is a non-negative integer.\footnote{The computation for $q_x$ is as follows. First, note that in the presence of an ``ordinary'' surface operator $\Sigma_g$, the formula for $q_x$ would be given by~\cite[eq.~(3.5)]{Ashwinkumar_2021} but with the field strength $F$ therein replaced by its ramified version $F- 2\pi \delta_{\Sigma_g}$ (in the same way that an instanton $F^+ = 0$ becomes a ramified instanton $F^+-2\pi \delta^+_\Sigma = 0$ in \eqref{eq:unramified instanton equation}). Second, by recalling that the condition $\alpha \to 1$ is gauge-equivalent to $\alpha \to -1$\cite[$\S$2.2]{tan-2011-super-surfac}, and that $2c_1(\mathfrak{s}_0) = c_1(K)$~\cite[$\S$4]{tan-2011-super-surfac}, we have $q_x = \int_{\Sigma_g} F_{\text{sw}}/2\pi + \Sigma_g \cup \Sigma_g = \int_{\Sigma_g} F_{\text{sw}}/2\pi + (2g -2 - c_1(K)\cdot[\Sigma_g]) = c_1(\mathfrak{s}_{\text{sw}} - 2\mathfrak{s}_0) \cdot [\Sigma_g] + (2g -2) = - c_1(\mathfrak{s}_x) \cdot [\Sigma_g] + (2g -2)$, where $\mathfrak{s}_x = \mathfrak{s}_0 + (\mathfrak{s}_0 -\mathfrak{s}_{\text{sw}})$. Third, note that since $\Sigma_g \subset M_3$, we have $c_1(\mathfrak{s}_x) \cdot [\Sigma_g] = c_1(\mathfrak{s}_x)\vert_{M_3} \cdot [\Sigma_g] = c_1(\hat{\mathfrak{s}}) \cdot [\Sigma_g]$, where $\hat{\mathfrak{s}} = \mathfrak{s}_x\vert_{M_3}$. In sum, we have $q_x = (2g-2)- d_x$, where $d_x = \int_{\Sigma_g} x$ and $x = c_1(\hat{\mathfrak{s}})$. Last but not least, notice that since $d_x$ is also an expression for a vortex number, albeit without any surface operator over $\Sigma_g$, it will necessarily be non-negative.}

At any rate, as the original 4d SW theory on $M_3 \times \R$ is a union of the left and right SW theories along the $\Sigma_g \times \R$ ``face'', the corresponding 2d open A-model must also be a union of the left and right 2d open A-models along the $\R$ ``face''. This would finally yield a \emph{single} 2d topological open A-model with worldsheet $I \times \R$ and Lagrangian branes $L_1$ and $L_2$ at the left and right end of the interval $I = I^\prime\cup I^{\prime \prime}$, respectively, after we identify $\R$ at the right end of $I^\prime$ with $\R$ at the left end of $I^{\prime \prime}$ and glue them.

\subsubsection{SQM Interpretation of the Open A-model, and a Physical Realization of HF}

Just like for the closed 2d A-model in \autoref{subsec:ECH=HM:ECH from DW}, we can also interpret the above 2d open A-model with worldsheet $I \times \R$ and target space $\mathcal{M}^{\Sigma_g, q_x}_{\text{vort}}$, as a 1d SQM along $\R$ with target space $I\mathcal{M}^{\Sigma_g, q_x}_{\text{vort}}$, the space of  all maps $I \to \mathcal{M}^{\Sigma_g, q_x}_{\text{vort}}$. This means that we can physically realize a certain symplectic Floer homology in $I\mathcal{M}^{\Sigma_g, q_x}_{\text{vort}}$.

It is mathematically well-known that the symplectic Floer homology in $IX$, where $X$ is a symplectic manifold, is the Lagrangian intersection Floer homology of $X$~\cite{floer1988morse}. Thus, the SQM partition function would ``count'' the Lagrangian intersection Floer homology classes of $\mathcal{M}^{\Sigma_g, q_x}_{\text{vort}}$.

In fact, one can understand this physically, too, as follows. Recall from \autoref{subsec:ECH=HM:ECH from DW} that the partition function of an SQM which interprets an A-model would localize onto configurations that set the RHS of \eqref{eq:ECH:gradient flow:SQM}, and thus that of \eqref{eq:ECH:gradient flow:A-model}, to zero; these are constant intervals whose endpoints can therefore be identified with each other, whence they correspond to the intersections of the Lagrangians in the A-model, thereby defining the Lagrangian intersection Floer homology classes of $\mathcal{M}^{\Sigma_g, q_x}_{\text{vort}}$.

A relevant fact at this point is the following. It is also mathematically well-known that $\mathcal{M}^{\Sigma_g, q_x}_{\text{vort}}$ can be identified with the $q_x$-fold symmetric product of $\Sigma_g$~\cite{garciaprada1994direct}, $\text{Sym}^{q_x}(\Sigma_g)$, which clearly has real dimension $2q_x$.  Thus, for some $\hat{\mathfrak{s}}$ with first Chern class $x$, the Lagrangian intersection Floer homology classes $\text{HF}_\ast(M_3, \hat{\mathfrak{s}})$ that the SQM partition function $Z^{\text{HF}}_{\text{SQM}}$ ``counts'', would be generated by the intersection points of a pair of Lagrangian submanifolds in $\text{Sym}^{q_{x}}(\Sigma_g)$, where the homological degree of each $\text{HF}_\ast(M_3, \hat{\mathfrak{s}})$ is determined by the number $m$ of holomorphic disks emanating from the underlying intersection point that ranges from $0 \leq m \leq \text{int}(q_x)$, with $\text{int}(q_x)$ being the dimension of the moduli space of holomorphic disks determined by $q_x$. As we cannot have a negative number of vortices, $q_x \geq 0$; in turn, from $q_x = (2g-2) - d_x$, it would mean that non-negative $d_x \leq 2g-2$.

Incidentally, this physical definition of $\text{HF}_\ast(M_3, \hat{\mathfrak{s}})$ coincides with the mathematical definition of the (plus-version) Heegaard Floer homology classes of $M_3$ by Ozsv\'{a}th-Szab\'{o} in \cite{ozsvath-2004-holom-disks}!\footnote{Indeed in \cite{ozsvath-2004-holom-disks}, the (plus-variant) Heegaard Floer homology of $M_3$ is generated by the intersection points of pairs of Lagrangian submanifolds in $\text{Sym}^{g}(\Sigma_g)$ (i.e., $q_x = g$ in our case for some choice of $x$), where like each $\text{HF}(M_3, \hat{\mathfrak{s}})$, each intersecting point (i) can be associated with a $\text{Spin}^{c}$-structure $\hat{\mathfrak{s}}$ on $M_3$, and (ii) is graded by a Maslov index that also counts the number of holomorphic disks which emanate from it. Furthermore, our physical requirement that non-negative $d_x \leq 2g-2$ agrees with \cite[Theorem 1.6]{ozsvath-2004-holom-props} which ensures the existence of the (plus-version) Heegaard Floer homology classes of $M_3$ (since $\vert \langle c_1(\mathfrak{s}), [Z] \rangle \vert$ \textit{loc.~cit.} corresponds to non-negative $d_x$ here).} Therefore, let us henceforth name $\text{HF}_\ast(M_3, \hat{\mathfrak{s}})$ the Heegaard Floer homology classes of $M_3$.

Thus, the SQM partition function will ``count'' the Heegaard Floer homology classes of $M_3$ as
\begin{equation}
\label{eq:HF=HM: Z^HF_SQM = sum HF}
    Z^{\text{HF}}_{\text{SQM}} = \sum_{L_1 \cap L_2} \dim \text{HF}_\ast(M_3, \hat{\mathfrak{s}}),
\end{equation}
whence going back to the $M_3 \times S^1$ case, we can, because of topological invariance, write the 4d SW partition function as
\begin{equation}
\label{eq:HF=HM:Z^alpha to 1_SW = Chi (HF)}
  Z^{\alpha \to 1}_{\text{SW}} = \chi\bigg(\text{HF}(M_3, \hat{\mathfrak{s}} )\bigg).
\end{equation}

\subsubsection{Deriving Kutluhan-Lee-Taubes’ Seminal ``HF = HM'' Theorem}

Finally, since the expressions for $ Z^{\alpha \to 1}_{\text{SW}}$ in \eqref{eq:HF=HM:Z^alpha to 1_SW = Chi (HF)} and \eqref{eq:HF=HM:Z^alpha to 1_SW = Chi(HM)} ought to be equivalent, it would mean that
\begin{equation}
\label{eq:HF=HM: HF=HM final}
  \boxed{  \text{HF}_\ast(M_3, \hat{\mathfrak{s}}) \cong \text{HM}_\ast(M_3, \hat{\mathfrak{s}})}
\end{equation}
Hence, we have a physical derivation of  Kutluhan-Lee-Taubes' seminal ``HF = HM'' theorem~\cite{kutluhan-2020-hm-i, kutluhan-2020-hm-ii, kutluhan-2020-hm-iii, kutluhan-2020-hm-iv, kutluhan-2020-hm-v}!

\subsection{The Meng-Taubes Theorem: A Review}
\label{subsec:HF=HM:Meng-Taubes definition}

Before we proceed to use the results of \autoref{subsec:HF=HM:KLT} to derive the Meng-Taubes theorem, it will be helpful to first review the theorem in detail.

The Meng-Taubes theorem in \cite{meng-1996-milnor-torsion} states that for a closed, oriented three-manifold $M$ such that $b_1(M) \geq 1$,
\begin{equation}
    \underline{\text{SW}}(M, t_i) \equiv \tau(M, t_i),
\end{equation}
where the differential-topological invariant $\underline{\text{SW}}(M, t_i)$ of $M$ is the 3d SW series in the variables $t_i$, and $\tau(M, t_i)$ is the Milnor algebraic torsion series of $M$.

For convenience, let us choose $t_i = 1$. Then, $\underline{\text{SW}}(M, 1) = {\text{SW}}(M) = \sum_{x \in H}\sum_{\hat{\mathfrak{s}}\vert c_1(\hat{\mathfrak{s}}) = x} {\text{SW}}(M, \hat{\mathfrak{s}})$ and $\tau(M, 1) = \tau(M) = \sum_{x \in H} \sum_{\hat{\mathfrak{s}}\vert c_1(\hat{\mathfrak{s}}) = x} {\text{T}}(M, \hat{\mathfrak{s}})$, where $H = H^2(M, \Z)/ \text{Tor}(M, \Z)$ whence $x$ is the torsion-free part of the first Chern class of a $\text{Spin}^{c}$-structure $\hat{\mathfrak{s}}$ on $M$, with corresponding 3d SW invariant ${\text{SW}}(M, \hat{\mathfrak{s}})$ and Turaev's algebraic torsion function ${\text{T}}(M, \hat{\mathfrak{s}})$~\cite{marino-1999-three-manif, turaev-2002-torsion}. Thus, if we write
\begin{equation}
    {\text{SW}}(M, x) = \sum_{\hat{\mathfrak{s}}\vert c_1(\hat{\mathfrak{s}}) = x} {\text{SW}}(M, \hat{\mathfrak{s}}), \qquad {\text{T}}(M, x) = \sum_{\hat{\mathfrak{s}}\vert c_1(\hat{\mathfrak{s}}) = x} {\text{T}}(M, \hat{\mathfrak{s}}),
\end{equation}
the Meng-Taubes theorem can also be expressed as
\begin{equation}
\label{eq:Meng-Taubes}
    {\text{SW}}(M, x) \equiv {\text{T}}(M, x)
\end{equation}
for all $x \in H$.

\subsection{Deriving the Meng-Taubes Theorem}
\label{subsec:HF=HM:Meng-Taubes proof b_1 > 1}

We would now like to exploit the equality of the partition functions \eqref{eq:HF=HM:Z^alpha to 1_SW = Chi(HM)} and \eqref{eq:HF=HM:Z^alpha to 1_SW = Chi (HF)} to give a physical derivation of the Meng-Taubes theorem.

To this end, note that the partition functions \eqref{eq:HF=HM:Z^alpha to 1_SW = Chi(HM)} and \eqref{eq:HF=HM:Z^alpha to 1_SW = Chi (HF)}, are, in fact, just sub-partition functions because we only considered the supersymmetric ground states that correspond to a particular $\text{Spin}^c$-structure $\hat{\mathfrak{s}}$. The full partition functions ought to consider all supersymmetric ground states that correspond to \emph{all} $\text{Spin}^c$-structures. In other words, we ought to write \eqref{eq:HF=HM:Z^alpha to 1_SW = Chi(HM)} as
\begin{equation}
\label{eq:MT:Z_full = chi(HM)}
    Z^{\alpha \to 1}_{\text{SW}} = \chi(\text{HM}(M_3)),
\end{equation}
and \eqref{eq:HF=HM:Z^alpha to 1_SW = Chi (HF)} as
\begin{equation}
\label{eq:MT:Z_full = chi(HF)}
    Z^{\alpha \to 1}_{\text{SW}} = \chi(\text{HF}(M_3)),
\end{equation}
where
\begin{equation}
    \text{HM}(M_3) = \sum_{x \in H} \text{HM}(M_3, x)  =  \sum_{x \in H} \sum_{\hat{\mathfrak{s}}\vert c_1(\hat{\mathfrak{s}}) = x} \text{HM}(M_3, \hat{\mathfrak{s}}),
\end{equation}
and
\begin{equation}
    \text{HF}(M_3) = \sum_{x \in H} \text{HF}(M_3, x)  =  \sum_{x \in H} \sum_{\hat{\mathfrak{s}}\vert c_1(\hat{\mathfrak{s}}) = x} \text{HF}(M_3, \hat{\mathfrak{s}}).
\end{equation}
 Then, from the equality of the full partition functions \eqref{eq:MT:Z_full = chi(HM)} and \eqref{eq:MT:Z_full = chi(HF)}, we have
\begin{equation}
\label{eq:MT:chi(HM)=chi(HF)}
    \chi(\text{HM}(M_3, x)) \equiv \chi(\text{HF}(M_3, x)).
\end{equation}

Since $b_1(M_3) > 1$ whence there are no wall-crossings, we can express the LHS of \eqref{eq:MT:Z_full = chi(HM)} as
${Z}^{\alpha \to 1}_{\text{SW}}(M_3 \times S^1) = \mathrm{SW}(M_3 \times S^1) = \mathrm{SW}(M_3)$~\cite[eq.~(3.3)]{marino-1999-three-manif}. In other words, we can write
\begin{equation}
\label{eq:MT:chi(HM)=SW}
     \chi(\text{HM}(M_3, x)) = {\text{SW}}(M_3, x).
\end{equation}

From \cite[Theorem 5.11]{ozsvath-2004-holom-props}, we can also write
\begin{equation}
\label{eq:MT:chi(HF) = T}
    \chi(\text{HF}(M_3, x)) = T(M_3, x).
\end{equation}

Finally, by substituting \eqref{eq:MT:chi(HM)=SW} and \eqref{eq:MT:chi(HF) = T} in \eqref{eq:MT:chi(HM)=chi(HF)}, we get
\begin{equation}
    \text{SW}(M_3, x) \equiv T(M_3, x), \qquad b_1(M_3) > 1,
\end{equation}
for all $x \in H$, which is just \eqref{eq:Meng-Taubes}.

Hence, we have a physical derivation of the Meng-Taubes theorem~\cite{meng-1996-milnor-torsion}!

% \subsection{Deriving the Meng-Taubes Theorem for \texorpdfstring{$b_1(M_3) = 1$}{b1(M3) = 1}}
% \label{sec:KLT:Meng-Taubes proof b_1 = 1}

% This derivation is a purely physical counterpart of the mathematical proof by Donaldson in \cite{donaldson-1999-topol-field} for $M_3$ a homology $S^1 \times S^2$, where it was shown that
% \begin{equation}
%   \label{eq:meng-taubes:chern-simons:equivalence:theorem}
%   \text{SW}(M_3, x) \equiv T(M_3, x),  \qquad b_1(M_3) = 1,
% \end{equation}
% for all $x \in H$.

\section{A Kapustin-Witten Knot Floer Homology of Three-Manifolds, and Casson-type Knot Invariants Counting Complex-Lagrangian Intersections in the Space of Parabolic Higgs Bundles}
\label{sec:KW knot Floer}

In this section, we will physically define, via the $\mathcal{Q}$-cohomology of a 4d $\mathcal{N}=4$ reduction of ramified 5d HW theory,
a KW knot Floer homology of a closed, oriented three-manifold $M_3$, through an equivalent SQM model in the space of ramified fields on $M_3$. We will then consider the ramified 4d theory on $M_3 \times S^1$ to obtain a Casson-type knot invariant of $M_3$ which, via a Heegaard split of $M_3$ and topological invariance, can be understood to count complex-Lagrangian intersections in the space of parabolic Higgs bundles on the Heegaard surface.

\subsection {A 4d \texorpdfstring{$\mathcal{N} = 4$}{N = 4} Reduction of Ramified 5d HW Theory on \texorpdfstring{$M_3 \times S^1 \times \R$}{M3 x S1 x R}}
\label{subsec:KW knot floer:4d N=4 reduction}

Consider 5d HW theory on $M_5 = M_3 \times S^1 \times \R$ with a GW-type surface operator $D = K \times S^1$, where $K \subset M_3$ is a knot with coordinate $s$, $S^1$ is a spatial circle with coordinate $y$, and the preferred direction $\R$ is ``time'' with coordinate $t$.

Now, perform a KK reduction along the $S^1$, whence we would get a topologically-twisted 4d $\mathcal{N} = 4$ theory on $M_3 \times \R$ with a GW-type knot operator $K \subset M_3$.

To determine what this ramified 4d theory is, it would suffice to determine the BPS equations which characterize it.
Clearly, these 4d equations will be given by the KK reduction along $S^1$ of the ramified HW equations in \eqref{eq:HW with SO: GW SO: ramified HW BPS - prime}. Specifically, they would be given by
\begin{equation}
\label{eq:KW knot floer: 4d N=4 reduction: Ram KW eqn - prime}
    \begin{aligned}
      F^\prime - \phi^\prime \wedge \phi^\prime
      - \star D^\prime \phi^\prime
      &= 0
      \, ,
      \\
      D^\prime \star \phi^\prime
      &= 0
      \, .
    \end{aligned}
\end{equation}
where
(i) $F^\prime = F - 2\pi \alpha \delta_{K \times \R}$ is a ramified version of the 4d field strength on $M_3 \times \R$;
% (ii) $\phi^\prime = \phi - (\beta + i\gamma) dz/2z - (\beta - i\gamma) d\bar z/2\bar z = \phi - \beta dr/r + \gamma d\theta $ is a ramified one-form on $M_3 \times \R$;
% and
% (iii) $\phi \coloneq - A_y dt + \iota_{\partial_y} B$, with $A_y$ being a scalar on $M_3 \times \R$ coming from the KK reduction of the gauge connection, while $\iota_{\partial_y}$ is the interior derivative with respect to a unit vector field along the reduced $y$-direction.
and
(ii) $\phi^{\prime} \coloneq - A^{\prime}_y dt + \iota_{\partial_y} B^{\prime}$ is a ramified one-form on $M_3 \times \R$, with $A_y$ being a scalar on $M_3 \times \R$ coming from the KK reduction of the gauge connection, while $\iota_{\partial_y}$ is the interior derivative with respect to a unit vector field along the reduced $y$-direction.
From the definition of $\phi^{\prime}$ in point (ii) above, and the explicit expressions of the ramified $(A^{\prime}, B^{\prime})$ fields in \eqref{eq:HW with SO: GW SO: A'} and \eqref{eq:HW with SO: GW SO: B'}, the explicit expression of $\phi$ is
\begin{equation}
  \label{eq:KW knot floer: 4d N=4 reduction:phi prime}
  \boxed{
    \phi
    =
    \beta dr/r
    - \gamma d\theta \, + \, \mathrm{regular}
  }
\end{equation}

Notice that \eqref{eq:KW knot floer: 4d N=4 reduction: Ram KW eqn - prime} is just a ramified version of the KW equations at parameter $\mathrm{t} = -1$~\cite{kapustin2007electricmagneticdualitygeometriclanglands} on $M_3 \times \R$, which then means that the 4d theory along $M_3 \times \R$ would be ramified 4d KW theory!

\subsubsection{The Ramified KW Equations on $M_3 \times \R$}

Bearing in mind (a) the expressions for $A^\prime$ in \eqref{eq:HW with SO: GW SO: A'} and $\phi^\prime$ above; (b) that $\star(dr/r) = d\theta \wedge ds \wedge dt$ and $\star(d \theta) = - (dr/r) \wedge ds \wedge dt$; (c) that $d^2 =0$; (d) that $d(dr/r) = d(d(\mathrm{ln} \, r)) = 0$ and $d(d \theta) = 2\pi  \delta_{K \times \R}$; and (e) that the parameters $\alpha$, $\beta$, $\gamma$ would commute with one another, we can also write \eqref{eq:KW knot floer: 4d N=4 reduction: Ram KW eqn - prime}  as
\begin{equation}
  \label{eq:KW knot floer: 4d N=4 reduction: Ram KW eqn}
  \begin{aligned}
    F
    - \phi \wedge \phi
    - \star D \phi
    &= 2 \pi (\alpha + \gamma \star) \,  \delta_{K \times \R} \, ,
    \\
    D \star \phi
    &= 2 \pi \beta \, ds \wedge \delta_{K \times \R} \wedge dt \, .
  \end{aligned}
\end{equation}
On $M_3 \times \R$, these equations can be specifically expressed as
\begin{equation}
  \label{eq:KW knot floer: 4d N=4 reduction: Ram KW eqn:with v}
  \boxed{
    \begin{aligned}
      \iota_v (\star \iota_v D \phi)
      - \mathcal{P}_3 (F - \phi \wedge \phi)
      &= - 2 \pi \alpha \, \delta_{K \times \R}
      \\
      D \iota_v \star \iota_v \phi
      + D \star (\mathcal{P}_3 \phi)
      &= 2 \pi \beta \, ds \wedge \delta_{K \times \R} \wedge dt
      \\
      \iota_v (F - \phi \wedge \phi)
      - \iota_v \star D \phi
      &= 2 \pi \gamma \, (\iota_v \star \delta_{K \times \R})
    \end{aligned}
  }
\end{equation}
where $\mathcal{P}_3 \coloneq (\iota_v \star)^2$ projects $r$-forms on $M_3 \times \R$ to $r$-forms on $M_3$.
These are the ramified KW equations on $M_3 \times \R$ due to a GW-type knot operator $K \subset M_3$.

\subsection{A KW Knot Floer Homology of \texorpdfstring{$M_3$}{M3}}
\label{subsec:KW knot floer: KW knot Floer}

Consider again the BPS equations of the ramified 4d KW theory on $M_3 \times \R$ given in \eqref{eq:KW knot floer: 4d N=4 reduction: Ram KW eqn - prime}.
They can be specifically expressed (in temporal gauge, and after setting the zero-modes of $\phi_t$ to 0 so as to avoid reducible connections) as
\begin{equation}
  \label{eq:KW knot floer: KW knot Floer:kw eqn}
  \begin{aligned}
    \frac{d \phi^\prime_i}{dt}
    &= \epsilon_{ijk} \left( F^{\prime jk} - [\phi^{\prime j}, \phi^{\prime k}] \right)
    \, ,
    \\
    % \left. \frac{d \lambda^\prime}{dt} \right\vert_{\lambda^\prime = 0}
    0
    &= D^{\prime i} \phi^\prime_i
    \, ,
    \\
    \frac{d A^\prime_i}{dt}
    &= \epsilon_{ijk} D^{\prime j} \phi^{\prime k}
    \, ,
  \end{aligned}
\end{equation}
where $A^\prime$ and $\phi^\prime$ are as defined in \eqref{eq:HW with SO: GW SO: A'} and \eqref{eq:KW knot floer: 4d N=4 reduction:phi prime}, respectively.
% where  (i) $\lambda \coloneq \phi_t$ for future convenience, and (ii) the subscript ``$\lambda^\prime = 0$'' means that the zero-modes of $\lambda^\prime$ of that term are set to zero.

\subsubsection{An Equivalent SQM Model in $\mathfrak{A}^\prime_3$}

From the perspective of an equivalent SQM model along $\R$~\cite{er-2023-topol-n}, \eqref{eq:KW knot floer: KW knot Floer:kw eqn} can also be cast as the gradient flow equations
\begin{equation}
  \label{eq:KW knot floer: KW knot Floer:gradient flow eqn}
  \boxed{
    \begin{aligned}
      \frac{d \phi^{\prime a}}{dt}
      &= - g^{ab}_{\mathfrak{A}^\prime_3} \frac{\partial V_3(A^\prime, \phi^\prime, \varphi^\prime)}{\partial \phi^{\prime b}}
      \\
      0
      &= - g^{ab}_{\mathfrak{A}^\prime_3} \frac{\partial V_3(A^\prime, \phi^\prime, \varphi^\prime)}{\partial \varphi^{\prime b}}
      \\
      \frac{d A^{\prime a}}{dt}
      &= - g^{ab}_{\mathfrak{A}^\prime_3} \frac{\partial V_3(A^\prime, \phi^\prime, \varphi^\prime)}{\partial A^{\prime b}}
    \end{aligned}
  }
\end{equation}
that describe its trajectory in $\mathfrak{A}^\prime_3$, the space of gauge-inequivalent irreducible $(A^\prime_m, \phi^\prime_m, \varphi^\prime)$ fields on $M_3$, where $\varphi^{\prime}$ is an auxiliary ramified scalar field. By comparing \eqref{eq:KW knot floer: KW knot Floer:gradient flow eqn} with \eqref{eq:KW knot floer: KW knot Floer:kw eqn}, we find that the potential is
\begin{equation}
  \label{eq:KW knot floer: KW knot Floer:morse functional}
  \boxed{
    V_3(A^\prime, \phi^\prime, \varphi^\prime)
    = \int_{M_3} \Tr \left(
      - F^\prime \wedge \phi^\prime
      + \frac{1}{3} \phi^\prime \wedge \phi^\prime \wedge \phi^\prime
      - \varphi^\prime \wedge D^\prime \star \phi^\prime
    \right)
  }
\end{equation}

At any rate, the squaring argument~\cite{blau1993topological} tells us that the SQM would localize onto configurations which set the LHS and RHS of \eqref{eq:KW knot floer: KW knot Floer:gradient flow eqn} to zero \emph{simultaneously}.
In other words, the configurations that the SQM localizes onto are fixed critical points of the potential $V_3$ in $\mathfrak{A}^\prime_3$.

\subsubsection{Time-invariant Ramified 3d Hitchin Configurations on $M_3$}

These fixed critical points correspond to ramified 3d Hitchin configurations defined by the vanishing of the RHS of \eqref{eq:KW knot floer: KW knot Floer:kw eqn} which are thus given by \eqref{eq:KW knot floer: 4d N=4 reduction: Ram KW eqn:with v} with $\phi_t = 0$, i.e.,
\begin{equation}
  \label{eq:KW knot floer: KW knot Floer:ramified 3d Hitchin eqn}
  \boxed{
    \begin{aligned}
      F - \phi \wedge \phi
      &= 2 \pi \alpha \delta_K
      \\
      D \star \phi
      &= 2 \pi \beta ds \wedge \delta_K
      \\
      D \phi
      &= - 2 \pi \gamma \delta_K
    \end{aligned}
  }
\end{equation}
that are also time-invariant.\footnote{%
  \label{ft: 3d Hitchin config isolated}%
  Via a straightforward ramified generalization of the arguments in \cite[footnote~8]{er-2023-topol-n} for the ordinary 4d KW theory at parameter $\mathrm{t} = -1$ (which was called the 4d-HW theory \emph{loc.~cit.}), these ramified configurations would be isolated and nondegenerate as required for an appropriate choice of $G$, $M_3$ and $K$, which we will henceforth assume.
}

\subsubsection{A KW Knot Floer Homology of $M_3$}

Via a straightforward ramified generalization of the arguments in \cite[$\S4.2$]{er-2023-topol-n} for the ordinary 4d KW theory at parameter $\mathrm{t} = -1$, we can make the following claim.

The equivalent SQM model will physically define $\text{HF}^{\text{KW}}(M_3, K, G)$, a KW knot Floer homology of $M_3$.
Specifically, the \emph{time-invariant ramified 3d Hitchin configurations on $M_3$ in $\mathfrak{A}^\prime_3$}, i.e., the $t$-independent solutions to the 3d equations in \eqref{eq:KW knot floer: KW knot Floer:ramified 3d Hitchin eqn}, will generate the chains of the Floer complex with \emph{Morse functional} $V_3(A^\prime, \phi^\prime, \varphi^\prime)$ in \eqref{eq:KW knot floer: KW knot Floer:morse functional}, where ramified KW flow lines, described by time-varying solutions to the \emph{gradient flow equations} \eqref{eq:KW knot floer: KW knot Floer:gradient flow eqn}, are the Floer differentials such that the number of outgoing flow lines at each time-invariant ramified 3d Hitchin configuration on $M_3$ in $\mathfrak{A}^\prime_3$ is the degree of the corresponding chain in the Floer complex.

\subsection{Casson-type Knot Invariants of \texorpdfstring{$M_3$}{M3} Counting Complex-Lagrangian Intersections in the Moduli Space of Parabolic Higgs Bundles  on \texorpdfstring{$\Sigma^{\vec{p}}_{M_3}$}{Sigma{\textasciicircum}p\_M3}}
\label{subsec:KW knot floer: Knot invariants and para Hitchin}

Via a straightforward ramified generalization of the arguments in \cite[$\S$7.1--$\S$7.3]{er-2023-topol-n} involving the ordinary 4d KW theory, we can make the following claims.

\subsubsection{Splitting Ramified 4d KW Theory on  $M_3 \times \R$ along the Heegaard Surface $\Sigma_{M_3}$}

%% --- NEW ---

Notice that, just like in \autoref{subsec:HF=HM:KLT}, one can do a Heegaard split of $M_3$ and write $M_3 \times \R = (M'_3 \cup_{\Sigma_{M_3}} M''_3) \times \R$, where $\Sigma_{M_3} \subset M_3$ is a Heegaard surface, while $M'_3$ and $M''_3$ can be understood as $\Sigma_{M_3}$'s suspended over the intervals $I'$ and $I''$, respectively.

Due to the topological invariance of 4d KW theory, one can do a Weyl rescaling of the metric of the suspensions, whence 4d KW theory on $M_3 \times \R$ can be understood as being split into a left and right blocks $\Sigma_{M_3} \times I' \times \R$ and $\Sigma_{M_3} \times I'' \times \R$, respectively.
Then, by exploiting the topological invariance of the 4d theory to shrink $\Sigma_{M_3}$ via a BJSV reduction \cite{Bershadsky_1995}, one obtains a 2d topological open A-model on each block, whose target space is the hyperk\"{a}hler moduli space $\mathcal{M}^{G, \Sigma^{\vec{p}}_{M_3}}_{\text{Higgs}}$ of parabolic Higgs bundles on $\Sigma^{\vec{p}}_{M_3}$, with worldsheet $I' \times \R$ and $I'' \times \R$, respectively, where at the ends of $I'$ and $I''$, there are complex-Lagrangian $(\mathrm{A}, \ast, \ast)$ branes.

In the above, $\vec{p}$ denotes points on $\Sigma_{M_3}$ where the knot $K \subset M_3$ punctures $\Sigma_{M_3}$, whence the gauge group $G$ would reduce to its maximal torus $\mathbb{T}$ and the bundle would have a parabolic structure over $\vec{p}$.
The presence of the knot $K$ results in the $(A, \phi)$ fields being singular as shown in \eqref{eq:HW with SO: GW SO: A'} and \eqref{eq:KW knot floer: 4d N=4 reduction:phi prime}, and this gives rise to their monodromies
\begin{equation}
  \label{eq:KW knot floer: Knot invariants and para Hitchin:holonomies}
  \boxed{
    V_A
    = \text{Mon}(A)
    \sim
    \exp(- 2 \pi \alpha)
    \quad
    \text{and}
    \quad
    V_{\phi}
    = \text{Mon}(\phi)
    \sim
    \exp(2 \pi \gamma)
  }
\end{equation}

At any rate, as the original 4d KW theory on $M_3 \times \R$ is a union of the left and right KW theories along the $\Sigma_{M_3} \times \R$ ``face'', the corresponding 2d open A-model must also be a union of the left and right 2d open A-models along the $\R$ ``face''.
This would finally yield a \emph{single} 2d topological A-model with worldsheet $I \times \R$ and complex-Lagrangian $(\mathrm{A}, \ast, \ast)$ branes $L_0$ and $L_1$ at the left and right end of the interval $I = I' \cup I''$, respectively, after we identify $\R$ at the right end of $I'$ with $\R$ at the left end of $I''$ and glue them.

\subsubsection{A  KW Knot Atiyah-Floer Correspondence}

Fourth, since ramified 4d KW theory is invariant under a BJSV (topological) reduction along $\Sigma_{M_3}$, we have an equivalence between ramified 4d KW theory on $M_3 \times \R$ and a 2d A-model on $I \times \R$ with hyperk\"{a}hler   target $\mathcal{M}^{G, \Sigma^{\vec{p}}_{M_3}}_{\text{Higgs}}$ and complex-Lagrangian $(\mathrm{A}, \ast, \ast)$ branes $(L_0, L_1)$.

Fifth, recall from \autoref{subsec:KW knot floer: KW knot Floer}, that ramified 4d KW theory on $M_3 \times \R$ physically realizes $\text{HF}^{\text{KW}}(M_3, K, G)$, the KW knot Floer homology of $M_3$.

Sixth, the 2d A-model on $I \times \R$ with hyperk\"{a}hler  target $\mathcal{M}^{G, \Sigma^{\vec{p}}_{M_3}}_{\text{Higgs}}$ and complex-Lagrangian $(\mathrm{A}, \ast, \ast)$ branes $(L_0, L_1)$ physically realizes $\text{HSF}^{\text{Int}}\Big(\mathcal{M}^{G, \Sigma^{\vec{p}}_{M_3}}_{\text{Higgs}}, {L}_0, {L}_1\Big)$, a symplectic intersection Floer homology of complex-Lagrangian submanifolds $L_{*} \subset \mathcal{M}^{G, \Sigma^{\vec{p}}_{M_3}}_{\text{Higgs}}$.

In sum, we will have a degree-to-degree isomorphism between the knot Floer homology and symplectic intersection Floer homology classes
\begin{equation}
    \label{eq: KW knot Floer: Casson n para Higgs: HF = HSF}
    \boxed{
      \text{HF}^{\text{KW}}_*(M_3, K, G)
      \cong \text{HSF}^{\text{Int}}_* \left( {\mathcal{M}^{G,\Sigma^{\vec{p}}_{M_3}}_{\text{Higgs}}}, {L}_0, {L}_1 \right)
    }
\end{equation}
That is, we have a KW knot Atiyah-Floer correspondence of $M_3$!

\subsubsection{Casson-type Knot Invariants of $M_3$ Counting Complex-Lagrangian Intersections in the Moduli Space of Parabolic Higgs Bundles on $\Sigma^{\vec{p}}_{M_3}$}

Let us now replace $\R$ above with $S^1$, and consider ramified 4d KW theory on $M_3 \times S^1$.

The partition function of the equivalent SQM model on $S^1$ will now count each KW knot Floer homology class with a sign that depends on the degree of the homology group it is in.
In other words, it is an \emph{Euler characterstic} of the KW knot Floer homology, i.e.,
\begin{equation}
  \label{eq: KW knot Floer: Casson n para Higgs: partition function}
  Z_{\text{KW}, M_3 \times S^1}(G, K)
  = \sum_n (-1)^{d_n} \, \mathrm{dim} \, \text{HF}^{\text{KW}}_{d_n}(M_3, K, G)
  = \chi \left( \text{HF}^{\text{KW}}(M_3, K, G) \right)
  \, .
\end{equation}

As $Z_{\text{KW}, M_3 \times S^1}(G, K)$ is an Euler characteristic of a gauge-theoretic Floer homology, it can be understood as a Casson-type invariant.
Since the Floer homology is a \emph{knot} Floer homology, we shall name it a Casson-type knot invariant of $M_3$ and denote it as
\begin{equation}
  \label{eq: KW knot Floer: Casson n para Higgs: casson knot invariant}
  \boxed{
    \lambda^G_{\text{KW}}(M_3, K)
    \coloneq \chi \left( \text{HF}^{\text{KW}}(M_3, K, G) \right)
  }
\end{equation}
Thus, ramified 4d KW theory on $M_3 \times S^1$ physically realizes a Casson-type knot invariant $\lambda^G_{\text{KW}}(M_3, K)$ of $M_3$.

% Repeating the BJSV reduction process as described in \autoref{subsec:KW knot floer: KW knot Floer}, the partition function of the corresponding 2d A-model on $I \times S^1$ will similarly physically realize an Euler characteristic
% \begin{equation}
%   \label{eq: KW knot Floer: Casson n para Higgs: partition function:A-model}
%   \mathcal{Z}_{\text{2d-A}, I \times S^1}^{\mathcal{M}^{G, \Sigma^{\vec{p}}_{M_3}}_{\text{Higgs}}}
%   = \chi \left(
%     \text{HSF}^{\text{Int}}(\mathcal{M}^{G, \Sigma^{\vec{p}}_{M_3}}_{\text{Higgs}}, {L}_0, {L}_1)
%   \right)
%   \, ,
% \end{equation}
% which is a signed count of intersecting Lagrangian branes $L_{*} \subset \mathcal{M}^{G, \Sigma^{\vec{p}}_{M_3}}_{\text{Higgs}}$.

At any rate, by applying the KW knot Atiyah-Floer correspondence of $M_3$ in \eqref{eq: KW knot Floer: Casson n para Higgs: HF = HSF} to the RHS of \eqref{eq: KW knot Floer: Casson n para Higgs: casson knot invariant}, we will obtain
\begin{equation}
  \label{eq:KW knot floer: Casson n para Higgs: count of Lag branes}
  \boxed{
    \lambda^G_{\text{KW}}(M_3, K)
    = \chi \left(
      \text{HSF}^{\text{Int}} \left( \mathcal{M}^{G, \Sigma^{\vec{p}}_{M_3}}_{\text{Higgs}}, {L}_0, {L}_1 \right)
    \right)
  }
\end{equation}
In other words, we can understand our Casson-type knot invariant of $M_3$ to also be a signed count of complex-Lagrangian intersections in $\mathcal{M}^{G, \Sigma^{\vec{p}}_{M_3}}_{\text{Higgs}}$!

\section{A Fukaya-Seidel \texorpdfstring{$A_\infty$}{A-infinity}-1-category of Knots and  a Fueter \texorpdfstring{$A_\infty$}{A-infinity}-2-category of
 Branes}
\label{sec:FS-type A-infty of knots}

In this section, we will consider 5d HW theory on $M_5 = M_3 \times \R^2$, where $M_3$ is a closed, oriented three-manifold, $D = K \times \R$, and $K \subset M_3$ is a knot. We will then recast it as either a 2d model on $\R^2$ or an SQM in path space. In doing so, we will be able to physically realize -- via (i) a gauged Landau-Ginzburg (LG) interpretation of the 2d model and its equivalent SQM which define a soliton string theory, and (ii) the 5d HW partition function -- a Fukaya-Seidel (FS) type $A_\infty$-1-category whose objects are ramified 3d Hitchin configurations that generate a KW knot Floer homology of $M_3$. We will also derive an Atiyah-Floer type correspondence which reveals that this FS-type $A_\infty$-1-category of knots in $M_3$ also realizes a Fueter $A_\infty$-2-category of complex-Lagrangian branes in the moduli space of parabolic Hitchin equations on a Heegaard surface of $M_3$.

\subsection{Ramified 5d HW Theory on \texorpdfstring{$M_3 \times \R^2$}{M3 x R2} as a 2d Model on \texorpdfstring{$\R^2$}{R2}, and Strings Ending on Ramified 3d Hitchin Configurations on \texorpdfstring{$M_3$}{M3}}
\label{sec:FS:hw theory}

Consider 5d HW theory on $M_5 = M_3 \times \R_{\tau} \times \R_t$ with a GW-type surface operator $D = K \times \R_{\tau}$, where $K \subset M_3$ is a knot with coordinate $s$, and the directions $(\R_{\tau}, \R_t)$ have coordinates $(\tau, t)$.

\subsubsection{The Ramified HW Equations on \texorpdfstring{$M_3 \times \R^2$}{M3 x R2}}

On $M_3 \times \R_{\tau} \times \R_t$, the BPS equations of the ramified 5d HW theory are the ramified HW equations; they are given by \eqref{eq:HW with SO: GW SO: HW BPS} but in terms of the ramified fields $(A', B')$ instead.
Notice that since we are physically free to rotate $\R_{\tau} \times \R_t$ about the origin by an arbitrary angle $\varsigma$, the BPS equations can also be expressed as
\begin{equation}
  \label{eq:FS:hw theory:hw eqn}
  \begin{aligned}
    D_{\tau} A'_i
    - D_t \phi'_i
    - \partial_i A_{\tau}
    &= p'_i
    \, ,
    \\
    D_{\tau} \phi'_i
    + D_t A'_i
    - \partial_i A_t
    &= q'_i
    \, ,
    \\
    F_{\tau t}
    &= u'
    \, ,
  \end{aligned}
\end{equation}
where
(i) $\phi' \coloneq \iota_{\partial_{\tau}} B' = \phi - \beta dr/r + \gamma d\theta$ is a ramified one-form on $M_3$, with $\iota_{\partial_{\tau}}$ being the interior derivative with respect to a unit vector field along the $\tau$-direction, and $(r, \theta)$ being the polar coordinates of the local plane normal to $K$;
(ii)
\begin{equation}
  \label{eq:FS:hw theory:hw eqn:components}
  \begin{aligned}
    p'_i
    &= - \epsilon_{ijk} \left(
      D^{\prime j} \phi^{' k} \sin \varsigma
      + \frac{1}{2} \left(F^{\prime jk} - [\phi^{\prime j}, \phi^{\prime k}] \right) \cos \varsigma
    \right)
    \, ,
    \\
    q'_i
    &= \epsilon_{ijk} \left(
      D^{\prime j} \phi^{' k} \cos \varsigma
      - \frac{1}{2} \left(F^{\prime jk} - [\phi^{\prime j}, \phi^{\prime k}] \right) \sin \varsigma
    \right)
    \, ,
    \\
    u'
    &= D^{' i} \phi'_i
    \, ;
  \end{aligned}
\end{equation}
and (iii) $\{i, j, k\}$ are coordinates on $M_3$.

\subsubsection{An Equivalent 2d Gauged Sigma Model on $\R^2$ in $\mathfrak{A}'_3$}

From the perspective of an equivalent 2d gauged sigma model on $\R^2$ \cite{er-2023-topol-n}, \eqref{eq:FS:hw theory:hw eqn} can be cast as\footnote{%
  Notice that the last two relations in the following BPS equations of the equivalent 2d gauged sigma model, are different from the last relation in the BPS equations \eqref{eq:FS:hw theory:hw eqn} of the underlying 5d gauge theory, where $u'$ (which $\tilde{u}'$  is supposed to correspond to) does not vanish separately.
  % that $\tilde{r}' = 0$ is a separate equation in the following BPS equations of the equivalent 2d gauged sigma model.
  % This is different from what we see in the BPS equations \eqref{eq:FS:hw theory:hw eqn} of the 5d gauge theory, where $r'$ (corresponding to $\tilde{r}'$) does not vanish separately.
  The reason why this is so, is because in the 2d gauged sigma model, $\tilde{u}'$ is an auxiliary scalar field whose contribution to the action is $|\tilde{u}'|^2$.
  % and is thus integrated out at the level of the action \cite[footnote~31]{er-2023-topol-n}.
  This means that the equation $\tilde{u}' = 0$ minimizes the action of the 2d gauged sigma model, and is therefore a condition for which its path integral localizes onto.
  Hence, the BPS equations of the 2d gauged sigma model, which are the conditions that its path integral localizes onto, includes $\tilde{u}' = 0$ as a separate equation. Besides, one can also integrate $\tilde{u}'$  out at the level of the action \cite[footnote~31]{er-2023-topol-n}.
}
\begin{equation}
  \label{eq:FS:hw theory:2d sigma:bps eqn}
  \begin{aligned}
    \frac{D A^{\prime a}}{D\tau}
    - \frac{D \phi^{\prime a}}{Dt}
    &= p^{\prime a}
    \, ,
    \\
    \frac{D \phi^{' a}}{D\tau}
    + \frac{D A^{\prime a}}{Dt}
    &= q^{\prime a}
    \, ,
    \\
    F_{\tau t}
    &= 0
    \, ,
    \\
    0
    &= \tilde{u}'
    \, ,
  \end{aligned}
\end{equation}
where
(i) $(A^{\prime a}, \phi^{\prime a})$ are coordinates on the space $\mathfrak{A}'_3$ of gauge-inequivalent irreducible ramified $(A'_i, \phi'_i)$ fields on $M_3$;
and
(ii) $(p^{\prime a}, q^{\prime a}, \tilde{u}')$ will correspond to $(p'_i, q'_i, u')$ in \eqref{eq:FS:hw theory:hw eqn:components}.

Singling out $\tau$ as the direction in ``time'', \eqref{eq:FS:hw theory:2d sigma:bps eqn} can be expressed (in temporal gauge) as
\begin{equation}
  \label{eq:FS:hw theory:2d sigma:bps eqn:for sqm}
  \begin{aligned}
    \frac{d A^{\prime a}}{d\tau}
    &= \frac{D \phi^{\prime a}}{Dt}
    + p^{\prime a}
    \, ,
    \\
    \frac{d \phi^{' a}}{d\tau}
    &= - \frac{D A^{\prime a}}{Dt}
    + q^{\prime a}
    \, ,
    \\
    \frac{d A_t}{d \tau}
    &= 0
    \, ,
    \\
    0
    &= \tilde{u}'
    \, ,
  \end{aligned}
\end{equation}

\subsubsection{An Equivalent SQM Model on $\R_{\tau}$ in $\mathfrak{P}_t(\mathfrak{A}'_3)$}

From the perspective of an equivalent SQM model on $\R_{\tau}$ \cite{er-2023-topol-n}, \eqref{eq:FS:hw theory:2d sigma:bps eqn:for sqm} can be cast as
\begin{equation}
  \label{eq:FS:hw theory:sqm:bps eqn}
  \begin{aligned}
    \frac{d A^{\prime \alpha}}{d\tau}
    &= - g^{\alpha\beta}_{\mathfrak{P}_t(\mathfrak{A}'_3)} \frac{\partial h_3(A', \phi')}{\partial A^{\prime \beta}}
    \, ,
    \\
    \frac{d \phi^{\prime \alpha}}{d\tau}
    &= - g^{\alpha\beta}_{\mathfrak{P}_t(\mathfrak{A}'_3)} \frac{\partial h_3(A', \phi')}{\partial \phi^{\prime \beta}}
    \, ,
  \end{aligned}
\end{equation}
which describe its trajectory in $\mathfrak{P}_t(\mathfrak{A}'_3)$, the space of all maps $\R_t \rightarrow \mathfrak{A}'_3$, whose coordinates are $(A^{\prime \alpha}, \phi^{\prime \alpha})$.

The squaring argument \cite{blau1993topological} tells us that the SQM would localize onto configurations that set the LHS and RHS of \eqref{eq:FS:hw theory:sqm:bps eqn} to zero \emph{simultaneously}.
In other words, the configurations that the SQM localizes onto are fixed, i.e., $\tau$-invariant, critical points of the potential $h_3(A', \phi')$ in $\mathfrak{P}_t(\mathfrak{A}'_3)$.

\subsubsection{$\mathfrak{A}^{\prime \varsigma}_3$-strings in the Equivalent 2d Gauged Sigma Model}

These fixed critical points correspond to configurations in $\mathfrak{A}'_3$ defined by the vanishing of the RHS of \eqref{eq:FS:hw theory:2d sigma:bps eqn:for sqm}, i.e.,
\begin{equation}
  \label{eq:FS:hw theory:A-string}
  \begin{aligned}
    \frac{d \phi^{\prime a}}{dt}
    &= - [A_t, \phi^{' a}]
    - p^{\prime a}
    \, ,
    \\
    \frac{d A^{\prime a}}{dt}
    &= - [A_t, A^{\prime a}]
    + q^{\prime a}
    \, ,
    \\
    0
    &= \tilde{u}'
    \, ,
  \end{aligned}
\end{equation}
which are also $\tau$-invariant.
These are $\tau$-invariant (and $\varsigma$-deformed) strings along the $t$-direction in the equivalent 2d gauged sigma model  with target $\mathfrak{A}'_3$; we shall refer to such strings defined by \eqref{eq:FS:hw theory:A-string} as $\mathfrak{A}^{\prime \varsigma}_3$-strings.

\subsubsection{$\mathfrak{A}^{\prime \varsigma}_3$-strings Endpoints Corresponding to Ramified, $\varsigma$-deformed 3d Hitchin Configurations on $M_3$}

Consider the fixed endpoints of the $\mathfrak{A}^{\prime \varsigma}_3$-strings at $t = \pm \infty$, where the finite-energy 2d gauge field $A_t$ ought to decay to zero.
They are given by \eqref{eq:FS:hw theory:A-string} with $d_t \phi^{\prime a} = d_t A^{\prime a} = 0$ and $A_t \rightarrow 0$, i.e., $p^{\prime a} = q^{\prime a} = \tilde{u}^{\prime} = 0$.
In turn, they will correspond, in ramified 5d HW theory, to $(t, \tau)$-independent, ramified, $\varsigma$-deformed 3d Hitchin configurations on $M_3$ obeying $p^{\prime}_i = q^{\prime}_i = u^{\prime} = 0$.
From the explicit expressions in \eqref{eq:FS:hw theory:hw eqn:components}, we find that such configurations obey
\begin{equation}
  \label{eq:FS:hw theory:A-string:endpoints}
  \begin{aligned}
    D' \phi' \sin \varsigma + (F' - \phi' \wedge \phi') \cos \varsigma
    &= 0
    \, ,
    \\
    D' \phi' \cos \varsigma - (F' - \phi' \wedge \phi') \sin \varsigma
    &= 0
    \, ,
    \\
    D' \star \phi'
    &= 0
    \, .
  \end{aligned}
\end{equation}

In short, from the equivalent 1d SQM of ramified 5d HW theory on $M_3 \times \R^2$, we find that the theory localizes onto $\tau$-invariant critical points of the potential $h_3(A', \phi')$ in $\mathfrak{P}_t(\mathfrak{A}'_3)$, which, in turn, correspond to $\mathfrak{A}^{\prime \varsigma}_3$-strings in the equivalent 2d gauged sigma model that obey \eqref{eq:FS:hw theory:A-string} whose endpoints correspond to ramified, $\varsigma$-deformed 3d Hitchin configurations on $M_3$ that obey \eqref{eq:FS:hw theory:A-string:endpoints}.

% \subsubsection{$\mathfrak{A}^{\prime\theta}_3$-string Endpoints Corresponding to Ramified $G$-Higgs Pairs or Ramified $G_{\C}$-flat Connections on $M_3$}

% We can apply the analysis from \cite[$\S$9.2]{er-2023-topol-n} to describe the endpoints of the $\mathfrak{A}^{\prime \theta}_3$-strings at specific values of $\theta$.

% At $\theta = \pi$, \eqref{eq:FS:hw theory:A-string:endpoints} will be
% \begin{equation}
%   \label{eq:FS:hw theory:A-string:Higgs pair}
%   \begin{aligned}
%     F' - \phi' \wedge \phi'
%     &= 0
%     \, ,
%     \\
%     D' \phi'
%     &= 0
%     \, ,
%     \\
%     D' \star \phi'
%     &= 0
%     \, .
%   \end{aligned}
% \end{equation}
% This tells us that the endpoints of the $\pi$-deformed $\mathfrak{A}^{\prime\theta}_3$-strings correspond to ramified $G$-Higgs pairs on $M_3$.

% At $\theta = \pi/2$, \eqref{eq:FS:hw theory:A-string:endpoints} can also be expressed as
% \begin{equation}
%   \label{eq:FS:hw theory:A-string:flat GC}
%   \mathcal{F}' = 0
%   \, ,
% \end{equation}
% where $\mathcal{F}' \coloneq d \mathcal{A}' + \mathcal{A}' \wedge \mathcal{A}'$, and $\mathcal{A}' \coloneq A' + i \phi'$ can be interpreted as a ramified $G_{\C}$-connection on $M_3$.
% This tells us that the endpoints of the $\pi/2$-deformed $\mathfrak{A}^{\prime\theta}_3$-strings correspond to ramified $G_{\C}$-flat connections on $M_3$.

% Therefore, as we vary $\theta$, the endpoints of the $\mathfrak{A}^{\prime \theta}_3$-strings interpolate between being associated with ramified $G$-Higgs pairs and ramified $G_{\C}$-flat connections on $M_3$.

\subsubsection{Isolated and Nondegenerate $\mathfrak{A}^{\prime \varsigma}_3$-strings, and KW Knot Floer Homology}

For an appropriate choice of $M_3$ and $G$, the $\mathfrak{A}^{\prime \varsigma}_3$-strings would be isolated and nondegenerate.\footnote{%
  This claim is based on a straightforward ramified generalization of the arguments in \cite[footnote 33]{er-2023-topol-n} for the ordinary 5d HW theory.
}
We shall henceforth assume such a choice, so that our equivalent SQM model will localize onto isolated and nondegenerate $\tau$-invariant critical points of its $h_3(A, \phi)$ potential, whence its partition function will persist to be a discrete and nondegenerate sum of contributions.

Also, regarding the endpoints of the $\mathfrak{A}^{\prime \varsigma}_3$-strings, the isolated and nondegenerate ramified 3d Hitchin configurations on $M_3$ that they correspond to, are, according to \autoref{subsec:KW knot floer: KW knot Floer}, the generators of the ($\varsigma$-generalized) KW knot Floer homology $\text{HF}^{\text{KW}, \varsigma}(M_3, K, G)$.
This fact will be relevant shortly.

\subsection{The 2d Model and an Open String Theory}
\label{sec:FS:open string theory}

\subsubsection{Flow Lines of the SQM as BPS Worldsheets of the 2d Gauged Sigma Model}

The classical trajectories or flow lines of the equivalent SQM are governed by the gradient flow equations \eqref{eq:FS:hw theory:sqm:bps eqn}, and they go from one $\tau$-invariant critical point of $h_3(A', \phi')$ to another in $\mathfrak{P}_t(\mathfrak{A}'_3)$.
In the 2d gauged sigma model with target $\mathfrak{A}'_3$, these flow lines will correspond to worldsheets that will have, at $\tau = \pm \infty$, $\mathfrak{A}^{\prime \varsigma}_3$-strings.\footnote{%
  \label{ft:FS:factoring out center of mass}%
  The $\mathfrak{A}^{\prime \varsigma}_3$-string can translate in the $\tau$-direction due to its ``center of mass'' motion, and because it is $\tau$-invariant, it is effectively degenerate.
  This reflects the fact that generically, each critical point of $h_3(A', \phi')$ is degenerate and does not correspond to a point but a \emph{real line} in $\mathfrak{P}_t(\mathfrak{A}'_3)$.
  Nonetheless, one can perturb $h_3(A', \phi')$ via the addition of physically-inconsequential $\mathcal{Q}$-exact terms to the SQM action, and collapse the degeneracy such that the critical points really correspond to points in $\mathfrak{P}_t(\mathfrak{A}'_3)$.
  This is equivalent to factoring out the center of mass degree of freedom of the $\mathfrak{A}^{\prime \varsigma}_3$-string, and fixing it at $\tau = \pm \infty$.
}
These strings shall be denoted as $\Gamma_{\pm}(t, \varsigma, \mathfrak{A}'_3)$, and are defined by \eqref{eq:FS:hw theory:A-string} with the finite-energy gauge field $A_t \rightarrow 0$, i.e.,
\begin{equation}
  \label{eq:FS:hw theory:A-string:no gauge}
  \begin{aligned}
    \frac{d \phi^{\prime a}}{dt}
    &= - p^{\prime a}
    \, ,
    \\
    \frac{d A^{\prime a}}{dt}
    &= q^{\prime a}
    \, ,
    \\
    0
    &= \tilde{u}'
    \, .
  \end{aligned}
\end{equation}
Their fixed endpoints $\Gamma(\pm \infty, \varsigma, \mathfrak{A}'_3)$ at $t = \pm \infty$ are defined by $p^{\prime a} = q^{\prime a} = \tilde{u}' = 0$, which is just \eqref{eq:FS:hw theory:A-string:no gauge} with $d_t \phi^{\prime a} = d_t A^{\prime a} = 0$.

Since the gradient flow equations are really the BPS equations of the 1d SQM, the worldsheets that they correspond to will therefore be BPS worldsheets of the equivalent 2d gauged sigma model with target $\mathfrak{A}'_3$, i.e., they are worldsheets governed by the BPS equations \eqref{eq:FS:hw theory:2d sigma:bps eqn}.

\subsubsection{BPS Worldsheets with Boundaries Corresponding to Ramified, $\varsigma$-deformed 3d Hitchin Configurations on $M_3$}

The boundaries of the BPS worldsheets are traced out by the endpoints of the $\mathfrak{A}_3^{\prime\varsigma}$-strings as they propagate in $\tau$.
At $\varsigma = 0$, these endpoints correspond to ramified undeformed 3d Hitchin configurations on $M_3$.
If there are `$m$' such configurations $\{ \mathfrak{C}_{\text{H}}^{\prime 1}(0), \mathfrak{C}_{\text{H}}^{\prime 2}(0), \dots, \mathfrak{C}_{\text{H}}^{\prime m}(0) \}$, we can further specify the undeformed $\mathfrak{A}_3^{' 0}$-strings at $\tau = \pm \infty$ as $\Gamma^{IJ}_{\pm}(t, 0, \mathfrak{A}'_3)$, where $I, J \in \{ 1, \dots, m \}$ indicates that its left and right endpoints $\Gamma^I(- \infty, 0, \mathfrak{A}'_3)$ and $\Gamma^J( + \infty, 0, \mathfrak{A}'_3)$ would correspond to $\mathfrak{C}_{\text{H}}^{\prime I}(0)$ and $\mathfrak{C}_{\text{H}}^{\prime J}(0)$, respectively.
As the physical theory is symmetric under a variation of $\varsigma$, this would be true at any $\varsigma$.
In other words, we can also further denote any $\mathfrak{A}_3^{\prime \varsigma}$-string at $\tau = \pm \infty$ as $\Gamma^{IJ}_{\pm}(t, \varsigma, \mathfrak{A}'_3)$, where its left and right endpoints $\Gamma^I(- \infty, \varsigma, \mathfrak{A}'_3)$ and $\Gamma^J(+ \infty, \varsigma, \mathfrak{A}'_3)$ would correspond to $\mathfrak{C}_{\text{H}}^{\prime I}(\varsigma)$ and $\mathfrak{C}_{\text{H}}^{\prime J}(\varsigma)$, respectively, with the collection of $\mathfrak{C}_{\text{H}}^{\prime *}(\varsigma)$ being the $m$ number of ramified, $\varsigma$-deformed 3d Hitchin configurations on $M_3$.

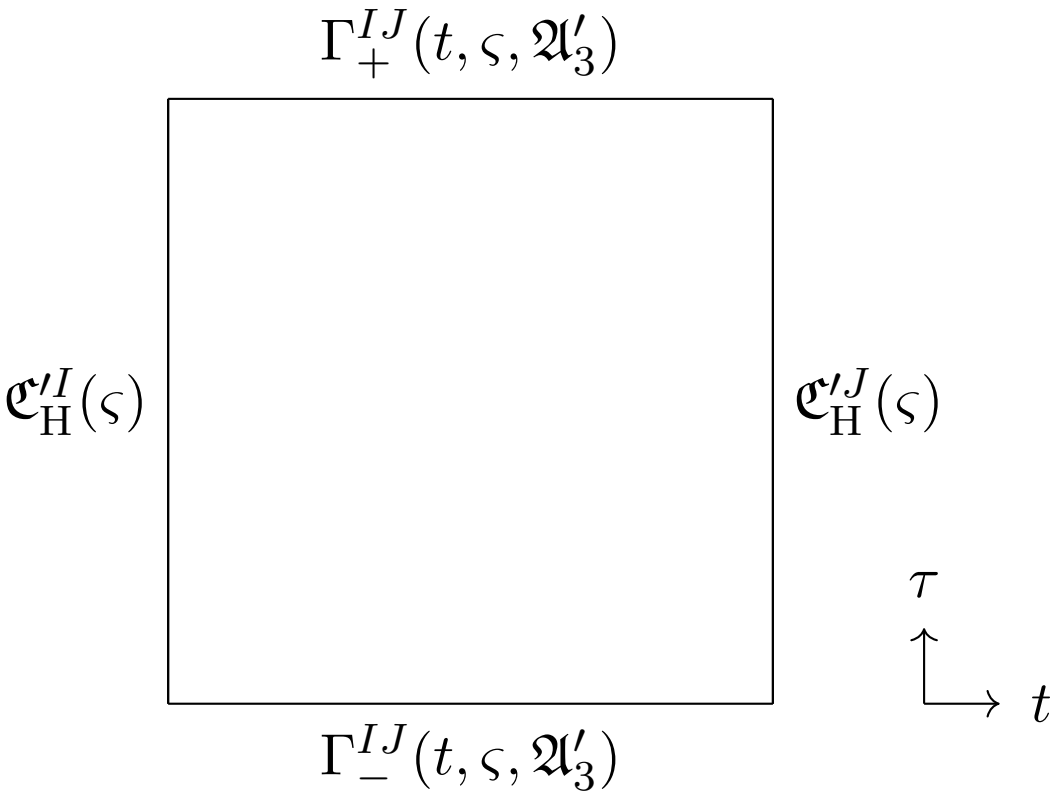
\begin{figure}
  \centering
  \begin{tikzpicture}
    %% Top string
    \coordinate (lt) at (0,4) {};
    \coordinate (rt) at (4,4) {}
    edge node[pos=0.5, above] {$\Gamma^{IJ}_+(t, \varsigma, \mathfrak{A}'_3)$}
    (lt) {};
    %% Bottom string
    \coordinate (lb) at (0,0) {}
    edge node[pos=0.5, left] {$\mathfrak{C}^{\prime I}_{\text{H}}(\varsigma)$}
    (lt) {};
    \coordinate (rb) at (4,0) {}
    edge node[pos=0.5, below] {$\Gamma^{IJ}_-(t, \varsigma, \mathfrak{A}'_3)$}
    (lb) {}
    edge node[pos=0.5, right] {$\mathfrak{C}^{\prime J}_{\text{H}}(\varsigma)$}
    (rt) {};
    \draw (lb) -- (lt);
    \draw (rb) -- (rt);
    %% Coordinate system
    \coordinate (co) at (5,0);
    \coordinate (cx) at (5.5,0);
    \node at (cx) [right=2pt of cx] {$t$};
    \coordinate (cy) at (5,0.5);
    \node at (cy) [above=2pt of cy] {$\tau$};
    \draw[->] (co) -- (cx);
    \draw[->] (co) -- (cy);
  \end{tikzpicture}
  \caption{%
    BPS worldsheet with $\mathfrak{A}_3^{\prime \varsigma}$-strings $\Gamma^{IJ}_\pm(t, \varsigma, \mathfrak{A}'_3)$ and boundaries corresponding to $\mathfrak{C}^{\prime I}_{\text{H}}(\varsigma)$ and $\mathfrak{C}^{\prime J}_{\text{H}}(\varsigma)$.
  }
  \label{fig:hw:m3 x r2:string theory:bps worldsheet}
\end{figure}

Since the $\mathfrak{C}_{\text{H}}^{\prime *}(\varsigma)$ configurations are $\tau$-independent and therefore, have the same values for all $\tau$, we have BPS worldsheets of the kind shown in \autoref{fig:hw:m3 x r2:string theory:bps worldsheet}.

\subsubsection{The 2d Gauged Sigma Model on $\R^2$ with Target $\mathfrak{A}'_3$ and an Open String Theory in $\mathfrak{A}'_3$}

Hence, one can understand the 2d gauged sigma model on $\R^2$ with target $\mathfrak{A}'_3$ to define an open string theory in $\mathfrak{A}'_3$, with \textit{effective} worldsheet and boundaries shown in \autoref{fig:hw:m3 x r2:string theory:bps worldsheet}, where $\tau$ and $t$ are the temporal and spatial directions, respectively.

\subsection{Soliton String Theory, and a Fukaya-Seidel type \texorpdfstring{$A_{\infty}$}{A-infinity}-1-category of the KW Knot Floer Homology of \texorpdfstring{$M_3$}{M3}}
\label{sec:FS:category}

\subsubsection{An Equivalent 2d Gauged A-twisted LG Model on $\R^2$}

Notice that we can express \eqref{eq:FS:hw theory:2d sigma:bps eqn} as
\begin{equation}
  \label{eq:FS:hw theory:2d lg:bps eqn}
  \begin{aligned}
    \bar{\matheus{D}}_{\bar{\sigma}} \mathcal{A}^{\prime a}
    % &= - \frac{1}{2} \epsilon_{abc} \bar{\mathcal{F}}^{\prime bc} \epsilon^{i\theta}
    &= - i g^{a\bar{b}}_{\mathscr{A}'_3} \left( i e^{- i\varsigma} \frac{\partial W_3}{\partial \mathcal{A}^{\prime b}} \right)^{*}
    \, ,
    \\
    \matheus{F}_{\sigma \bar{\sigma}}
    &= 0
    \, ,
  \end{aligned}
\end{equation}
where (i) $\mathcal{A}^{\prime a}$ is a coordinate on $\mathscr{A}'_3$, the space of irreducible ramified $G_{\C}$-connections $\mathcal{A}'_i \coloneq A'_i + i \phi'_i$ on $M_3$;
(ii) $g^{a\bar{b}}_{\mathscr{A}'_3}$ is the metric on $\mathscr{A}'_3$;
(iii) $\sigma \coloneq (\tau + i t) / 2$ and $\bar{\sigma} \coloneq (\tau - i t) / 2$ are holomorphic and antiholomorphic coordinates on the $\R^2$ worldsheet;
(iv) $\bar{\matheus{D}}_{\bar{\sigma}} = \bar{\partial}_{\bar{\sigma}} + [\bar{\matheus{A}}_{\bar{\sigma}}, \cdot ] = D_{\tau} + i D_t$;
(v) $\matheus{F}_{\sigma\bar{\sigma}}$ is the field strength of the 2d gauge fields;
and
(vi) $W_3(\mathcal{A}')$, which is a Chern-Simons function of $\mathcal{A}'$, is a holomorphic superpotential in $\mathscr{A}^{\prime}_3$.
That is, the BPS equations of the equivalent 2d gauged sigma model with target $\mathfrak{A}'_3$ which govern the trajectory of the BPS worldsheet are effectively \eqref{eq:FS:hw theory:2d lg:bps eqn}.

Applying specific values of $\varsigma$ (in particular, applying $\varsigma = 0$ and $\pi$) to the BPS equations \eqref{eq:FS:hw theory:2d lg:bps eqn} while noting that the physical theory ought to be symmetric under a variation of $\varsigma$, we find that \eqref{eq:FS:hw theory:2d lg:bps eqn} can be equivalently expressed as
\begin{equation}
  \label{eq:FS:hw theory:2d A-twisted lg:bps eqn}
  \begin{aligned}
    \bar{\matheus{D}} \mathcal{A}^{\prime a}
    &= 0
    \, ,
    \\
    0
    &= g^{a\bar{b}}_{\mathscr{A}'_3} \left( \frac{\partial W_3}{\partial \mathcal{A}^{\prime b}} \right)^{*}
    \, ,
    \\
    \matheus{F}
    &= 0
    \, .
  \end{aligned}
\end{equation}
In other words, the 2d gauged sigma model with target $\mathfrak{A}'_3$ can also be interpreted as a 2d gauged \emph{A-twisted} LG model in $\mathscr{A}'_3$ with holomorphic superpotential $W_3(\mathcal{A}')$.\footnote{%
  Note that the BPS equations \eqref{eq:FS:hw theory:2d A-twisted lg:bps eqn} are \emph{gauge-theoretic generalizations} of the BPS equations of a 2d \emph{ungauged} A-twisted LG model with holomorphic superpotential $W_3(\mathcal{A}')$, i.e., $\bar{\partial} \mathcal{A}' = 0$ and $g^{a\bar{b}} (\partial W_3 / \partial \mathcal{A}')^{*}$ \cite{guffin-2009-twist-landau}.
  Therefore, we can interpret \eqref{eq:FS:hw theory:2d A-twisted lg:bps eqn} as the BPS equations of a 2d \emph{gauged} A-twisted LG model with holomorphic superpotential $W_3(\mathcal{A}')$.
}

Singling out $\tau$ as the direction in ``time'', \eqref{eq:FS:hw theory:2d lg:bps eqn} can be expressed (in temporal gauge) as
\begin{equation}
  \label{eq:FS:hw theory:2d lg:bps eqn:for sqm}
  \begin{aligned}
    \frac{d \mathcal{A}^{\prime a}}{d\tau}
    &= - i \frac{d \mathcal{A}^{\prime a}}{dt}
    + i g^{a\bar{b}}_{\mathscr{A}'_3} \left( i e^{- i\varsigma} \frac{\partial W_3}{\partial \mathcal{A}^{\prime b}} \right)^{*}
    \, ,
    \\
    \frac{d A_t}{d \tau}
    &= 0
    \, .
  \end{aligned}
\end{equation}

Just as how \eqref{eq:FS:hw theory:2d lg:bps eqn} would correspond to \eqref{eq:FS:hw theory:2d sigma:bps eqn} of the 2d gauged sigma model,
\eqref{eq:FS:hw theory:2d lg:bps eqn:for sqm} would correspond to \eqref{eq:FS:hw theory:2d sigma:bps eqn:for sqm} of the 2d gauged sigma model.

\subsubsection{An Equivalent LG SQM on $\R_{\tau}$ in $\mathfrak{P}_t(\mathscr{A}'_3)$}

From the perspective of an equivalent LG SQM model on $\R_{\tau}$ \cite{er-2023-topol-n}, \eqref{eq:FS:hw theory:2d lg:bps eqn:for sqm} can be cast as
\begin{equation}
  \label{eq:FS:hw theory:lg sqm:bps eqn}
  \frac{d \mathcal{A}^{\prime \alpha}}{d \tau}
  = - g^{\alpha\beta}_{\mathfrak{P}_t(\mathscr{A}'_3)} \frac{\partial \mathfrak{h}_3(\mathcal{A}')}{\partial \mathcal{A}^{\prime \beta}}
  \, ,
\end{equation}
which describes its trajectory in $\mathfrak{P}_t(\mathscr{A}'_3)$, the space of maps from $\R_t$ to $\mathscr{A}'_3$, whose coordinate is $\mathcal{A}^{\prime \alpha}$.

Just as how \eqref{eq:FS:hw theory:2d lg:bps eqn:for sqm} would correspond to \eqref{eq:FS:hw theory:2d sigma:bps eqn:for sqm} of the 2d gauged sigma model, \eqref{eq:FS:hw theory:lg sqm:bps eqn} would correspond to \eqref{eq:FS:hw theory:sqm:bps eqn} of the SQM equivalent of the 2d gauged sigma model.

The squaring argument \cite{blau1993topological} tells us that the LG SQM would localize onto configurations that set the LHS and RHS of \eqref{eq:FS:hw theory:lg sqm:bps eqn} to zero \emph{simultaneously}.
In other words, the configurations that the LG SQM localizes onto are fixed, i.e., $\tau$-invariant, critical points of the potential $\mathfrak{h}_3(\mathcal{A}')$ in $\mathfrak{P}_t(\mathscr{A}'_3)$.

\subsubsection{LG $\mathscr{A}^{\prime \varsigma}_3$-soliton Strings in the 2d Gauged LG Model}

The aforementioned critical points, defined by the vanishing of the RHS of \eqref{eq:FS:hw theory:lg sqm:bps eqn}, correspond to configurations in $\mathscr{A}'_3$ defined by the vanishing of the RHS of \eqref{eq:FS:hw theory:2d lg:bps eqn:for sqm}, i.e.,
\begin{equation}
  \label{eq:FS:A-soliton}
  \frac{d \mathcal{A}^{\prime a}}{dt}
  = g^{a\bar{b}}_{\mathscr{A}'_3} \left( i e^{- i\varsigma} \frac{\partial W_3}{\partial \mathcal{A}^{\prime b}} \right)^{*}
  \, .
\end{equation}
Evidently, this means that the LG SQM would localize onto
$\tau$-invariant, $\varsigma$-deformed soliton strings along the $t$-direction; we shall refer to such strings in the 2d gauged LG model with target $\mathscr{A}'_3$ defined by \eqref{eq:FS:A-soliton} as LG $\mathscr{A}^{\prime \varsigma}_3$-soliton strings.\footnote{%
  \label{ft:FS:explain soliton string}%
  Just as how a topological A-model whose  $\mathcal{A}^{\prime a}$ field dynamics along the spatial $t$-direction is governed by the \emph{instanton equation} $d \mathcal{A}^{\prime a} / dt = 0$ whence it can be interpreted as an \emph{instanton string}, the $\mathcal{A}^{\prime a}$ field dynamics along the spatial $t$-direction of our 2d A-twisted LG model is governed by the \emph{soliton equation} \eqref{eq:FS:A-soliton} whence it can be interpreted as a \emph{soliton string}.
}

Just as how \eqref{eq:FS:hw theory:lg sqm:bps eqn} would correspond to \eqref{eq:FS:hw theory:sqm:bps eqn} of the SQM equivalent of the 2d gauged sigma model, \eqref{eq:FS:A-soliton} would correspond to \eqref{eq:FS:hw theory:A-string} which defines $\mathfrak{A}^{\prime \varsigma}_3$-strings in the 2d gauged sigma model.
As such, the LG $\mathscr{A}^{\prime \varsigma}_3$-soliton strings in the 2d gauged LG model correspond to $\mathfrak{A}^{\prime \varsigma}_3$-strings in the 2d gauged sigma model.

\subsubsection{LG $\mathscr{A}^{\prime \varsigma}_3$-soliton Strings Endpoints Corresponding to Ramified, $\varsigma$-deformed 3d Hitchin Configurations on $M_3$}

By setting $d_t \mathcal{A}^{\prime a} = 0$ in \eqref{eq:FS:A-soliton}, we get the LG $\mathscr{A}^{\prime \varsigma}_3$-soliton string endpoint equation, i.e.,
\begin{equation}
  \label{eq:FS:A-soliton:endpoint}
  g^{a\bar{b}}_{\mathscr{A}'_3} \left( i e^{- i\varsigma} \frac{\partial W_3}{\partial \mathcal{A}^{\prime b}} \right)^{*}
  = 0
  \, .
\end{equation}
Its solutions correspond to $\varsigma$-deformed critical points of the holomorphic superpotential $W_3(\mathcal{A}')$, i.e., critical points of the Chern-Simons function of $\mathcal{A}'$, which are necessarily also $(t, \tau)$-invariant.

Such critical points correspond to  ramified, $\varsigma$-deformed 3d Hitchin configurations on $M_3$ defined by the vanishing of the RHS of \eqref{eq:FS:hw theory:2d sigma:bps eqn}, i.e., \eqref{eq:FS:hw theory:A-string:endpoints}, and are given by
\begin{equation}
  \label{eq:FS:ramified Hitchin config}
  \boxed{
    \begin{aligned}
      D \phi \sin \varsigma
      + (F - \phi \wedge \phi) \cos \varsigma
      &= - 2 \pi ( \gamma \sin \varsigma - \alpha \cos \varsigma ) \, \delta_K
      \\
      D \phi \cos \varsigma
      - (F - \phi \wedge \phi) \sin \varsigma
      &= - 2 \pi ( \gamma \cos \varsigma + \alpha \sin \varsigma ) \, \delta_K
      \\
      D \star \phi
      &= 2 \pi \beta \, ds \wedge \delta_K
    \end{aligned}
  }
\end{equation}
that are also $(t, \tau)$-independent.

\subsubsection{The 2d Gauged A-twisted LG Model on $\R^2$ with Target $\mathscr{A}'_3$, and a Soliton String Theory in $\mathscr{A}'_3$}

Recall from the end of \autoref{sec:FS:open string theory}, that the 2d gauged sigma model on $\R^2$ with target $\mathfrak{A}'_3$ can be understood as an open string theory in $\mathfrak{A}'_3$ with effective BPS worldsheets as shown in \autoref{fig:hw:m3 x r2:string theory:bps worldsheet}, whose boundaries are traced out by the endpoints of the $\mathfrak{A}^{\prime \varsigma}_3$-strings.

Likewise, the equivalent 2d gauged A-twisted LG model on $\R^2$ with target $\mathscr{A}'_3$ can be understood as a \emph{soliton} string theory in $\mathscr{A}'_3$ with effective BPS worldsheets similar to \autoref{fig:hw:m3 x r2:string theory:bps worldsheet}, where the boundaries are now traced out by the endpoints of the LG $\mathscr{A}^{\prime \varsigma}_3$-soliton strings.

\subsubsection{A Floer Homology of Intersecting Thimbles}

Via a straightforward ramified generalization of the arguments in \cite[$\S$9.4]{er-2023-topol-n} for the ordinary 5d HW theory, we can make the following claims.

First, the equivalent LG SQM will physically define $\text{HF}^G_{*} \left( p^{\prime IJ}_{\pm}(\varsigma) \right)$, a Floer homology of intersecting thimbles, where $p^{\prime IJ}_{\pm}(\varsigma)$ represents a pair of LG $\mathscr{A}^{\prime \varsigma}_3$-soliton strings at $\tau = \pm \infty$, and whose endpoints at $t = - \infty$ and $t = + \infty$ are $\mathfrak{C}^{\prime I}_{\text{H}}(\varsigma)$ and $\mathfrak{C}^{\prime J}_{\text{H}}(\varsigma)$, respectively.
Specifically,
(i) \emph{$(t, \tau)$-independent, ramified, $\varsigma$-deformed 3d Hitchin configurations on $M_3$ in $\mathscr{A}'_3$}, i.e., $(t, \tau)$-independent solutions to the 3d equations in \eqref{eq:FS:ramified Hitchin config}, would correspond to thimbles over the complex $W_3$-plane,
whence
(ii) the \emph{$\tau$-invariant LG $\mathscr{A}^{\prime \varsigma}_3$-soliton strings in $\mathfrak{P}_t(\mathscr{A}'_3)$}, i.e., $\tau$-invariant solutions to the soliton equation \eqref{eq:FS:A-soliton}, would be regarded as intersections of thimbles which generate the chain of the LG Floer complex with \emph{Morse functional} $W_3(\mathcal{A}')$,
and
(iii) ramified HW flow lines, described by time-varying solutions to the \emph{gradient flow equation} \eqref{eq:FS:hw theory:lg sqm:bps eqn}, would be the Floer differentials such that the number of outgoing flow lines at each $\tau$-invariant LG $\mathscr{A}^{\prime \varsigma}_3$-soliton string in $\mathfrak{P}_t(\mathscr{A}'_3)$  is the degree of the corresponding chain in the Floer complex.

Second, as a string can be regarded as a morphism between its endpoints, we have the one-to-one identification
\begin{equation}
  \label{eq:FS:Hom = HF}
  \boxed{
    \text{Hom} \left( \mathfrak{C}^{\prime I}_{\text{H}}(\varsigma), \mathfrak{C}^{\prime J}_{\text{H}}(\varsigma) \right)_{\pm}
    \Longleftrightarrow
    \text{HF}^G_{*} \left( p^{\prime IJ}_{\pm}(\varsigma) \right)
  }
\end{equation}
where the RHS is the identity class when $I = J$, and zero when $I \leftrightarrow J$ as the soliton only moves from left to right in \autoref{fig:hw:m3 x r2:string theory:bps worldsheet}.

\subsubsection{The Normalized Partition Function of Ramified 5d HW Theory and LG $\mathscr{A}^{\prime \theta}_3$-soliton String Scattering}

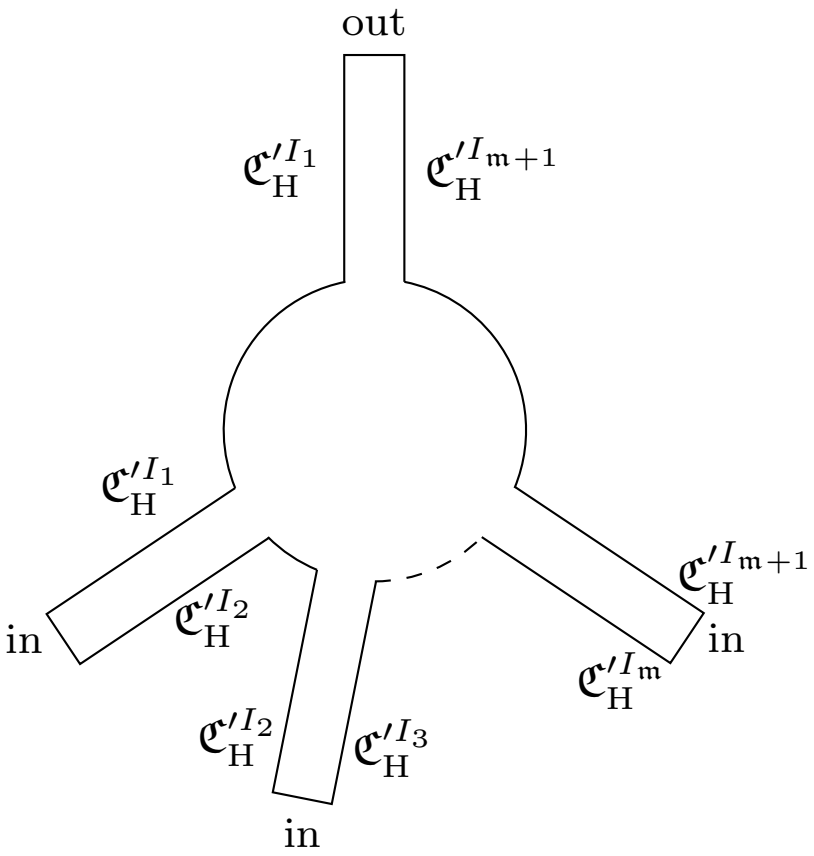
\begin{figure}
  \centering
  \begin{tikzpicture}[declare function={
      lenX(\legLength,\leftAngle,\rightAngle)
      = \legLength * cos((\leftAngle + \rightAngle)/2);
      lenY(\legLength,\leftAngle,\rightAngle)
      = \legLength * sin((\leftAngle + \rightAngle)/2);
      lenLX(\segAngle,\leftAngle,\rightAngle)
      = -2 * tan(\segAngle/2) * sin((\leftAngle + \rightAngle)/2);
      lenLY(\segAngle,\leftAngle,\rightAngle)
      = 2 * tan(\segAngle/2) * cos((\leftAngle + \rightAngle)/2);
    }]
    % Add grid-lines for easy debugging
    % \draw[help lines] (0,0) grid (6,6);
    %%
    % User variables
    \def \NumSeg {8}                                % Number of segments
    \def \Rad {1}                                   % Radius circle
    \def \Leg {1.5}                                 % Length of each leg
    % Calculated variables
    \def \SegAngle {180/\NumSeg}                    % Angle of each arc segment
    \def \TpRtAngle {{(\NumSeg - 1)*\SegAngle/2}}   % Top WS, right angle
    \def \TpLtAngle {{(\NumSeg + 1)*\SegAngle/2}}   % Top WS, left angle
    \def \BaLtAngle {{(\NumSeg + 1)*\SegAngle}}     % Bottom left WS, left angle
    \def \BaRtAngle {{(\NumSeg + 2)*\SegAngle}}     % Bottom left WS, right angle
    \def \BbLtAngle {{(\NumSeg + 3)*\SegAngle}}     % Bottom center WS, left angle
    \def \BbRtAngle {{(\NumSeg + 4)*\SegAngle}}     % Bottom center WS, right angle
    \def \BcLtAngle {{(2 * \NumSeg - 2)*\SegAngle}} % Bottom right WS, left angle
    \def \BcRtAngle {(2 * \NumSeg - 1)*\SegAngle}   % Bottom right WS, right angle
    %%
    % Drawing the arcs of the vertex "circle"
    \draw ([shift=({\BcRtAngle-360}:\Rad)]3,3) arc ({\BcRtAngle-360}:\TpRtAngle:\Rad);
    \draw ([shift=(\TpLtAngle:\Rad)]3,3) arc (\TpLtAngle:\BaLtAngle:\Rad);
    \draw ([shift=(\BaRtAngle:\Rad)]3,3) arc (\BaRtAngle:\BbLtAngle:\Rad);
    \draw[dashed] ([shift=(\BbRtAngle:\Rad)]3,3) arc (\BbRtAngle:\BcLtAngle:\Rad);
    %%
    % Drawing the top world sheet
    \draw ([shift=(\TpRtAngle:\Rad)]3cm,3cm)
    -- node[right] {\footnotesize $\mathfrak{C}^{\prime I_{\mathfrak{m} + 1}}_{\text{H}}$}
    ++(
    {lenX(\Leg,\TpLtAngle,\TpRtAngle)},
    {lenY(\Leg,\TpLtAngle,\TpRtAngle)}
    )
    -- node[above] {\scriptsize out}
    ++(
    {lenLX(\SegAngle,\TpLtAngle,\TpRtAngle)},
    {lenLY(\SegAngle,\TpLtAngle,\TpRtAngle)}
    )
    -- node[left] {\footnotesize $\mathfrak{C}^{\prime I_1}_{\text{H}}$}
    ++(
    -{lenX(\Leg,\TpLtAngle,\TpRtAngle)},
    -{lenY(\Leg,\TpLtAngle,\TpRtAngle)}
    );
    % Drawing the bottom left world sheet
    \draw ([shift=(\BaLtAngle:\Rad)]3,3)
    -- node[above=3pt] {\footnotesize $\mathfrak{C}^{\prime I_1}_{\text{H}}$}
    ++(
    {lenX(\Leg,\BaLtAngle,\BaRtAngle)},
    {lenY(\Leg,\BaLtAngle,\BaRtAngle)}
    )
    -- node[left] {\scriptsize in}
    ++(
    {lenLX(\SegAngle,\BaLtAngle,\BaRtAngle)},
    {lenLY(\SegAngle,\BaLtAngle,\BaRtAngle)}
    )
    -- node[below right={-6pt and -4pt}] {\footnotesize $\mathfrak{C}^{\prime I_2}_{\text{H}}$}
    ++(
    -{lenX(\Leg,\BaLtAngle,\BaRtAngle)},
    -{lenY(\Leg,\BaLtAngle,\BaRtAngle)}
    );
    % Drawing the bottom center world sheet
    \draw ([shift=(\BbLtAngle:\Rad)]3,3)
    -- node[near end, left=-3pt] {\footnotesize $\mathfrak{C}^{\prime I_2}_{\text{H}}$}
    ++(
    {lenX(\Leg,\BbLtAngle,\BbRtAngle)},
    {lenY(\Leg,\BbLtAngle,\BbRtAngle)}
    )
    -- node[below] {\scriptsize in}
    ++(
    {lenLX(\SegAngle,\BbLtAngle,\BbRtAngle)},
    {lenLY(\SegAngle,\BbLtAngle,\BbRtAngle)}
    )
    -- node[near start, right=-2pt] {\footnotesize $\mathfrak{C}^{\prime I_3}_{\text{H}}$}
    ++(
    -{lenX(\Leg,\BbLtAngle,\BbRtAngle)},
    -{lenY(\Leg,\BbLtAngle,\BbRtAngle)}
    );
    % Drawing the bottom right world sheet
    \draw ([shift=(\BcLtAngle:\Rad)]3,3)
    -- node[near end, below] {\footnotesize $\mathfrak{C}^{\prime I_{\mathfrak{m}}}_{\text{H}}$}
    ++(
    {lenX(\Leg,\BcLtAngle,\BcRtAngle)},
    {lenY(\Leg,\BcLtAngle,\BcRtAngle)}
    )
    -- node[right] {\scriptsize in}
    ++(
    {lenLX(\SegAngle,\BcLtAngle,\BcRtAngle)},
    {lenLY(\SegAngle,\BcLtAngle,\BcRtAngle)}
    )
    -- node[near start, above right={-8pt and 0pt}] {\footnotesize $\mathfrak{C}^{\prime I_{\mathfrak{m} + 1}}_{\text{H}}$}
    ++(
    -{lenX(\Leg,\BcLtAngle,\BcRtAngle)},
    -{lenY(\Leg,\BcLtAngle,\BcRtAngle)}
    );
  \end{tikzpicture}
  \caption{Tree-level scattering BPS worldsheet of $\mathfrak{m}$ incoming (in) and a single outgoing (out) LG $\mathscr{A}^{\prime \varsigma}_3$-soliton strings.}
  \label{fig:FS:scattering amplitude}
\end{figure}

Third, from the perspective of the equivalent 2d gauged A-twisted LG model, the normalized partition function of the ramified 5d HW theory can be regarded as a sum over tree-level scattering amplitudes of LG $\mathscr{A}^{\prime \varsigma}_3$-soliton strings.
In particular, it can be expressed as the sum $\sum_{\mathfrak{m} = 1}^{m - 1} \mu^{\mathfrak{m}}_{\mathscr{A}'_3}$ of composition maps
\begin{equation}
  \label{eq:FS:mu map}
  \boxed{
    \mu^{\mathfrak{m}}_{\mathscr{A}'_3}
    : \bigotimes_{i = 1}^{\mathfrak{m}} \text{Hom} \left( \mathfrak{C}^{\prime I_i}_{\text{H}}(\varsigma), \mathfrak{C}^{\prime I_{i + 1}}_{\text{H}} (\varsigma) \right)_{\text{in}}
    \longrightarrow \text{Hom} \left( \mathfrak{C}^{\prime I_1}_{\text{H}}(\varsigma), \mathfrak{C}^{\prime I_{\mathfrak{m} + 1}}_{\text{H}}(\varsigma) \right)_{\text{out}}
  }
\end{equation}
representing a tree-level scattering amplitude of $\mathfrak{m}$ incoming LG $\mathscr{A}^{\prime \varsigma}_3$-soliton strings $\text{Hom} (\mathfrak{C}^{\prime I_i}_{\text{H}}, \mathfrak{C}^{\prime I_{i + 1}}_{\text{H}})_{\text{in}}$ and a single outgoing LG $\mathscr{A}^{\prime \varsigma}_3$-soliton string $\text{Hom} (\mathfrak{C}^{\prime I_1}_{\text{H}}, \mathfrak{C}^{\prime I_{\mathfrak{m}}}_{\text{H}})_{\text{out}}$, as depicted in \autoref{fig:FS:scattering amplitude}.

\subsubsection{An FS-type $A_{\infty}$-1-category of the KW Knot Floer Homology of $M_3$}

In sum, the normalized partition function of ramified 5d HW theory thus physically manifests an FS-type $A_{\infty}$-1-category of the KW knot Floer homology of $M_3$!
Specifically,
(i) the 1-objects, which correspond to \emph{time-invariant, ramified, $\varsigma$-deformed 3d Hitchin configurations on $M_3$ in $\mathscr{A}'_3$} defined by \eqref{eq:FS:ramified Hitchin config}, would, as pointed out earlier, generate the ($\varsigma$-generalized) KW knot Floer homology $\text{HF}^{\text{KW}, \varsigma}(M_3, K, G)$;
(ii) the FS-type 1-morphisms would be realized by the LG $\mathscr{A}^{\prime \varsigma}_3$-soliton strings whose endpoints are the aforementioned 1-objects, and they correspond to Floer homology classes $\text{HF}^G_{*} \left( p^{\prime IJ}_{\pm}(\varsigma) \right)$ via  \eqref{eq:FS:Hom = HF};
and (iii) the $A_{\infty}$-structure would be defined by the $\mu^{\mathfrak{m}}_{\mathscr{A}'_3}$ composition maps \eqref{eq:FS:mu map}.

\subsection{A Fueter \texorpdfstring{$A_{\infty}$}{A-infinity}-2-category of Complex-Lagrangian Branes in the Moduli Space of Parabolic Hitchin Equations on \texorpdfstring{$\Sigma^{\vec{p}}_{M_3}$}{Sigma{\textasciicircum}p\_M3}}
\label{sec:FS:Fueter}

% Here, $\varsigma$ is again the angle of rotation of the $\R^2$-plane.

\subsubsection{A Hom-category of Complex-Lagrangian Branes}

Recall that the 1-objects of the FS-type $A_{\infty}$-1-category generate $\text{HF}_{*}^{\text{KW}, \varsigma}(M_3, K, G)$, the ($\varsigma$-generalized) KW knot Floer homology of $M_3$.
As such, its 1-morphisms can be regarded as morphisms between KW knot Floer homology groups, i.e.,
\begin{equation}
  \label{eq:FS:Hom C-C = Hom-FS}
 \text{Hom} \left(
    \mathfrak{C}^{\prime I}_{\text{H}}(\varsigma), \mathfrak{C}^{\prime J}_{\text{H}}(\varsigma)
  \right) \Longleftrightarrow \text{Hom}^{(1)}_{\text{FS}} \left(
    \text{HF}_{*}^{\text{KW}, \varsigma}(M_3, K, G),
    \text{HF}_{*}^{\text{KW}, \varsigma}(M_3, K, G)
  \right)
  \, .
\end{equation}

Applying the ($\varsigma$-generalized version \cite[$\S$9.5]{er-2023-topol-n} of the)  KW knot Atiyah-Floer correspondence \eqref{eq: KW knot Floer: Casson n para Higgs: HF = HSF} to the RHS of \eqref{eq:FS:Hom C-C = Hom-FS}, we obtain the one-to-one identification
\begin{equation}
  \label{eq:FS:Hom C-C = Hom HSF-HSF}
 \text{Hom} \left(
    \mathfrak{C}^{\prime I}_{\text{H}}(\varsigma), \mathfrak{C}^{\prime J}_{\text{H}}(\varsigma)
  \right) \Longleftrightarrow  \text{Hom} \left[
    \text{HSF}_{*}^{\text{Int}} \left( \mathcal{M}^{G,\varsigma,\Sigma^{\vec{p}}_{M_3}}_{\text{H}}, L_0^I, L_1^I \right),
    \text{HSF}_{*}^{\text{Int}} \left( \mathcal{M}^{G,\varsigma,\Sigma^{\vec{p}}_{M_3}}_{\text{H}}, L_0^J, L_1^J \right)
  \right]
  \, ,
\end{equation}
where $\mathcal{M}^{G,\varsigma,\Sigma^{\vec{p}}_{M_3}}_{\text{H}}$ is the hyperk\"{a}hler   moduli space of $\varsigma$-deformed parabolic Hitchin equations on $\Sigma^{\vec{p}}_{M_3}$.

However, note that each of the $\text{HSF}^{\text{Int}}$ classes in the argument of the RHS of \eqref{eq:FS:Hom C-C = Hom HSF-HSF} corresponds to an open string state of a 2d $A$-model with complex-Lagrangian branes $L^{*}_0(\varsigma)$ and $L^{*}_1(\varsigma)$, whence we can interpret them as morphisms between said branes, i.e.,
\begin{equation}
  \label{eq:FS:HSF = Hom}
  \text{HSF}^{\text{Int}} \left( \mathcal{M}^{G,\varsigma,\Sigma^{\vec{p}}_{M_3}}_{\text{H}}, L_0^*, L_1^* \right)
  \Longleftrightarrow \text{Hom} \left(
    L_0^{*}(\varsigma), L_1^{*}(\varsigma)
  \right)
  \, .
\end{equation}
This must mean that \eqref{eq:FS:Hom C-C = Hom HSF-HSF} can also be expressed as
\begin{equation}
  \label{eq:FS:Hom C-C = Hom L-L L-L}
  \boxed{
   \text{Hom} \left(
      \mathfrak{C}^{\prime I}_{\text{H}}(\varsigma), \mathfrak{C}^{\prime J}_{\text{H}}(\varsigma)
    \right)\Longleftrightarrow  \text{Hom} \left[
      \text{Hom} \left( L^I_0(\varsigma), L^I_1(\varsigma) \right),
      \text{Hom} \left( L^J_0(\varsigma), L^J_1(\varsigma) \right)
    \right]
    }
\end{equation}

In other words, the 1-morphisms of the FS-type $A_{\infty}$-1-category of $\varsigma$-deformed 3d Hitchin configurations on $M_3$ can be identified as morphisms of a Hom-category of complex-Lagrangian branes $L_{*}(\varsigma) \subset \mathcal{M}^{G,\varsigma,\Sigma^{\vec{p}}_{M_3}}_{\text{H}}$.

\subsubsection{A Fueter $A_{\infty}$-2-category of Complex-Lagrangian Branes}

Via a straightforward ramified generalization of the arguments in \cite[$\S$7.1]{er-2024-topol-gauge}, we can then state the following.

The Hom-category on the RHS of \eqref{eq:FS:Hom C-C = Hom L-L L-L} can be physically realized by a 3d A-model on $I \times \R^2$ with hyperk\"{a}hler target $\mathcal{M}^{G,\varsigma,\Sigma^{\vec{p}}_{M_3}}_{\text{H}}$, where the $L_{*}^{*}(\varsigma)$ branes are complex-Lagrangian branes in $\mathcal{M}^{G,\varsigma,\Sigma^{\vec{p}}_{M_3}}_{\text{H}}$.

% Since the LHS of \eqref{eq:FS:Hom C-C = Hom L-L L-L} obeys an $A_{\infty}$-structure \eqref{eq:FS:mu map}, that would mean likewise for its RHS.

In fact, since the BPS equation of the 3d A-model is a $\varsigma$-deformed Fueter equation on $I \times \R^2$, it  would physically realize a Fueter $A_{\infty}$-2-category whose
(i) 2-objects are complex-Lagrangian branes $L_{*}^{*} \subset \mathcal{M}^{G,\varsigma,\Sigma^{\vec{p}}_{M_3}}_{\text{H}}$;
(ii) 2-morphisms are as given by the RHS of \eqref{eq:FS:Hom C-C = Hom L-L L-L};
(iii) 1-objects are open string states of a 2d A-model whose endpoints are the 2-objects;
(iv) 1-morphisms are Floer homology classes generated by intersections of thimbles (which can be identified as the 1-objects) that can be seen by applying \eqref{eq:FS:Hom = HF} to \eqref{eq:FS:Hom C-C = Hom L-L L-L};
and (v) $A_{\infty}$-structure is defined by applying \eqref{eq:FS:Hom C-C = Hom L-L L-L} to \eqref{eq:FS:mu map}.

\subsubsection{An Equivalence of Ramified 5d HW Theory with the 3d A-model}

Let us now consider the case where $M_3$ can be split along a Heegaard surface $\Sigma_{M_3}$.
Via an analysis similar to that in \autoref{subsec:KW knot floer: Knot invariants and para Hitchin}, we find that the ramified 5d HW theory on $M_3 \times \R^2$ would precisely be equivalent to a 3d A-model  on $I \times \R^2$ \cite{er-2023-topol-n} with hyperk\"{a}hler target $\mathcal{M}^{G,\varsigma,\Sigma^{\vec{p}}_{M_3}}_{\text{H}}$,  whose boundaries are associated to complex-Lagrangian branes $L_{*}(\varsigma) \subset \mathcal{M}^{G,\varsigma,\Sigma^{\vec{p}}_{M_3}}_{\text{H}}$.

\subsubsection{An Atiyah-Floer Type Correspondence Between an FS-type $A_{\infty}$-1-category of Knots and a Fueter $A_{\infty}$-2-category of Branes}

Since ramified 5d HW theory on $M_3 \times \R^2$ and the 3d A-model on $I \times \R^2$ with hyperk\"{a}hler target $\mathcal{M}^{G,\varsigma,\Sigma^{\vec{p}}_{M_3}}_{\text{H}}$ are equivalent, we have the following correspondence between the $A_{\infty}$-categories
\begin{equation}
  \label{eq:FS:FS = Fuet}
  \boxed{
    \begin{tikzcd}[
      row sep=huge,%
      column sep=8em,%
      arrows=Leftrightarrow,%
      ampersand replacement=\&,%
    ]
      \text{FS} \left(
        \text{HF}^{\text{KW}, \varsigma}(M_3, K, G)
      \right)
      \arrow[r, "M_3 = M'_3 \bigcup_{\Sigma_{M_3}} M''_3"]
      \&
      \text{Fuet}_{(\sigma)} \left(
        L, \mathcal{M}^{G,\varsigma,\Sigma^{\vec{p}}_{M_3}}_{\text{H}}
      \right)
    \end{tikzcd}
  }
\end{equation}
where the subscript ``$(\sigma)$'' on the RHS  indicates that it is a non-gauge-theoretic, symplectic category realized by a sigma model with a symplectic target (such as $\mathcal{M}^{G,\varsigma,\Sigma^{\vec{p}}_{M_3}}_{\text{H}}$).

Since this is a correspondence between a gauge-theoretic category and a symplectic category via a Heegaard split of $M_3 = M'_3 \bigcup_{\Sigma_{M_3}} M''_3$, we can thus regard it as an Atiyah-Floer type correspondence.

In other words, we have a \emph{novel} Atiyah-Floer type correspondence between the gauge-theoretic FS-type $A_{\infty}$-1-category of $\text{HF}^{\text{KW}, \varsigma}(M_3, K, G)$ and the symplectic Fueter $A_{\infty}$-2-category of complex-Lagrangian branes in    $\mathcal{M}^{G,\varsigma,\Sigma^{\vec{p}}_{M_3}}_{\text{H}}$!

\printbibliography

\end{document}